\documentclass[letterpaper,11pt]{article}

\usepackage{lmodern}
\usepackage[margin=1in]{geometry}
\usepackage{amsmath,amssymb,mathtools}
\usepackage{bm}
\allowdisplaybreaks

\usepackage{amsthm}
\usepackage{thm-restate}

\usepackage{xcolor}

\usepackage{array,booktabs,longtable}
\usepackage{caption}
\usepackage{pgfplots}
\pgfplotsset{compat=1.18}

\usepackage[ruled,linesnumbered]{algorithm2e}
\SetArgSty{textnormal}
\usepackage{etoolbox}

\usepackage{enumitem}
\setlist[itemize,enumerate]{topsep=3pt}

\usepackage{tcolorbox}

\usepackage{tikz}
\usetikzlibrary{arrows.meta,positioning}

\usepackage{hyperref}
\usepackage[noabbrev,nameinlink]{cleveref}

\newcommand{\ev}{\mathop{\mathbb{E}}}

\newcommand{\pr}[1]{\Pr\left[#1\right]}
\newcommand{\prminusus}[1]{\Pr\nolimits_{\shortminus u^*}\left[#1\right]}
\newcommand{\prpf}[1]{\Pr\nolimits_{\textsc{pf}}\left[#1\right]}
\newcommand{\prshort}[1]{\Pr\nolimits_{\textsc{short}}\left[#1\right]}
\newcommand{\prequal}[1]{\Pr\nolimits_{\textsc{equal}}\left[#1\right]}
\newcommand{\prlarger}[1]{\Pr\nolimits_{\textsc{larger}}\left[#1\right]}
\newcommand{\problivious}[1]{\Pr\nolimits_{\textsc{oblivious}}\left[#1\right]}
\newcommand{\prlo}[1]{\Pr\nolimits_{\textsc{low}}\left[#1\right]}
\newcommand{\prhi}[1]{\Pr\nolimits_{\textsc{high}}\left[#1\right]}
\newcommand{\prearlier}[1]{\Pr\nolimits_{\textsc{earlier}}\left[#1\right]}
\newcommand{\vecx}{\Vec{x}}
\newcommand{\x}{x}
\DeclareMathSymbol{\shortminus}{\mathbin}{AMSa}{"39}

\newcommand{\ranking}{{\textsc{Ranking}}}
\newcommand{\Franking}{{\textsc{FRanking}}}
\newcommand{\M}{\textsc{R}}
\newcommand{\A}{\textsc{A}}
\newcommand{\opt}{\text{OPT}}
\newcommand{\AP}{\text{AltPath}}
\newcommand{\CM}{\text{CM}}

\makeatletter
\newsavebox\myboxA
\newsavebox\myboxB
\newlength\mylenA

\newcommand*\xoverline[2][0.75]{%
    \sbox{\myboxA}{$\m@th#2$}%
    \setbox\myboxB\null%
    \ht\myboxB=\ht\myboxA%
    \dp\myboxB=\dp\myboxA%
    \wd\myboxB=#1\wd\myboxA%
    \sbox\myboxB{$\m@th\overline{\copy\myboxB}$}%
    \setlength\mylenA{\the\wd\myboxA}%
    \addtolength\mylenA{-\the\wd\myboxB}%
    \ifdim\wd\myboxB<\wd\myboxA%
        \rlap{\hskip 0.5\mylenA\usebox\myboxB}{\usebox\myboxA}%
    \else
        \hskip -0.5\mylenA
        \rlap{\usebox\myboxA}{\hskip 0.5\mylenA\usebox\myboxB}%
    \fi
}
\makeatother

\DeclareMathOperator*{\argmin}{arg\,min}

\let\originalleft\left
\let\originalright\right
\renewcommand{\left}{\mathopen{}\mathclose\bgroup\originalleft}
\renewcommand{\right}{\aftergroup\egroup\originalright}

\newtheorem{lemma}{Lemma}[section]

\newtheorem{corollary}[lemma]{Corollary}
\newtheorem{definition}[lemma]{Definition}
\newtheorem{claim}[lemma]{Claim}
\newtheorem{fact}[lemma]{Fact}
\newtheorem{constraint}[lemma]{Constraint}

\makeatletter
\def\thm@space@setup{%
    \thm@preskip=0.2cm
    \thm@postskip=\thm@preskip
}
\makeatother

\crefname{lemma}{Lemma}{Lemmas}
\crefname{theorem}{Theorem}{Theorems}
\crefname{claim}{Claim}{Claims}
\crefname{fact}{Fact}{Facts}
\crefname{corollary}{Corollary}{Corollaries}
\crefname{definition}{Definition}{Definitions}
\crefname{figure}{Figure}{Figures}
\crefname{equation}{}{}
\crefname{section}{Section}{Sections}
\crefname{appendix}{Appendix}{Appendices}
\crefname{table}{Table}{Tables}
\crefname{constraint}{Constraint}{Constraints}

\definecolor{mygreen}{RGB}{20,155,20}
\definecolor{myred}{RGB}{195,20,20}
\definecolor{mylightgray}{RGB}{230,230,230}

\hypersetup{
    colorlinks=true,
    citecolor=mygreen,
    linkcolor=myred,
    urlcolor=mygreen
}

\newenvironment{graytbox}{
    \par\addvspace{0.1cm}
    \begin{tcolorbox}[
        width=\textwidth,
        boxsep=5pt,
        left=1pt,
        right=1pt,
        top=2pt,
        bottom=2pt,
        boxrule=0.5pt,
        arc=0pt,
        colback=mylightgray,
        colframe=black
    ]
}{
    \end{tcolorbox}
}

\makeatletter
\renewcommand{\paragraph}{%
  \@startsection{paragraph}{4}%
  {\z@}{10pt}{-1em}%
  {\normalfont\normalsize\bfseries}%
}

\usepackage{tocloft}
\patchcmd{\@algocf@start}
  {-1.5em}
  {0pt}
  {}{}
\makeatother

\title{Ranking Beats $1-1/e$ on General Graphs}

\author{
Mahsa Derakhshan \\ {\em Northeastern University} \and 
Tao Yu  \\ {\em Northeastern University}
}
\date{}

\newif\ifdoublecol
\doublecolfalse

\begin{document}
\maketitle

\setcounter{page}{1}

\ranking{}, introduced by Karp, Vazirani, and Vazirani [STOC 1990], is a classical randomized greedy matching algorithm originally defined for the online bipartite matching problem. It achieves the optimal competitive ratio of $1-1/e$ under adversarial vertex arrival and a stronger guarantee of $0.696$ under uniformly random vertex arrival. Its natural extension to general graphs processes all vertices in a uniformly random order, matching each unmatched vertex to its first available neighbor according to the same order. Despite this randomization over all vertices, its approximation guarantee on general graphs has remained substantially below $1-1/e$.

We prove that \ranking{} achieves an approximation ratio of at least $0.635$ on general graphs, improving the previous best guarantee of $0.560$ due to Derakhshan and Yu [STOC 2026]. This gives the first randomized greedy matching algorithm to surpass $1-1/e\approx0.632$ on general graphs. Our guarantee also exceeds the upper bounds of $0.625$ for RDO [J.ACM 2023] and $0.5671$ [J.ACM 2020] for FRanking, establishing a strict separation between \ranking{} and these two classical randomized greedy matching algorithms.

Our result further yields a $0.635$-approximation for the stochastic query-commit matching problem, improving the previous guarantee of $0.573$ due to Costello, Tetali, and Tripathi [ICALP 2012]. In this problem, edges of a graph are realized according to a known probability distribution, but the realized graph is initially unknown to the algorithm. The algorithm adaptively queries edges between unmatched vertices and must irrevocably add each queried edge to the matching if it exists. Our guarantee holds under arbitrarily correlated edge realizations, and we further improve the runtime from $\Tilde{O}(n^4)$ to $O(n+m)$.

We also obtain stronger approximation ratios as the odd girth increases, extending the study initiated in [STOC 2026] and improving the guarantee for graphs with odd girth at least $129$ from $0.615$ to $0.683$. Graphs with larger odd girth more closely resemble bipartite graphs, which have infinite odd girth. Our odd-girth analysis is sufficiently strong that, in the large-odd-girth limit, our LP bounds numerically agree with the bipartite LP bounds of Mahdian and Yan [STOC 2011] when the corresponding LPs are small.

\newpage
\tableofcontents
\newpage
\section{Introduction}
Understanding the power of randomized greedy algorithms for maximum matching is a fundamental problem in online algorithms. The simplicity and irrevocable nature of greedy decisions make randomized greedy approaches particularly natural in online settings, where resources must be allocated to arriving requests without knowledge of future requests. An extensively studied algorithm is \ranking{}, introduced by Karp, Vazirani, and Vazirani~\cite{karp90} for online bipartite matching. The algorithm orders the offline vertices uniformly at random and matches each arriving online vertex to its first available neighbor in this order. Under adversarial arrival, where the order of the online vertices is fixed adversarially, the natural deterministic greedy algorithm achieves a tight competitive ratio of $0.5$, whereas \ranking{} achieves $1-1/e\approx 0.632$, which is optimal among all randomized online algorithms. The significance of this numerical bound extends beyond online bipartite matching: $1-1/e$ is a recurring barrier in online optimization and mechanism design, appearing as the optimal performance guarantee in a range of settings \cite{1-1/e_1,1-1/e_2,1-1/e_3,1-1/e_4,1-1/e_5,1-1/e_6,1-1/e_7,1-1/e_8}.

On bipartite graphs, \ranking{} can surpass this barrier when the online vertices arrive uniformly at random. When all vertices admit randomization, Mahdian and Yan~\cite{0.696Ranking_Bipartite} showed that in this setting, \ranking{} achieves the stronger guarantee of $0.696$. This improvement demonstrates the benefit of randomizing over all vertices.

The natural extension of \ranking{} to general graphs likewise randomizes all vertices: it samples a uniformly random permutation $\pi$ of all vertices and processes them in this order, matching each unmatched vertex to its first available neighbor according to the same ordering $\pi$. The formulation retains the same level of randomization as \cite{0.696Ranking_Bipartite} but removes the bipartite structure. This raises the following question:

\begin{graytbox}
\textbf{Question.} Can the additional randomization compensate for the loss of bipartite structure, allowing \ranking{} to match or even surpass the $1-1/e$ guarantee on general graphs?
\end{graytbox}

Progress toward answering this question has been gradual. Successive analyses improved the approximation guarantee from $0.523$ \cite{0.523ranking} to $0.526$ \cite{0.526Ranking}, $0.546$ \cite{0.546Ranking}, and finally $0.560$ \cite{0.560Ranking}. Despite these improvements, the strongest guarantee prior to this work remained substantially below $1-1/e$.

Even when short odd cycles are excluded, $1-1/e$ appears to remain a technical barrier for prior analyses. Derakhshan and Yu~\cite{0.560Ranking} extended their analysis of \ranking{} to obtain guarantees that improve with the graph's \emph{odd girth}, the length of its shortest odd cycle. In particular, they proved a $0.615$-approximation for graphs with odd girth at least $129$. Yet their analysis appears unable to surpass $1-1/e$ even as the odd girth tends to infinity. The contrast with the stronger $0.696$ guarantee known for bipartite graphs, which have infinite odd girth, suggests a limitation of the existing analytical techniques.

\paragraph{Randomized Greedy Matching Problem.} Although the progress toward the $1-1/e$ benchmark was gradual, these improvements were significant: they also raised the best known approximation guarantee for the broader randomized greedy matching (RGM) problem, also known as the query-commit matching problem. In this model, an algorithm chooses a randomized ordering of all pairs of vertices without knowing the underlying edge set. It then processes the pairs in this order, adding a pair to the matching whenever it is an edge and both endpoints are unmatched. The objective is to maximize the expected size of the resulting matching relative to the offline optimum. 

The study of RGM dates back to the early 1990s, when Dyer and Frieze~\cite{randomized_greedy_matching_1} showed that repeatedly selecting a uniformly random remaining edge does not improve the worst-case approximation guarantee beyond $0.5$. Following a long line of work~\cite{randomized_greedy_matching_2,0.5+epsilon_MRG,0.523ranking,0.526Ranking}, Tang, Wu, and Zhang~\cite{0.531RDO} established a $0.531$ guarantee for RDO. Until the recent advances in \ranking{}, this was the strongest guarantee achieved by any RGM algorithm on general graphs. \ranking{} subsequently became the algorithm with the strongest known guarantee in this class, making it a particularly promising candidate in the search for an optimal RGM algorithm. \Cref{tab:sota_matching_ratios} summarizes the previously known bounds for several RGM algorithms.

\begin{table*}[h]
    \centering
    \captionsetup{font=footnotesize}
    \caption{Previously Known Approximation Bounds for RGM on General Graphs}
    \label{tab:sota_matching_ratios}
    \begin{tabular}{|l|c|c|}
        \hline
        \textbf{Algorithm} & \textbf{Lower Bound} & \textbf{Upper Bound} \\
        \hline
        Deterministic Greedy & $0.5$ & $0.5$ \\
        \hline
        \Franking{} & $0.539$~\cite{0.560Ranking} & $0.5671$~\cite{0.521Franking} \\
        \hline
        IRP & $0.5$ & $0.5$~\cite{randomized_greedy_matching_1} \\
        \hline
        RDO & $0.531$~\cite{0.531RDO} & $0.625$~\cite{0.531RDO} \\
        \hline
        \ranking{} & $0.560$~\cite{0.560Ranking} & $0.727$~\cite{0.727ranking} \\
        \hline
        UUR & $0.539$~\cite{0.560Ranking} & $0.75$~\cite{Matching_with_our_eyes_closed} \\
        \hline
        MRG & $0.531$~\cite{0.531RDO} & $2/3$~\cite{0.5+epsilon_MRG} \\
        \hline
    \end{tabular}
\end{table*}

\paragraph{Stochastic Graphs.} A similar gap remained even when the algorithm was given probabilistic information about the edge set. In the stochastic query-commit matching problem, each edge exists independently with a known probability $p_e$. The algorithm may query edges adaptively, but must accept any queried edge that exists when both endpoints are unmatched. Despite this additional information and flexibility, the best previously known approximation guarantee on general graphs was only $0.573$~\cite{0.573stochastic}, measured against the expected size of an omniscient maximum matching.

\subsection{Our Contribution}
We show that \ranking{} achieves an approximation ratio strictly
greater than $1-1/e\approx 0.6321$ on general graphs. This gives the first
randomized greedy matching algorithm to surpass this benchmark
on general graphs, significantly improving the previous best guarantee
of $0.560$~\cite{0.560Ranking}.
\begin{graytbox}
\begin{restatable}{theorem}{RankingGeneral}
\phantomsection
\label{thm:ranking0.635}
\ranking{} achieves an approximation ratio of at least $0.635$ for general graphs.
\end{restatable}
\end{graytbox}
Since \ranking{} can also be implemented
as an online matching algorithm under uniformly random vertex
arrival\footnote{There's a subtlety in the online matching problem formulation. That is, an arriving online vertex $v$ can only see its neighbors that have already arrived, instead of its full neighborhood $N(v)$. Previous work \cite{0.546Ranking} showed that the output of \ranking{} is not affected by this assumption. See a short discussion in \cref{fact:ranking_in_online_matching_problem}.},
the same improvement also holds for the online matching problem on general graphs with uniform random vertex arrival.

\paragraph{Separating \ranking{} from RDO and FRanking.}
Our result also separates \ranking{} from two other classical randomized greedy matching algorithms, RDO and FRanking, both of which achieve non-trivial approximation guarantees above $0.5$. \ranking{} and these two algorithms all belong to the vertex-iterative family of RGM. A vertex-iterative RGM goes over the vertices one by one in some (random) decision order, and for each vertex $v$ in this order, the algorithm greedily matches $v$ to the first available neighbor according to some (random) preference order. Most of the RGM research has been focused on vertex-iterative ones, partially because they combine well with online matching problems under various vertex-arrival models.

A main theme in understanding vertex-iterative RGM is to what extent we can get a good approximation when we restrict ourselves to an adversarial decision order or adversarial preference orders. RDO is the current best algorithm assuming adversarial preference orders. Its approximation ratio is upper bounded by $0.625$ \cite{0.531RDO}. On the complementary side, \Franking{}, being the best state-of-the-art algorithm assuming an adversarial decision order, has a $0.5671$ upper bound on its approximation ratio \cite{0.521Franking}. Our result for \ranking{} exceeds both upper bounds, establishing a strict separation in worst-case performance. This separation highlights the importance of randomizing both the decision order and the preference orders. When both of them are randomized, as \ranking{} does, we get a stronger guarantee than either of these two forms of partial randomization.

\paragraph{Stochastic matching with commitment.}
Our improvement for \ranking{} also advances the best-known guarantees for the stochastic query-commit matching problem. In this model, edges exist independently with known probabilities, and the algorithm queries edges one at a time; whenever a queried edge exists and both endpoints are available, it must be added to the matching. Costello, Tetali, and Tripathi \cite{0.573stochastic} gave an $\Tilde{O}(n^4)$-time algorithm achieving a $0.573$-approximation ratio that uses the independent edge-existence probabilities to guide its decisions. Since \ranking{} is oblivious to the underlying edge set, it is directly applicable to the model even when the edge-realization probabilities are arbitrarily correlated. Further, we improved not only the approximation ratio to $0.635$ but also the runtime from $\Tilde{O}(n^4)$ down to $O(n+m)$\footnote{See proof and related discussion in \nameref{sec:Stochastic_query_commit}}.
\begin{graytbox}
\begin{restatable}{corollary}{StocasticCorollary}
\phantomsection
\label{thm:corollary_stochastic}
  Assuming adjacency list representation of the underlying stochastic support graph $G$ with $n$ vertices and $m$ edges. There exists a $0.635$-approximation algorithm running in $O(n+m)$ time for the stochastic query-commit matching problem, with arbitrary edge-correlation.
\end{restatable}
\end{graytbox}

\paragraph{Graphs with large odd girth.}
In previous works studying \ranking{} \cite{0.560Ranking}, researchers were able to show that as the length of the shortest odd cycle in the graph (the odd girth) grows, the approximation ratio of \ranking{} grows accordingly. Intuitively, when the odd girth of the graph grows, the graph becomes more and more locally bipartite-like, hence it is reasonable to believe the approximation guarantee we get should increase. In that work, they were able to show that the approximation ratio grows asymptotically towards $1-1/e$ as the odd girth grows, without passing it. We are also able to obtain stronger bounds for the approximation ratio of \ranking{} as the odd girth grows. As an example, our results include the following.
\begin{graytbox}
\begin{restatable}{theorem}{RankingGeneraloddgirth}
\ranking{} achieves an approximation ratio of at least $0.683$ for general graphs with odd girth $\geq129$.
\end{restatable}
\end{graytbox}

At large odd girths, our results approach the state-of-the-art $0.696$ approximation ratio for \ranking{} on bipartite graphs. More interestingly, since we obtained our result through a factor-revealing LP, we observed that our result matches the previous bipartite-graph work of Mahdian and Yan \cite{0.696Ranking_Bipartite}, when the LP is small and the odd girth is assumed to be large. See \cref{sec:numerical_analysis} for a more detailed discussion.

\subsection{Other Related Work}
There is also a long line of work studying randomized greedy matching algorithms on weighted graphs. On the general graph side, there is a $0.5015$ algorithm for the vertex-weighted version \cite{0.526Ranking} and a $0.5014$ algorithm for the edge-weighted version \cite{0.531RDO}. For bipartite graphs, a sequence of works \cite{weightedbipartite1,weightedbipartite2,weightedbipartite3,weightedbipartite4} has led to a state-of-the-art $0.686$ vertex-weighted algorithm. On the edge-weighted side, a $0.659$ algorithm was proved by \cite{0.659edgeweightedbipartite}.

The weighted stochastic query-commit model is also extensively studied. This line of work includes bipartite graphs \cite{stochastic_bipartite1,stochastic_bipartite2,stochastic_bipartite4,stochastic_bipartite5}, general graphs \cite{stochastic_general1}, and a model where additional patience constraints are considered \cite{patience1,patience2,patience3}.
\section{Our Techniques}
We consider the following view of the \ranking{} algorithm. We assign each vertex $v\in V$ an independent random \emph{rank} $x_v$, drawn uniformly from $[0,1)$. The algorithm processes vertices in increasing order of rank, matching each unmatched vertex to its unmatched neighbor of lowest rank, if one exists. We write $\vecx$ for the vector of ranks and $\M(\vecx)$ for the matching produced by \ranking{}. Let $\opt$ be the offline maximum matching in $G$.

In this work, we depart from the randomized primal--dual approach used in recent analyses of randomized greedy matching algorithms~\cite{0.521Franking,0.531RDO,0.546Ranking,0.560Ranking}. Before presenting our approach, we review the analyses in~\cite{0.546Ranking,0.560Ranking} and highlight two limitations that motivate our work.

\paragraph{Overview of the primal--dual approach.}
Each edge matched by \ranking{} contributes one unit of \emph{gain}, initially divided between its endpoints according to a gain-sharing function, with additional transfers to \emph{victims} in~\cite{0.560Ranking}. The goal is to ensure that, for every edge $(u,u^*)\in\opt$, the expected total gain assigned to its endpoints is at least $\alpha$, thereby proving an approximation ratio of at least $\alpha$. To bound this gain, Derakhshan, Roghani, Saniean, and Yu \cite{0.546Ranking} introduce the \emph{profile} of $u$ in the graph with its optimum partner $u^*$ removed. This profile records the ranks of $u$, its match $v$, and its backup---the vertex matched to $u$ if $v$ is also removed. After discretizing the ranks, these works reduce the expected-gain analysis to a finite family of worst-case profile distributions. A factor-revealing LP then optimizes the gain-sharing function subject to the representative profile distributions, maximizing a uniform lower bound on the expected total gain of every optimum edge.

This formulation has two main limitations:
\begin{itemize}
    \item \textit{The local focus on a worst-case optimum edge loses global information.}
    To lower-bound the approximation ratio, we need to deal with the bad event where only one of the endpoints of the optimum edge is matched. The effect of this bad event on the overall matching depends both on how often it occurs and on other successful matches that accompany it elsewhere. Yet the analysis must establish the same expected-gain guarantee for every optimum edge. Although gain transfers provide some compensation, the resulting local bounds do not fully capture these global relationships. 

    \item \textit{Even arbitrarily large odd girth leaves the existing LP capped at $1-1/e$.}
    The stronger compensation available in~\cite{0.560Ranking} as the odd girth increases does not remove this ceiling, suggesting that the formulation does not fully exploit two-sided randomization\footnote{The two sides here refer to the two endpoints of each optimum edge.}. Although the analysis averages over both endpoint ranks, its local gain bounds do not fully capture the dependence between the matching profiles of the two endpoints. The existing LP does not explicitly represent the outcome probabilities needed to express these additional consistency conditions.
\end{itemize}

\paragraph{Our approach.}
Instead of fixing an adversarially chosen vertex $u$ and its
partner $u^*$ in $\opt$, we choose $u$ uniformly at random
from the endpoints of $\opt$ and let $u^*$ be its optimum
partner. We construct an LP whose variables record
probabilities $\pr{\mathcal{E}(u)}$ of matching events $\mathcal{E}(u)$ associated with $u$, over both the choice of $u$ and the
random rank vector $\vecx$. Here, a matching event not only describes whether $u$ is
matched but can also include information about other vertices
whose matching outcomes affect or are affected by $u$. In particular, we
include the event $\mathcal{E}_m(u):=\{u\text{ is matched}\}$.
Our LP directly minimizes $\pr{\mathcal{E}_m(u)}$, a lower
bound on which gives an approximation ratio lower bound for
\ranking{}.

This formulation addresses the two limitations of the earlier analyses~\cite{0.546Ranking,0.560Ranking}.
Choosing $u$ uniformly allows us to constrain the average
frequency of bad matching events across optimum edges. Moreover, choosing $u$ uniformly makes $(u,u^*)$ and
$(u^*,u)$ identically distributed. The matching information
recorded from either endpoint must therefore agree in
distribution after exchanging their roles. Our event
variables let us express these relationships as explicit
constraints, linking the analyses from the two endpoints. We next outline the constraint families in our LP.
\begin{itemize}
    \item \emph{Partition constraints: Partitioning the outcomes after inserting the other endpoint.}
    Starting from the profile of $u$ with $u^*$ removed, we
    partition the possible outcomes after inserting $u^*$
    into detailed events. Our \emph{partition constraints}
    encode the relationships between the probabilities of
    these events and the initial profile. At the same time, by the uniform choice of $u$, these
constraints also describe the partition obtained by
exchanging the roles of $u$ and $u^*$.
    
    \item \emph{Flow constraints: counting the
    matched vertices induced by the unmatched.}
    The blocker--victim analysis of~\cite{0.560Ranking}
    identifies additional matched vertices accompanying
    certain unmatched vertices. We translate these counting relationships into a flow
network that assigns each counted matched vertex a profile
recording three ranks: its own rank, its match's rank, and
its backup's rank. In comparison, \cite{0.560Ranking} uses a compensation function depending on only the first two ranks and derives pessimistic compensation bounds without explicitly tracking the distribution. Our formulation retains the distribution of these richer profiles and further restricts it through other constraints in the LP.

    \item \emph{Monotonicity constraints: tracking both
    persistence and changes under rank change.}
    Previous analyses incorporated monotonicity constraints which specify under which circumstances modifying a vertex's rank does not affect the output of \ranking{}.
We not only strengthen these monotonicity constraints by
specifying more detailed matching events that persist as
a vertex's rank changes, but also characterize exactly how
the matching changes when these events no longer persist.

    \item \emph{Symmetry constraints: enforcing agreement
    between different views of the same matching.}
   We impose consistency conditions by switching the viewpoint
from $u$ to $u^*$ or even to a third vertex $w$ recorded in
$\mathcal{E}(u)$. The matching information recorded in
$\mathcal{E}(u)$, when viewed from this other vertex, implies
another matching event $\mathcal{E}'$ on $u^*$ or $w$. This gives constraints
relating the probabilities of these events.
\end{itemize}

\begin{figure}[h]
\captionsetup{font=footnotesize,position=top,skip=2pt}
\caption{Additional Constraints from Symmetry and Partition.}
\label{fig:additional_constraints}
\begin{tikzpicture}[
    >=Latex,
    font=\small,
    every node/.style={align=center},
    prof/.style={
        draw,
        rounded corners,
        minimum width=2.5cm,
        minimum height=0.8cm
    },
    stat/.style={
        draw,
        rounded corners,
        text width=3.1cm,
        minimum height=1.45cm
    },
    grouplabel/.style={font=\itshape\small},
oldarrow/.style={
    ->,
    thick,
    color=red!65!white,
    >={Latex},
    shorten <=3pt,
    shorten >=3pt
},
newarrow/.style={
    ->,
    thick,
    color=blue!65!white,
    >={Latex},
    shorten <=3pt,
    shorten >=3pt
},
]

\node[prof] (pold) at (0,2.6) {Matching without $u^*$};

\node[stat] (sold) at (0,0.35)
{Conditional matching status of $u$ and $u^*$};

\draw[oldarrow] (pold.south) -- (sold.north);

\node[grouplabel] at (0,-1.15) {Previous works \cite{0.546Ranking,0.560Ranking}};

\node[prof] (pu) at (4.6,2.6) {Matching without $u^*$};
\node[prof] (pustar) at (9.2,2.6) {Matching without $u$};

\node[stat] (su) at (4.6,0.35)
{Conditional matching status of $u$ and $u^*$};

\node[stat] (sustar) at (9.2,0.35)
{Conditional matching status of $u$ and $u^*$};

\draw[oldarrow] (pu.south) -- (su.north);
\draw[newarrow] (pustar.south) -- (sustar.north);

\draw[newarrow] (su.45) -- (pustar);
\draw[newarrow] (sustar.135) -- (pu);

\draw[newarrow,<->] (su.east) -- (sustar.west);

\draw[oldarrow] (pold) edge[loop above, looseness=8] (pold);
\draw[oldarrow] (pu) edge[loop above, looseness=8] (pu);
\draw[newarrow] (pustar) edge[loop above, looseness=8] (pustar);

\node[grouplabel] at (6.9,-1.15) {This work};

\draw[oldarrow, overlay]
    (11.4,1.85) -- (12.2,1.85);
\node[overlay, anchor=west, font=\scriptsize, align=left]
    at (12.35,1.85)
    {Previous\\constraints};

\draw[newarrow, thick, overlay]
    (11.4,0.95) -- (12.2,0.95);
\node[overlay, anchor=west, font=\scriptsize, align=left]
    at (12.35,0.95)
    {New\\constraints};
\end{tikzpicture}
\end{figure}
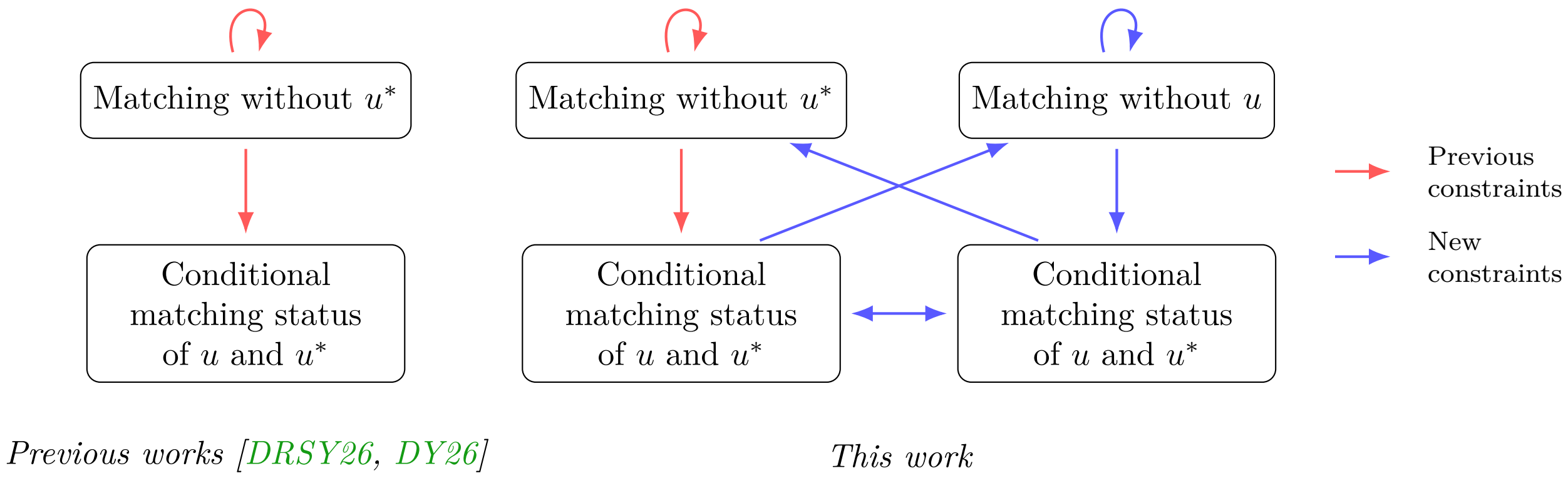

\textbf{These constraints act together on the same event
space.} The probability assigned to any bad matching event
is constrained by (i) the profile of $u$ and the other events
in its partition; (ii) the good matching events it induces
elsewhere; (iii) its behavior under rank changes; and
(iv) its descriptions from other viewpoints. A restriction
on one event therefore propagates through these relationships,
restricting other events whose probabilities in turn
constrain the original event. \Cref{fig:additional_constraints} illustrates part of the interactions by showing how symmetry constraints link the matching events
described by the partition constraints.

\subsection{LP Construction}
Now we give some insight into the exact form of our LP variables and constraints.
\vspace{-0.5em}
\noindent\paragraph{Matching events as collections of profiles.}
The \emph{profile} is formally defined as follows. Fix an arbitrary vertex $u\in V$ and a rank vector $\vecx$. The profile of $u$ with respect to the matching $\M(\vecx)$ is a triplet $(x_u,x_v,x_b)$ where $x_u,x_v,x_b$ are the ranks of vertices $u,v,b$ where $v$ is the match of $u$ in $\M(\vecx)$ and $b$ is the backup of $u$ in $\M(\vecx)$. Previous works specifically focused on the profile of $u$ with respect to $\M(\vecx_{\shortminus u^*})$ (when $u^*$ is removed from the graph). This profile provides useful information for analyzing the matching of $u$ and $u^*$ in $\M(\vecx)$. In this paper, we take a step forward, and record\footnote{We equivalently keep information about all four parts separated throughout the probability variables; we never record all of them simultaneously with one $\mathcal{E}$, as that would cause a blow-up in the size of our final LP.} the following sets of profiles for a random vertex $u$ and its optimum partner $u^*$ in $\opt$.
$$\underbrace{(x_1,y_1,z_1)}_{\text{profile of $u$ in $\M(\vecx_{\shortminus u^*})$}},
\quad
\underbrace{(x_2,y_2,z_2)}_{\text{profile of $u$ in $\M(\vecx)$}},
\quad
\underbrace{(x_3,y_3,z_3)}_{\text{profile of $u^*$ in $\M(\vecx)$}},
\quad
\underbrace{(x_4,y_4,z_4)}_{\text{profile of $u^*$ in $\M(\vecx_{\shortminus u})$}}.
$$
Intuitively, we try to keep track of the following four pieces of information: (i) what happens to $u$ when $u^*$ is removed; (ii) what happens to $u$ when both $u$ and $u^*$ are present; (iii) what happens to $u^*$ when both $u$ and $u^*$ are present; and (iv) what happens to $u^*$ when $u$ is removed\footnote{Note that here $x_1=x_2=x_u$ and $x_3=x_4=x_{u^*}$.}. In this paper, a matching description $\mathcal{E}$, which we call a detailed/coarse profile, records a subset of these ranks.

\paragraph{Structure of our LP.} We now explain the structure of our LP. \Cref{fig:lp-structure} gives a pictorial representation.

\definecolor{LPPartition}{HTML}{D93636}     
\definecolor{LPFlow}{HTML}{2474E5}          
\definecolor{LPMonotonicity}{HTML}{159447}  
\definecolor{LPSymmetry}{HTML}{A63DD9}      
\begin{figure}[h]
\centering
\begin{tikzpicture}[
    font=\small,
    >=stealth,
    stage/.style={
        draw,
        rounded corners,
        align=center,
        inner xsep=10pt,
        inner ysep=9pt
    },
    constraint/.style={
        ->,
        thick,
        shorten <=3pt,
        shorten >=3pt
    },
    partition/.style={
        constraint,
        color=LPPartition
    },
    flow/.style={
        constraint,
        color=LPFlow
    },
    monotonicity/.style={
        constraint,
        color=LPMonotonicity
    },
    symmetry/.style={
        constraint,
        color=LPSymmetry
    },
    bidirectional/.style={
        <->
    },
    indirect/.style={
        densely dotted
    },
    selfloop/.style={
        shorten <=1.5pt,
        shorten >=1.5pt
    },
    annotation/.style={
        font=\scriptsize,
        align=center,
        text=black,
        inner sep=2pt
    }
]

\node[stage] (initial) {
    Coarse profiles\\[5pt]
    $(x_1,y_1,z_1)$
};

\node[stage, right=1.4cm of initial] (detailed) {
    Detailed profiles\\[5pt]
    $(x_1,y_1,z_1)(x_3,y_3)(x_2,y_2)$\\[5pt]
    and other $\mathcal{E}$
};

\node[stage, right=1.4cm of detailed] (final) {
    Coarse final profiles\\[5pt]
    $(x_2,y_2,z_2)$
};

\draw[partition]
    (initial.east) --
    node[midway, above=5pt, annotation] {}
    (detailed.west);

\draw[flow]
    (detailed.east) --
    node[midway, above=5pt, annotation] {}
    (final.west);

\foreach \profileNode in {initial,detailed,final} {
    \draw[monotonicity, selfloop]
        ([xshift=-0.72cm]\profileNode.north)
        to[
            out=110,
            in=70,
            looseness=5,
            min distance=0.65cm
        ]
        ([xshift=-0.42cm]\profileNode.north);
}

\foreach \profileNode in {detailed,final} {
    \draw[symmetry, selfloop]
        ([xshift=0.42cm]\profileNode.north)
        to[
            out=110,
            in=70,
            looseness=5,
            min distance=0.65cm
        ]
        ([xshift=0.72cm]\profileNode.north);
}

\draw[symmetry, indirect, selfloop]
    ([xshift=0.42cm]initial.north)
    to[
        out=110,
        in=70,
        looseness=5,
        min distance=0.65cm
    ]
    ([xshift=0.72cm]initial.north);

\draw[symmetry, indirect]
    ([xshift=0.20cm]detailed.south west)
    .. controls
        +(-0.25cm,-0.45cm) and +(0.25cm,-0.45cm)
    ..
    node[midway, below=6pt, annotation]
        {}
    ([xshift=-0.20cm]initial.south east);

\draw[symmetry, bidirectional]
    ([xshift=-0.20cm]detailed.south east)
    .. controls
        +(0.25cm,-0.45cm) and +(-0.25cm,-0.45cm)
    ..
    node[midway, below=6pt, annotation]
        {}
    ([xshift=0.20cm]final.south west);

\begin{scope}[shift={(detailed.center)}]

    \draw[partition] (-5.5,-2.15) -- (-4.8,-2.15);
    \node[anchor=west, font=\scriptsize]
        at (-4.7,-2.15) {Partition};

    \draw[flow] (-2.7,-2.15) -- (-2,-2.15);
    \node[anchor=west, font=\scriptsize]
        at (-1.9,-2.15) {Flow};

    \draw[monotonicity] (-0.2,-2.15) -- (0.5,-2.15);
    \node[anchor=west, font=\scriptsize]
        at (0.6,-2.15) {Monotonicity};

    \draw[symmetry] (3.2,-2.15) -- (3.9,-2.15);
    \node[anchor=west, font=\scriptsize]
        at (4,-2.15) {Symmetry};

    \draw[-, thick, color=black!65]
        (-3.5,-2.70) -- (-2.7,-2.70);
    \node[anchor=west, font=\scriptsize]
        at (-2.6,-2.70) {Explicit constraints};

    \draw[-, thick, densely dotted, color=black!65]
        (1.2,-2.70) -- (2,-2.70);
    \node[anchor=west, font=\scriptsize]
        at (2.1,-2.70) {Indirect influence};
\end{scope}

\end{tikzpicture}
\captionsetup{
    font=footnotesize,
    margin={1.5cm,1.5cm}
}
\caption[font=footnotesize]{Structure of the LP.
Boxes represent families of probability variables, and colors
distinguish the four main constraint families. Solid arrows represent
explicit constraints; dotted arrows indicate indirect restrictions
implied by combining constraints.}
\label{fig:lp-structure}
\end{figure}
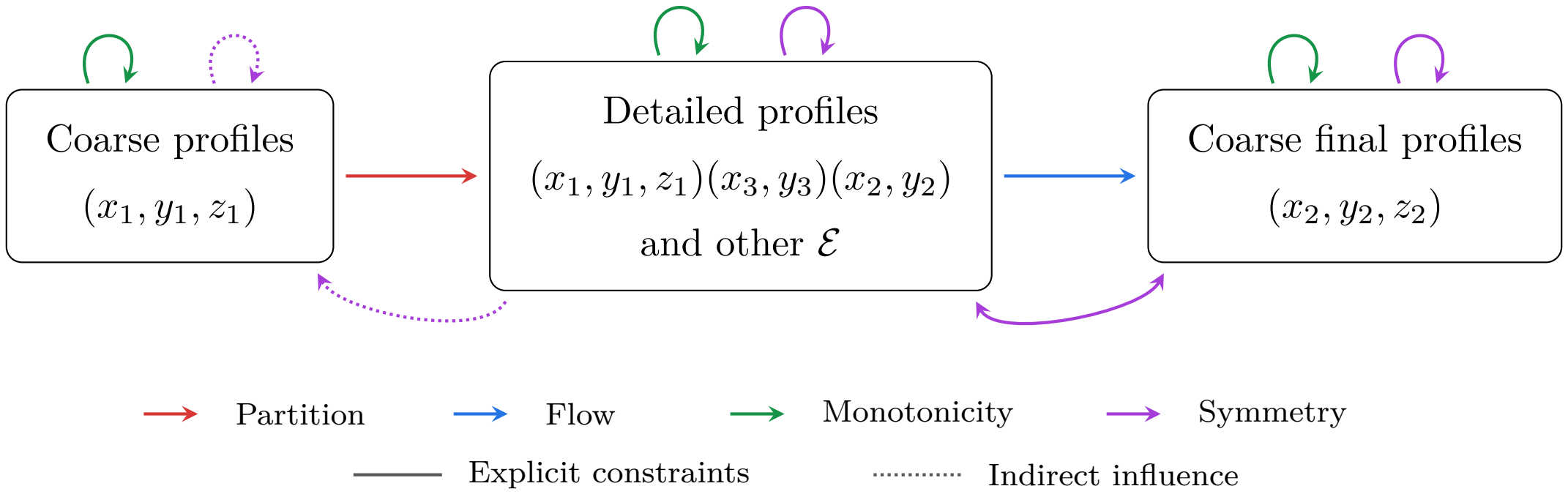
\paragraph{Partition constraints.} We start with the common structural analysis method of randomized greedy matching algorithms. For a uniformly random $u$, we first fix $\vecx_{\shortminus u^*}$, the ranks of all vertices except its optimum partner $u^*$. This fixes a \emph{coarse profile} $(x_1,y_1,z_1)$ of $u$ with respect to $\M(\vecx_{\shortminus u^*})$. Then by inserting $u^*$ at different ranks $x_3\in [0,1)$, we can reason about the matches of $u$ and $u^*$ in $\M(\vecx)$. The reasoning gives a \emph{detailed profile} $(x_1,y_1,z_1)(x_3,y_3)(x_2,y_2)$, which records both the inherited profile of $u$ in $\M(\vecx_{\shortminus u^*})$ and the ranks of $u,u^*$ along with those of their matches in $\M(\vecx)$. These detailed profiles form a partition of the coarse profile $(x_1,y_1,z_1)$; \cref{sec:detailed_profiles} introduces the constraints regulating this partitioning process. 

\paragraph{Flow constraints: connecting detailed profiles to final profiles.}
To keep the LP empirically solvable, our detailed profiles leave some
ranks only partially specified, including $y_2$ and $z_2$. We nevertheless need the
distribution of the final profiles of $u$ with respect to $\M(\vecx)$, which are of the form $(x_2,y_2,z_2)$, as it determines the probability $\pr{u \text{ is matched}}$. Explicitly recording this triplet jointly with the rest of the information in each detailed profile would make the LP too large.

We instead use a flow network in \cref{sec:flow_network} to distribute the probability
of each detailed profile among its compatible final profiles,
while using substantially fewer variables. For the finest discretization used in our experiments,
this construction reduces the number of additional LP
variables by approximately $97.5\%$ compared with introducing
a separate variable for every compatible pair of detailed
and final profiles.\footnote{We run our finest approximation at $n=21$, where $n$ is the number of intervals we split $[0,1)$ into to construct the LP. At this precision, our flow network construction uses $3,214,608$ extra variables whereas the alternative naive implementation adds $128,584,435$ extra variables.} The total probability of coarse final profiles in which $u$ is
matched gives our LP objective:
\[
\pr{\text{$u$ is matched}}
=
\sum_{(x_2,y_2,z_2)}
\mathbf{1}\{\text{$u$ is matched under $(x_2,y_2,z_2)$}\}
\cdot \pr{(x_2,y_2,z_2)}.
\]

\paragraph{Flow constraints: victim analysis.} A classical bad matching event \ranking{} analyses aim to address is when $u$ is matched in $\M(\vecx_{\shortminus u^*})$ but becomes unmatched due to the introduction of $u^*$. Intuitively, here, $u^*$ is the cause of $u$ being unmatched. Previous works \cite{0.521Franking,0.531RDO,0.560Ranking} characterize this relationship by the notions of \emph{blocker} and \emph{victim}. If a vertex $v$ is matched with $w$ unmatched, and further if removing $v$ rematches $w$, then $v$ is a blocker of the victim $w$. A crucial property for the blocker and victim pair is that a blocker always has a unique victim, but a victim could have multiple blockers at the same time. This induces a many-to-one mapping between the blockers and the victims. Note that all blockers are matched vertices while victims are unmatched vertices in $\M(\vecx)$. Then it follows that the blocker-victim analysis creates a many-to-one function that maps a subset of the matched vertices to a subset of the unmatched vertices.

Previous work~\cite{0.560Ranking} exploits these counting relationships through gain transfers between vertices. We incorporate the same relationships into our LP through flow constraints,
but retain more information about the matched vertices being
counted. Whereas the previous analysis uses pessimistic approximations of the counted vertex’s rank and the rank of its match, we retain its full profile, including its own rank, the rank of its match, and the rank of its backup. Our flow network records this additional information with
a minimum increase in the LP size. The additional information allows the counted vertices to
better participate in other constraints, better integrating the victim analysis with the other structural properties of \ranking{}.

\paragraph{Monotonicity constraints.}
The monotonicity constraints in
\cref{sec:monotonicity_constraint} relate matching events
as one vertex's rank varies while the ranks of all other vertices remain fixed. We extend the monotonicity analysis in previous works in two directions. First, besides varying the rank of $u$'s match in $\M(\vecx_{\shortminus u^*})$ \cite{0.546Ranking,0.560Ranking}, we consider varying the ranks of three other vertices, including (i) $u$ itself; (ii) its optimum partner $u^*$;
and (iii) the match of $u$ in $\M(\vecx)$.

Second, for each rank change, we track the persistence
of matching events for more vertices. Previous analyses primarily
establish that $u$ keeps the same match in
$\M(\vecx_{\shortminus u^*})$. We additionally track which
other vertices keep their matches, both in $\M(\vecx_{\shortminus u^*})$ and in $\M(\vecx)$. When these matches no longer persist,
we also are able to characterize how they change. The resulting constraints hence
account for both the persistence of good matching events
and the transformation of bad matching events into good ones.

\paragraph{Symmetry constraints.}
Our symmetry constraints in
\cref{sec:symmetrical_constraints} connect matching events $\mathcal{E}$
obtained by viewing the matching from different vertices.
We switch the viewpoint from $u$ to its optimum partner
$u^*$ and even to other vertices recorded in $\mathcal{E}(u)$. Information recorded in one event $\mathcal{E}$ then implies another event $\mathcal{E}'$ from the new viewpoint, giving
constraints between their probabilities.

These relationships are particularly useful because each coarse/detailed
profile records only part of the matching information.
Although the individual profile distributions may satisfy
their own constraints, they need not be compatible with
a single joint distribution. Symmetry constraints impose
necessary consistency requirements between them. In doing so, they allow restrictions derived
for one profile distribution to constrain the others. This strengthens the restrictions on each
distribution beyond what its own constraints imply.

\section{Preliminaries}
Fix an integer $n$. We use $[n]=\{1,2,...,n\}$ to represent the set of integers between $1$ and $n$. For two integers $i,j \geq 1$, we use $[\;i,\;j\;]=\{i,i+1,...,j\}$ to represent the set of integers between $i$ and $j$. We will also use $[x,y]$ to represent continuous intervals of real numbers. In this paper, any continuous interval $[x,y]$ will be a subinterval of $[0,1]$, so it will not cause notational confusion with the discrete integer set $[i,j]$ representation as we always have $i\geq 1$.

In this paper, we study the \ranking{} algorithm on a simple graph $G=(V,E)$. Let $v\in V$ be an arbitrary vertex. We use $N(v)$ to denote the set of neighbors of $v$ in $G$. A matching $M\subseteq E$ is a subset of edges such that no two edges share the same endpoint. We say a matching $M$ is maximal if no other matching of $G$ properly contains $M$. We say a matching $M$ is maximum if no other matching of $G$ has a larger cardinality than $M$. We use $\opt$ to denote a maximum matching. For an arbitrary vertex $v\in V$, we use $\opt(v)$ to denote the match of $v$ in $\opt$.

Next, we state the \ranking{} algorithm:

\begin{algorithm}[H]
  \caption{\ranking{} algorithm for general graphs}
  \phantomsection\label{alg:ranking}
  \KwIn{Graph $G=(V,E)$}
  \SetAlgoLined

  Sample a uniform random value $x_u \in [0,1)$ independently for each $u \in V$.

  \For{each vertex $u \in V$ in increasing order of $x_u$ in $\vecx$}{
    \If{$u$ is available and has an available neighbor}{
      Match $u$ with the available neighbor $v\in N(u)$ with the smallest $x_v$ value.
      
      Mark $u,v$ as unavailable.
    }
  }
\end{algorithm}

Let $\vecx:V\to[0,1)$ denote the vector of ranks $x_v$ of vertices. We assume W.L.O.G. that no two vertices have the exact same rank, i.e., for any two vertices $u$ and $v$, we have $x_u\neq x_v$, as such an event has zero probability measure. Fix a rank vector $\vecx$. We use $\M(\vecx)$ to denote the output of the \ranking{} algorithm with the rank vector realized as $\vecx$.

We note that in our paper, a vertex $u$ searching for a neighbor to match in line $4$ will always match to a vertex $v$ with a larger rank, which comes after $u$ in the ordering induced by $\vecx$. In the classical online matching problem model, each arriving online vertex only gets to see the neighbors that have already arrived, but not those who will arrive in the future. So the algorithm we just presented cannot be directly implemented. Fortunately, we can show that when we modify the algorithm so that $u$ always picks the smallest-ranked available neighbor who has \emph{already arrived}, we are getting the same matching output as if we are not enforcing the restriction.
\begin{fact}[\ranking{} in the Online Matching Problem \cite{0.546Ranking}]
\phantomsection
\label{fact:ranking_in_online_matching_problem}
   Suppose we modify \Cref{alg:ranking} so that in line $4$, we match $u$ to the available neighbor $v\in N(u)$ with the smallest $x_v$ value with the additional restriction that $x_{v}<x_u$. For each fixed $\vecx$, the new algorithm will output the same matching as if we do not enforce the restriction.
\end{fact}
It is easy to see that the modified algorithm can be implemented in the Online Matching Problem with uniform random vertex arrival, by matching each arriving vertex to the earliest-arriving neighbor that is still unmatched. Hence our lower bound for \ranking{} directly transfers to a lower bound for the Online matching problem assuming uniform random vertex arrival.

We further make the assumption that the underlying graph admits a perfect matching, that is, a maximum matching $M^*$ that matches every vertex in $V$. This assumption is justified by the following fact:
\begin{fact}[Perfect Matching Assumption]
\phantomsection
\label{Lem:perfect_matching_assumption}
    If the approximation ratio of \ranking{} is at least $\alpha$ for all graphs that admit a perfect matching, then the approximation ratio of \ranking{} is at least $\alpha$ for any graph $G$.
\end{fact}
There is a folklore proof of this fact; see \nameref{Appendix:deferred_proof}.

It is helpful to adopt an equivalent view of \ranking{} using the query-commit model. Fix the rank vector $\vecx$. Instead of performing the vertex iterative matching process, we could generate a map $L_{\vecx}:V\times V\to [0,1)\times [0,1)$, with $L_{\vecx}(u,v)=(x_u,x_v)$. $L_{\vecx}$ naturally induces an ordering on $V\times V$ with the lexicographic ordering of $L_{\vecx}(u,v)$. 

With $L_{\vecx}(u,v)$, we could view \ranking{} as a timed process, where at time $t\in[0,1)\times [0,1)$, if some pair of vertices $(u,v)$ satisfies $L_{\vecx}(u,v)=t$, then we query the endpoints and match them if both ends are available and there is an edge between them. For any $t\in[0,1)\times [0,1)$, we use $\M^t(\vecx)$ to denote the partial matching formed by \ranking{} right before time $t$. We use $A^t(\vecx)$ to denote the set of remaining available vertices right before time $t$. We use $t_{uv}$ to denote the first time an edge $(u,v)$ gets queried by \ranking{}, that is, $t_{uv}=\min\{(x_u,x_v),(x_v,x_u)\}$. Note that $(u,v)$ is matched in $\M(\vecx)$ iff $(u,v)\in E$ and both $u$ and $v$ are available at time $t_{uv}$, in which case both $u$ and $v$ are in $A^{t_{uv}}(\vecx)$.

Note that this implies the following simple fact:
\begin{fact}
\phantomsection
\label{lemma:early_match_better_match}
For every vertex $v\neq u$, $u$ is matched to a vertex of rank
$\leq x_v$ if and only if $u$ is matched at a time no later than $t_{uv}$.
\end{fact}
\begin{proof}
    With the query-commit view, $u$ is matched to a vertex $w$ at time $t_{uw}\leq t_{uv}$ iff
$$t_{uw}\leq t_{uv}\Longleftrightarrow\min\{(x_u,x_w),(x_w,x_u)\}\leq\min\{(x_u,x_v),(x_v,x_u)\}\Longleftrightarrow x_w\leq x_v.\qedhere$$
\end{proof}

Throughout the paper, we will often come across situations where we mark an arbitrary vertex subset $S\subseteq V$ as unavailable in the beginning. When we run \ranking{} assuming this, it is equivalent to running \ranking{} on the subgraph induced by the vertex set $V\backslash S$. Fixing a rank vector $\vecx$ of $V$, we use $\vecx_{\shortminus S}$ and $\M(\vecx_{\shortminus S})$ to denote the rank vector and matching output with the vertex set $S$ removed. When $S$ is a singleton $\{v\}$ or a set of two vertices $\{u,v\}$, we omit the brackets and use shorthand notations $\vecx_{\shortminus v}$ and $\vecx_{\shortminus uv}$ respectively. Note that \ranking{} running with $\vecx_{\shortminus S}$ is oblivious to the vertex set $S$, and hence we could also simply view $\vecx_{\shortminus S}$ as a vector on $V\backslash S$.

In the analysis of \ranking{}, we will often fix a rank vector $\vecx_{\shortminus v}$ and consider introducing $v$ at rank $y\in [0,1)$. We use $\vecx_{\shortminus v}(y)$ to denote the rank vector $\vecx_{\shortminus v}$ with $v$ inserted at rank $y$. If multiple vertices are removed and some of them are introduced, we will explicitly write out each vertex with its rank. For example, we use $\vecx_{\shortminus uv}(u=y)$ to indicate the rank vector $\vecx_{\shortminus uv}$ with $u$ inserted at rank $y$.

With these notations in mind, we define the notions of \emph{victim, blocker} and \emph{backup} with respect to a rank vector $\vecx$.
\begin{definition}[Victim and Blocker]
\phantomsection
\label{def:victim}
    Fix a rank vector $\vecx$ and vertices $u,v\in V$. We say $u$ is the victim of $v$ in $\M(\vecx)$ and $v$ is the blocker of $u$ if the following holds:
    \begin{enumerate}
        \item $u$ is unmatched in $\M(\vecx)$,
        \item Removing $v$ rematches $u$; i.e., $u$ is matched in $\M(\vecx_{\shortminus v} )$.
    \end{enumerate}
\end{definition}
Intuitively, the blocker $v$ is a matched vertex that takes away the chance for the victim $u$ to be matched. Next, we define the notion of backup.
\begin{definition}[Backup]
\phantomsection
\label{def:backup}
    Fix $\vecx$ and a vertex $u$ that is matched in $\M(\vecx)$. Let $v$ be the match of $u$ in $\M(\vecx)$. We say a vertex $b$ is the backup of $u$ with respect to $\vecx$ if $u$ is matched to $b$ when $v$ is removed. That is, $(u,b)\in \M(\vecx_{\shortminus v})$. When no such vertex $b$ exists, we say $u$ does not have a backup with respect to $\vecx$.
\end{definition}
When a vertex $u$ has a backup, we could prove a very strong matching guarantee for $u$. That is, arbitrarily removing/adding a single vertex $w\neq u$ will not make $u$ unmatched. 

In \ranking{}, all vertices prefer a neighbor with a smaller rank compared to a neighbor with a larger rank. And a vertex will prefer being matched to being unmatched. We qualitatively describe the situation of a vertex across two matchings using the words \emph{better} and \emph{worse}.
\begin{definition}[Better and Worse Situations]
         A vertex $u$ is better than a vertex $v$, or equivalently, $v$ is worse than $u$, if the rank of $u$ is strictly smaller than that of $v$\footnote{Note that this comparison could hold across different rank vectors, as it is simply a numerical comparison.}. 
         
         A vertex $u$ is better off in $\M(\vecx)$, equivalently, $u$ is worse off in $\M(\vec{y})$, if either its match $v_1$ in $\M(\vecx)$ is better than its match $v_2$ in $\M(\vec{y})$, i.e., $x_{v_1}<y_{v_2}$; or $u$ is matched in $\M(\vecx)$ but is unmatched in $\M(\vec{y})$.
\end{definition}

\section{Basic Structural Properties of \ranking{}}
In this section, we present some of the fundamental structural properties we will use throughout our analysis. Most of the stated properties are covered by~\cite{0.560Ranking}. One interesting new structural property we prove is \cref{Lem:matching_description_by_min_rank_candidate}, which provides a new view of how to determine the match of an inserted vertex. We leave the formal proofs of all the uncited claims to \nameref{Appendix:deferred_proof}. We will also prove and use more specialized structural properties not used by \cite{0.560Ranking} in the corresponding section when we use them.

\subsection{Backups, Blockers, and the Alternating Path}
In this subsection, we present facts about the backup and victim/blocker matching structures, alongside the important alternating path lemma. After presenting the alternating path lemma, we will state facts connecting the two matching structures with the alternating path.

\begin{lemma}[Alternating Path Lemma, \cite{0.560Ranking} Lemma 4.2 and Corollary 5.2 ]
\phantomsection
\label{Lem:alternating_path}
    Fix a rank vector $\vecx$, an arbitrary vertex $v$, and a time $t\in[0,1)\times[0,1)$. The symmetric difference of $\M^t(\vecx)$ and $\M^t(\vecx_{\shortminus v})$, denoted by $\AP^t(\vecx,\vecx_{\shortminus v})$, where
    $$\AP^t(\vecx,\vecx_{\shortminus v})=\big(\M^t(\vecx)\setminus \M^t(\vecx_{\shortminus v})\big) \cup \big(\M^t(\vecx_{\shortminus v})\setminus \M^t(\vecx)\big),$$
    is a path $p=(u_0,...,u_k)$ such that the following holds:
    \begin{enumerate}
        \item $u_0=v$. 
        \item For even $i$, $(u_i,u_{i+1})\in \M^t(\vecx)$; for odd $i$, $(u_i,u_{i+1})\in \M^t(\vecx_{\shortminus v})$.
        \item Consecutive edges are queried in increasing time order.\\
        That is, for all $i\leq k-2$, $t_{u_iu_{i+1}}<t_{u_{i+1}u_{i+2}}.$ Consequently, we have $x_{u_i}<x_{u_{i+2}}$.
        \item The set of available vertices at time $t$ only differs at $u_k$. For odd $k$, $\A^t(\vecx_{\shortminus v})=\A^t(\vecx)\cup\{u_k\}$. For even $k$, $\A^t(\vecx)=\A^t(\vecx_{\shortminus v})\cup\{u_k\}$.
    \end{enumerate}
\end{lemma}
The alternating path lemma gives a comprehensive picture of what will happen if we remove $v$ from or add it to the graph while fixing the rank orders of vertices. Intuitively, the change is a path that starts at $v$ and alternates between the two matchings. Property 3 simply expresses the fact that the path extends as time passes (as more edges are queried). Property 4 expresses the fact that at any moment, the difference in the set of available neighbors only occurs at the last vertex in the alternating path.

\begin{fact}[Backups have Larger Ranks]
\phantomsection
\label{Lem:backup_has_large_rank}
Fix $\vecx$ and an arbitrary vertex $u$. If $u$ is matched in $\M(\vecx)$ to $v$ and has a backup $b$, then $x_v<x_b$.
\end{fact}
This relationship turns out to extend to all vertices in the alternating path, giving the following observation. 
\begin{fact}[Backups in Alternating Path, \cite{0.560Ranking} Lemma 4.5]
\phantomsection
\label{Lem:Backup_in_alt_path}
  Fix $\vecx$ and an arbitrary vertex $v$. Suppose $\AP(\vecx,\vecx_{\shortminus v})=(u_0,...,u_k)$. For each odd $i<k$, $u_{i+1}$ is the backup of $u_i$ with respect to $\M(\vecx)$. For each even $2\leq i<k$, $u_{i+1}$ is the backup of $u_i$ with respect to $\M(\vecx_{\shortminus v})$. For odd (respectively, even) $k$, $u_k$ has no backup in the matching $\M(\vecx)$ (respectively, $\M(\vecx_{\shortminus v})$).
\end{fact}
This relation between the backups and the alternating path is proved by the following fact. 
\begin{fact}[Worse Match is always the Backup, \cite{0.560Ranking} Fact 4.4]
\phantomsection
\label{Lem:worse_match_is_always_backup}
    Fix two distinct vertices $u,v$. Suppose $u$ has a backup $b$ with respect to $\vecx$ (respectively, $\vecx_{\shortminus v}$). If $u$ becomes worse off by removing (inserting) $v$, then $u$ is matched to $b$ in $\M(\vecx_{\shortminus v})$ ($\M(\vecx)$). If $u$ has no backup with respect to $\vecx$ (respectively, $\vecx_{\shortminus v}$), then it becomes unmatched in the worse-off matching.
\end{fact}
Next we move to facts about victims and blockers.
\begin{fact}[Unique Victim]
\phantomsection
\label{Lem:unique_victim}
    Fix $\vecx$ and an arbitrary vertex $v$. It has a victim $w$ iff the alternating path $\AP(\vecx,\vecx_{\shortminus v})$ has even length $k\geq 2$ with $u_k=w$. As a consequence, each blocker has a unique victim.
\end{fact}
The next two facts identify blocker and victim pairs in an alternating path.
\begin{fact}[Blockers in Alternating Path: Even, \cite{0.560Ranking} Lemma 4.7]
\phantomsection
\label{Lem:Blocker_in_alt_path_even}
    Fix $\vecx$ and an arbitrary vertex $v$. Suppose the alternating path $\AP(\vecx,\vecx_{\shortminus v})=(u_0,...,u_k)$ has even length $k\geq 2$. Then $u_k$ is unmatched in $\M(\vecx)$ and $u_i$ is a blocker of $u_k$ for all even $i<k$.
\end{fact}

\begin{fact}[Blockers in Alternating Path: Odd, \cite{0.560Ranking} Lemma 4.8]
\phantomsection
\label{Lem:Blocker_in_alt_path_odd}
    Fix $\vecx$ and an arbitrary vertex $v$. Suppose the alternating path $\AP(\vecx,\vecx_{\shortminus v})=(u_0,...,u_k)$ has even length $k\geq 2$. Suppose further that the unmatched vertex $u=u_k$ is a neighbor of $v$. Then for any $y\in[0,1)$, if $v$ is unmatched in $\M(\vecx_{\shortminus v}(y))$, then every odd-indexed vertex $u_i$ is a blocker of $v$ in $\M(\vecx_{\shortminus v}(y))$.

    Suppose $\AP(\vecx,\vecx_{\shortminus v})=(u_0,...,u_k)$ has $u_j=u\in N(v)$ for some even $j<k$. Then for any $y\in [0,x_{u_{j+1}})$, if $v$ is unmatched in $\M(\vecx_{\shortminus v}(y))$, then every odd-indexed vertex $u_i$ with $i<j$ is a blocker of $v$ in $\M(\vecx_{\shortminus v}(y))$.
\end{fact}
The even-indexed blockers are somewhat relatively easy to understand. If we pick an arbitrary vertex $v$ and realize that removing it causes a vertex $u_k$ to become re-matched, then we could remove any other even-indexed vertex along the alternating path to rematch $u_k$ as well. 

The odd-indexed blockers are somewhat intricate. We could view this fact as a pairing between two rank vectors. One is $\vecx$, where $v$ blocks a neighbor $u$ (this corresponds to the first case of \cref{Lem:Blocker_in_alt_path_odd}). The other rank vector $\vecx_{\shortminus v}(y)$ is the same rank vector as $\vecx$ except with $v$ permuted to rank $y$. If $y$ is a less favorable rank that causes $v$ to be unmatched, then we have that any odd-indexed vertex in the alternating path $\AP(\vecx,\vecx_{\shortminus v})$ is a blocker of $v$. The second case is when $v$ did not block $u$ but made it match to a worse vertex compared to the matching where $v$ is not present. Then $v$ (when unmatched in $\M(\vecx_{\shortminus v}(y))$) is a victim of the odd vertices before $u=u_j$, provided that it is better than the backup of $u$ in $\M(\vecx_{\shortminus v})$ (which is $u_{j+1}$). 

We also have the following weaker version of \cref{Lem:Blocker_in_alt_path_odd}, which does not require a pairing argument.
\begin{fact}[Blocker of Unmatched Neighbor, \cite{0.560Ranking} Fact 4.9]
\phantomsection
\label{Lem:blocker_of_unmatched_neighbor}
    Fix $\vecx$. Suppose $(u,v)\in E$ with $u$ matched to a vertex $w$ and $v$ unmatched. Suppose either of the following conditions holds.
    \begin{itemize}
        \item $u$ has no backup with respect to $\M(\vecx_{\shortminus v})$.
        \item The backup $b$ of $u$ with respect to $\M(\vecx_{\shortminus v})$ is worse than $v$, i.e. $x_v<x_b$.
    \end{itemize}
    Then $w$ is a blocker of $v$.
\end{fact}

\subsection{Insertion and Deletion of a Vertex $w$}
We next state a few lemmas regarding inserting and deleting an individual vertex.
\begin{lemma}[Basic Matching Properties: Inserting, \cite{0.560Ranking} Facts 5.4 and 5.17]
\phantomsection
\label{Lem:basic_matching_property_inserting}
Let $(u,w)$ be an edge in $E$. Fix a rank vector $\vecx_{\shortminus w}$. Let $v$ be the match of $u$ with respect to $\M(\vecx_{\shortminus w})$, if it exists. Suppose we reintroduce $w$ at rank $y$ into $\vecx_{\shortminus w}$. We have the following matching guarantees.
\begin{enumerate}
    \item If $u$ is unmatched in $\M(\vecx_{\shortminus w})$, or $w$ is better than $v$, that is, $y<x_v$, then $w$ is always matched in $\M(\vecx_{\shortminus w}(y))$ and its match is at least as good as $u$. I.e., the match of $w$ has rank $\leq x_u$.
    \item If $y>x_u$, then $u$ is not worse off after reintroducing $w$ (in $\M(\vecx_{\shortminus w}(y))$).
    \item If $u$ is made worse off by introducing $w$, then $w$ is matched in $\M(\vecx_{\shortminus w}(y))$ and its match is at least as good as $v$.
\end{enumerate}
\end{lemma}
These basic matching properties entail the following exact description of the match of $w$ when inserted.
\begin{lemma}[Matching Description by Min-rank Candidate]
\phantomsection
\label{Lem:matching_description_by_min_rank_candidate}
Fix a rank vector $\vecx_{\shortminus w}$. Suppose we reintroduce $w$ at rank $y$ into $\vecx_{\shortminus w}$. We say a vertex $v\in N(w)$ is a candidate match of $w$ at rank $y$ if either $v$ is unmatched in $\M(\vecx_{\shortminus w})$ or its match in $\M(\vecx_{\shortminus w})$ has rank $>y$. We use $\CM_{\vecx_{\shortminus w}}(y)$ to represent the set of candidate matches; i.e.,
$$\CM_{\vecx_{\shortminus w}}(y)=\{v\mid \text{$v$ is a candidate match of $w$ at rank $y$}\}.$$
We have that $w$ is matched to the smallest-ranked candidate match in $\M(\vecx_{\shortminus w}(y))$. That is
$$\text{match of $w$ in $\M(\vecx_{\shortminus w}(y))$}=\argmin_{v}\{x_v\mid v\in \CM_{\vecx_{\shortminus w}}(y)\}.$$
As a consequence, $w$ is unmatched in $\M(\vecx_{\shortminus w}(y))$ iff $\CM_{\vecx_{\shortminus w}}(y)=\emptyset$.
\end{lemma}
Intuitively, the set of candidate matches of $w$ at rank $y$ consists of all the neighbors of $w$ whose current match is worse than $w$. It makes sense that all of them would prefer $w$ over their current match. The above lemma states that the match of $w$ is exactly the best among these vertices.
\begin{lemma}[Basic Matching Properties: Removing]
\phantomsection
\label{Lem:basic_matching_property_removing}
    Fix a rank vector $\vecx$ and a vertex $w$. If $w$ is not matched in $\M(\vecx)$, then removing it does not affect the matching, that is, $\M(\vecx)=\M(\vecx_{\shortminus w})$. If $w$ is matched to $v$ in $\M(\vecx)$, then removing them together does not affect the matching, that is, $\M(\vecx)=\M(\vecx_{\shortminus vw})\cup\{(v,w)\}$. If only $w$ is removed, then 
    \begin{enumerate}
        \item If a vertex $u\neq w$ becomes better off in $\M(\vecx_{\shortminus w})$, then $x_u>x_w$. Further, the better match of $u$ in $\M(\vecx_{\shortminus w})$ has rank $\geq x_v$.
        \item If a vertex $u\neq w$ becomes worse off in $\M(\vecx_{\shortminus w})$, then $x_u\geq x_v$. Further, the worse match of $u$ in $\M(\vecx_{\shortminus w})$ (if it is matched) has rank $> x_w$.
    \end{enumerate}
\end{lemma}

\subsection{Basic Monotonicity Properties}
We here state the basic monotonicity properties with respect to demoting the rank of a vertex.
\begin{fact}[Worse Vertex has Worse Match, \cite{0.560Ranking} Fact 5.4]
\phantomsection
\label{lemma:worse_vertex_worse_match}
    Fix a vertex $v$ and a rank vector $\vecx_{\shortminus v}$. Let $x<y$ be two ranks in $[0,1)$. We have the following properties:
    \begin{itemize}
        \item If $v$ is unmatched in $\M(\vecx_{\shortminus v}(x))$, then it is also unmatched in $\M(\vecx_{\shortminus v}(y))$.
        \item If $v$ is matched to a vertex of rank $x_w$ in $\M(\vecx_{\shortminus v}(x))$, then its match in $\M(\vecx_{\shortminus v}(y))$ (if it is matched at all) has rank $\geq x_w$.
    \end{itemize}
\end{fact}
Intuitively, this fact states that when all other ranks are fixed, demoting the rank of a vertex $v$ can only make its match worse.

\begin{fact}[Monotonicity of Match Before Backup]
\phantomsection
\label{lemma:same_match_before_backup}
Fix $u\in V$ and a rank vector $\vecx$. Suppose $u$ is matched to a vertex $v$ at rank $x_v$. Demoting the rank of $v$ does not affect the matching unless the new rank of $v$ is worse than the backup of $u$ with respect to $\M(\vecx)$. That is, if $u$ has a backup $b$ at rank $x_b$ with respect to $\M(\vecx)$, then 
$$\M(\vecx)=\M(\vecx_{\shortminus v}(y))\text{ for any }y\in[x_v,x_b).$$
If $u$ has no backup, then
$$\M(\vecx)=\M(\vecx_{\shortminus v}(y))\text{ for any }y\in[x_v,1).$$
\end{fact}
Intuitively, this fact states that when $u$ is matched to a vertex $v$, demoting the rank of $v$ will leave the matching unchanged unless the new rank of $v$ is worse than the rank of $u$'s backup.
    
\section{LP Setting and Coarse Profile Probabilities}
\phantomsection
\label{sec:LP_setting_and_coarse_profile_probability}
In this paper, instead of adopting the randomized primal-dual framework commonly used in the most  recent analyses of randomized greedy matching (see \cite{0.521Franking,0.531RDO,0.546Ranking,0.560Ranking} and references therein), we go back to using only probability variables describing different match events, similar to \cite{0.696Ranking_Bipartite}. 

By \cref{Lem:perfect_matching_assumption}, we assume $G=(V,E)$ contains a perfect matching $\opt$ of size $\frac{|V|}{2}$. Let $u$ be a uniform random vertex in $V$. Then we can argue that the approximation ratio $\alpha$ of \ranking{} on $G$ is exactly $\pr{\text{$u$ is matched}}$ by the following reasoning.
$$\alpha=\frac{\ev_{\vecx}[|\M(\vecx)|]}{|\opt|}=\frac{1/2\cdot\ev_{\vecx}[\sum_{v\in V}\mathbf{1}{\{\text{$v$ is matched}\}}]}{|V|/2}=\frac{\sum_{v\in V}\pr{v \text{ is matched}}}{|V|}=\pr{u\text{ is matched} }.$$
The last equality holds because $u$ is a uniform random vertex in $V$ and we assumed that $|\opt|=|V|/2$ by the perfect matching assumption. We would construct a factor-revealing LP whose optimum objective value provides a lower bound for $\pr{u\text{ is matched} }$. 

\paragraph{Another equivalent view.} By uniformly choosing $u$ at random, we also get the following equivalent view. Let $\mathcal{E}(v)$ be an event for a vertex $v$. When we sample $u$ uniformly at random, we have
$$\pr{\mathcal{E}(u)}=\frac{1}{|V|}\ev\bigg[\sum_{v\in V}\mathbf{1}_{\mathcal{E}(v)}\bigg].$$
That is, the probability for a uniform random vertex $u$ to satisfy $\mathcal{E}(u)$ is the expected number of vertices $v$ in $V$ that satisfy $\mathcal{E}(v)$, normalized by $\frac{1}{|V|}$. Whenever $\mathcal{E}(u)$ implies some event $\mathcal{E}'(v)$ on another vertex $v$, which might depend on $u$, as long as the mapping $u\mapsto v$ is injective, we could deduce a probability statement about $\mathcal{E}'(u)$ itself. This is because the injective mapping provides a lower bound on the expected number of vertices $v\in V$ satisfying $\mathcal{E}'(v)$. For example, fix $\vecx$ and suppose 
$$\mathcal{E}(u):=u\text{ has rank $x_{u}\in[a,b)$ and is matched to a vertex $v$ with rank $x_v\in[c,d)$ in $\M(\vecx)$.}$$
This induces an injective mapping $u\mapsto v$ from $\{u\in V\mid \mathcal{E}(u)\}\to\{v\in V\mid \mathcal{E}'(v)\}$ where
$$\mathcal{E}'(v):=v\text{ has rank $x_v\in[c,d)$ and is matched to a vertex $u$ with rank $x_u\in[a,b)$ in $\M(\vecx)$.}$$
 Suppose $\pr{\mathcal{E}(u)}=p$. Then it immediately implies that $\pr{\mathcal{E}'(u)}\geq p$. This is simply because the injective mapping gives
$$\left|\{u\in V\mid \mathcal{E}(u)\}\right|\leq \left|\{u\in V\mid \mathcal{E}'(u)\}\right| \quad\Longrightarrow \quad p=\frac{1}{|V|}\ev\bigg[\sum_{u\in V}\mathbf{1}_{\mathcal{E}(u)}\bigg]\leq \frac{1}{|V|}\ev\bigg[\sum_{u\in V}\mathbf{1}_{\mathcal{E}'(u)}\bigg].$$
This is an important view to keep in mind when we introduce a family of symmetrical constraints in \cref{sec:symmetrical_constraints}; and it is the key view that underlies the analysis of \cite{0.696Ranking_Bipartite}, which allows their work and this work to surpass the $1-1/e$ barrier.

\paragraph{Profile} Fix an arbitrary perfect matching $\opt$ of $G$, a uniform random vertex $u$ and a rank vector $\vecx$. We would like to record sufficient information so that we could reason and provide lower bounds for the probabilities. The more details we record, the stronger the bound we could implement. We record the following triplets of ranks.
$$\underbrace{(x_u,x_v,x_b)}_{\text{profile of $u$ in $\M(\vecx_{\shortminus u^*})$}},
\quad
\underbrace{(x_{u^*},x_{v^*},x_{b^*})}_{\text{profile of $u^*$ in $\M(\vecx)$}},
\quad
\underbrace{(x_u,x_{v'},x_{b'})}_{\text{profile of $u$ in $\M(\vecx)$}}.
\quad
$$
Let $[0,1)_{\bot}=[0,1)\cup\{\bot\}$ where $\bot$ is used to designate an undefined value. We define \emph{profile} formally as follows.
\begin{definition}[Profile]
    Fix a vertex $w$ and a rank vector $\vecx$. The profile of $w$ is a triplet $(x,y,z)\in [0,1)\times[0,1)_{\bot}\times[0,1)_{\bot}$, with the following interpretation.
    \begin{itemize}
        \item $x$ is the rank of $w$.
        \item $y$ is the rank of the match of $w$ in $\M(\vecx)$. If $w$ is not matched, then $y=\bot.$
        \item $z$ is the rank of the backup of $w$ in $\M(\vecx)$. If $w$ has no backup, then $z=\bot.$
    \end{itemize}
\end{definition}
In our paper, we are interested in the three profiles listed above. For ease of understanding, we note what these vertices actually refer to. 
\begin{definition}
\phantomsection
\label{Lem:vertex_convention}
  In this paper, we maintain the following convention with respect to the following vertices when they appear in probability variables.
  \begin{itemize}
    \item  $u$ is the vertex chosen uniformly at random.
    \item $u^*=\opt(u)$ is the match of $u$ in $\opt$.
    \item  $v$ is the match of $u$ in $\M(\vecx_{\shortminus u^*})$.
    \item $b$ is the backup of $u$ in $\M(\vecx_{\shortminus u^*})$.
    \item $v^*$ is the match of $u^*$ in $\M(\vecx)$.
    \item $b^*$ is the backup of $u^*$ in $\M(\vecx)$.
    \item $v'$ is the match of $u$ in $\M(\vecx)$.
    \item $b'$ is the backup of $u$ in $\M(\vecx)$.
\end{itemize}
\end{definition}
\textbf{We note that the superscript $*$ only represents the perfect match of a vertex when attached to $u$, not to any other vertex. For example, $v^*$ is not necessarily $\opt(v)$. Similarly, $b^*$ is not necessarily $\opt(b)$.}

However, it is too expensive for us to record all of them simultaneously. After we specify the factor-revealing LP, we will perform a numerical approximation. Here, we have $8$ different random values that could vary. In the final LP, such a large number of variables significantly limits its scalability. Thus, we record projections of these profile triplets and cast constraints between the projections so that we could still reason about different events while keeping the strength of our analysis.

\paragraph{Discretization}
A finite-size LP does not support initializing a probability density variable for each real-valued profile, which is supported on an uncountable set. To address this, we discretize $[0,1)$ into uniform length intervals. Fix $n>0$. We split $[0,1)$ into a disjoint union of intervals $[\frac{i-1}{n},\frac{i}{n})$ for $i\in[n]$. We say that a vertex $u$ has rank $i$ if its real-valued rank $x_u$ falls in $[\frac{i-1}{n},\frac{i}{n})$.

Now we can see that if we were to record the three profiles, we would need $O(n^8)$ variables, which scales poorly with $n$. In comparison, \cite{0.546Ranking,0.560Ranking} both produce an LP of size $O(n^4)$. In our final LP, we would at most record four different ranks among the profile triplets\footnote{In some of the LP variables, we record additional rank information for vertices not designated here. Our final LP has $\Theta(n^6)$ variables.}. 

\subsection{Coarse Profile Probability}
To start with, we introduce three families of coarse profile probability variables, each of which contains rank information of three vertices. Let $[n]_{\bot}=[n]\cup\{\bot\}$ and we assume the convention $n<\bot$. The coarse profiles are defined as follows. Throughout the paper, we will provide valid index ranges for all the probability variables we define. \textbf{Whenever we invoke a probability variable that does not have a valid index, we assume that probability is $0$. Also we impose $0$ as a lower bound for all variables defined in our LP.} 
\begin{definition}[Coarse Profile Probability]
\phantomsection
\label{def:coarse_profile}
    Let $i_u,i_v,i_b,i_{v'},i_{b'},i_{u^*}$ be the ranks of $u,v,b,v',b',u^*$. We define the following families of probability variables.
\begin{align*}
    &\prminusus{(i_u,i_v,i_b)}
    \quad \text{for }(i_u,i_v,i_b)
    \in [n]\times[n]_\bot^2
    \text{ s.t. }i_v\leq i_b\\
    &\pr{(i_u,i_{v'},i_{b'})}
    \quad \text{for }(i_u,i_{v'},i_{b'})
    \in [n]^2\times[n]_\bot
    \text{ s.t. }i_{v'}\leq i_{b'}    &\tag{V1}\\
    &\pr{(i_u,i_{v'})(i_{u^*})}
    \quad \text{for }(i_u,i_{v'},i_{u^*})
    \in [n]^3.
    \label{var:coarse_profile}
\end{align*}
Each of them represents the following probability:
\begin{itemize}
    \item $\prminusus{(i_u,i_v,i_b)}:=\pr{\text{$u$ has profile $(i_u,i_v,i_b)$ with respect to $\M(\vecx_{\shortminus u^*})$}}$.
    \item $\pr{(i_u,i_{v'},i_{b'})}:=\pr{ \text{$u$ has profile $(i_u,i_{v'},i_{b'})$ with respect to $\M(\vecx)$}}$.
    \item $\pr{(i_u,i_{v'})(i_{u^*})}:=\pr{\text{$u$ is matched to $v'$ in $\M(\vecx)\;\wedge\;$ $u,v',u^*$ have ranks $i_u,i_{v'},i_{u^*}$ respectively}}$.
\end{itemize}
We call the triplet $(i_u,i_{v},i_b)$ the coarse profile of $u$ when $u^*$ is removed. And we call the latter two profiles the final matching coarse profiles of $u$ as they indicate the matching status of $u$ in $\M(\vecx)$, when $u^*$ is inserted.
\end{definition}
It is very useful to condition on each fixed profile of $u$ with respect to $\M(\vecx_{\shortminus u^*})$. Such conditioning provides us with enough information to reason about the matching results when $u^*$ is inserted at different rank values. Later, we will partition each $\prminusus{(i_u,i_v,i_b)}$ into more detailed profile probability variables. Those more finely partitioned variables will further induce bounds on the other two classes of coarse profiles, which record the matching result of $\M(\vecx)$.

With the coarse profiles, we are able to state the LP objective and provide the first collection of constraints.
\begin{constraint}[LP Objective]
    The LP objective is
    \begin{align*}
        \min\quad \sum_{\substack{(i_u,i_{v'},i_{b'})\in [n]^2\times[n]_{\bot}\\i_{v'}\leq i_{b'}}}\pr{(i_u,i_{v'},i_{b'})}  \tag{Objective}
    \end{align*}
    The objective provides a lower bound for $\pr{\text{$u$ is matched}\;}$.
\end{constraint}
\begin{proof}
    If $u$ is matched in $\M(\vecx)$, then it is matched to some $v'$ with rank $i_{v'}\in[n]$, and its backup $b'$ has a rank in $[i_{v'},n]\cup \{\bot\}$. Thus, the sum of the designated coarse probability variables is exactly $\pr{\text{$u$ is matched}}$.
\end{proof}

\begin{constraint}
\phantomsection
\label{constraint:coarse_profile_partition_whole_event_space}
The values of the three families of coarse profile probabilities satisfy
$$ \prminusus{(i_u,i_v,i_b)}\leq \frac{1}{n},\quad  \pr{(i_u,i_{v'},i_{b'})}\leq \frac{1}{n},\quad  \pr{(i_u,i_{v'})(i_{u^*})}\leq \frac{1}{n^2}.$$
For each $i_u\in[n]$, we have
\begin{align*}
    \sum_{i_{v}\leq i_b} \prminusus{(i_u,i_v,i_b)}=\pr{\text{$u$ has rank $i_u$}}=\frac{1}{n}.\tag{C1}
\end{align*}
For each fixed $(i_u, i_{v'})\in[n]^2$, we have
\begin{align*}
  \sum_{i_{b'}\geq i_{v'}}\pr{(i_u,i_{v'},i_{b'})}=\sum_{i_{u^*}\in[n]}\pr{(i_u,i_{v'})(i_{u^*})}.\tag{C2}  
\end{align*}
\end{constraint}
\begin{proof}
    The first set of constraints bounds the value range of the coarse probability variables. Using the fact that a vertex has exactly $\frac{1}{n}$ probability of having rank $i$ for each $i\in[n]$, we can easily derive these bounds from the definition of these variables.

    (C1) expresses that conditioning on $u$ having rank $i_u$, the profile of $u$ has to be $(i_u,i_v,i_b)$ for some $i_v\leq i_b$. Note that there are three forms of profiles here: $(i_u,\bot,\bot),\;(i_u,i_v,\bot),\text{ and }(i_u,i_v,i_b)$ for $i_v\leq i_b$ both integers in $[n]$. The first accounts for the probability that $u$ is unmatched in $\M(\vecx_{\shortminus u^*})$. The second accounts for the case that $u$ is matched in $\M(\vecx_{\shortminus u^*})$ but has no backup. The third accounts for the case that $u$ is matched to a vertex at rank $i_v$ and has a backup at rank $i_b$. By \cref{Lem:backup_has_large_rank}, we always have $x_v<x_b$, and hence it always holds that $i_v\leq i_b$. The above cases partition the event: $u$ has rank $i_u$, which has probability $\frac{1}{n}$.

    For (C2), by \cref{Lem:backup_has_large_rank}, both the LHS and the RHS give the probability
    $$\pr{\text{$u$ with rank $i_u$ is matched to a vertex with rank $i_{v'}$ in $\M(\vecx)$}}$$
    with the restriction on $i_{b'}\geq i_{v'}$ again because backups (including $i_{b'}=\bot$) are worse than $v'$.
\end{proof}
\section{Detailed Profile Probabilities}
\phantomsection
\label{sec:detailed_profiles}
Knowing the profile information $(i_u,i_v,i_b)$ with respect to $\M(\vecx_{\shortminus u^*})$ gives us abundant information to deduce the matching outcome when $u^*$ is introduced. Our next step is to further partition the coarse probabilities $\prminusus{(i_u,i_v,i_b)}$ into more detailed profiles, recording the rank of $u^*$ when introduced, the rank of its potential match, and some other case-specific information. \textbf{In this section, we assume all $i$-indexed ranks range in $[n]$ and do not take the value $\bot$.} This is because cases involving $\bot$ often structurally differ from other cases, hence requiring different case studies, so it is cleaner to isolate the $\bot$ cases.
\subsection{Detailed Profiles Partition of $\prminusus{(i_u,\bot,\bot)}$}
\begin{definition}
\phantomsection
\label{def:detailed_profile_u_bot_bot}
    For each fixed $i_u,i_{u^*}\in [n]$, we introduce the following detailed profiles:
    \begin{align*}
        &1.\;\pr{(i_u,\bot,\bot)(i_{u^*},i_{v^*})(i_u,\bot)} &&\forall i_{v^*}\leq i_u,\\
        &2.\;\pr{(i_u,\bot,\bot)(i_{u^*},i_{v^*})(i_u,[i_{u^*},n])} &&\forall i_{v^*}\leq i_u, &\tag{V2}\\
        &3.\;\prpf{(i_u,\bot,\bot)(i_{u^*})}.
    \end{align*}
Let $\mathcal{E}$ be the event that $u$ has profile $(i_u,\bot,\bot)$ with respect to $\M(\vecx_{\shortminus u^*})\;\wedge$ $u^*$ has rank $i_{u^*}$.  Each of them represents the probability of the event $\mathcal{E}\wedge \mathcal{E}_i$ where $\mathcal{E}_1,\mathcal{E}_2,\mathcal{E}_3$ are the following events:
\begin{itemize}
    \item $\mathcal{E}_1:= \text{$u^*$ is matched to a vertex at rank $i_{v^*}$ in $\M(\vecx)$}
    \text{$\;\wedge\; u$ is unmatched in $\M(\vecx)$}$.
    \item $\mathcal{E}_2:= \text{$u^*$ is matched to a vertex $v^*\neq u$ at rank $i_{v^*}$ in $\M(\vecx)\;\wedge$}\\
\text{$    \quad\quad\;\;\; u$ is matched to a vertex at rank $i\in[i_{u^*},n]$ in $\M(\vecx)$}$.
    \item $\mathcal{E}_3:= \text{$u^*$ is matched to its perfect match $u$ in $\M(\vecx)$}$.
\end{itemize}    
\end{definition}
These three detailed profiles are all the possible outcomes of $\mathcal{E}$. We introduce the following constraint.
\begin{constraint}
\phantomsection
\label{constarint:partition_of_u_bot_bot}
For each $i_u,i_{u^*}\in[n]$, we have
\begin{align*}
    \frac{1}{n}\cdot\prminusus{(i_u,\bot,\bot)}=&\sum_{i_{v^*}\leq i_u } \pr{(i_u,\bot,\bot)(i_{u^*},i_{v^*})(i_u,\bot)}\\
    &+\sum_{i_{v^*}\leq i_u}\pr{(i_u,\bot,\bot)(i_{u^*},i_{v^*})(i_u,[i_{u^*}, n])}&\tag{C3}\\
    &+ \;\prpf{(i_u,\bot,\bot)(i_{u^*})}
\end{align*}
\end{constraint}
\begin{proof}
    Since $u^*$ has $\frac{1}{n}$ probability of realizing rank $i_{u^*}$, the LHS value is the probability of $\mathcal{E}$, as the rank of $u^*$ is independent of the profile of $u$ in $\M(\vecx_{\shortminus u^*})$. When $u^*$ is inserted, by \cref{Lem:basic_matching_property_inserting}, property 1, $u^*$ is guaranteed to be matched with some vertex $v^*$ with rank $x_{v^*}\leq x_u$, and hence its rank satisfies $i_{v^*}\leq i_{u}$. After isolating the case where $u^*$ is matched exactly to $u$ as the $\mathcal{E}_3$ event, we are left with $\mathcal{E}_1$, where $u$ is unmatched in $\M(\vecx)$, and $\mathcal{E}_2$, where $u$ is matched but not to $u^*$. Note that by the alternating path lemma (\cref{Lem:alternating_path}), the fact that $u$ changes from being unmatched to being matched in $\mathcal{E}_2$ implies that it is an odd-indexed vertex along the alternating path $\AP(\vecx,\vecx_{\shortminus u^*})$, and hence its match in $\M(\vecx)$ is the preceding even-indexed vertex in the alternating path, which, by monotonicity (property 3), has rank $\geq x_{u^*}$. Thus we are always guaranteed that the match of $u$ in $\M(\vecx)$ has rank in $[i_{u^*},n]$.
\end{proof}
\subsection{Detailed Profiles Partition of $\prminusus{(i_u,i_v,\bot)}$}

\begin{definition}
\phantomsection
\label{def:detailed_profile_u_v_bot}
    For each fixed $i_u,i_v\in [n]$, we introduce the following detailed profiles:
    \begin{align*}
        &1.\;\prpf{(i_u,i_v,\bot)(i_{u^*})} && i_{u^*}\leq i_{v},\\
        &2.\;\pr{(i_u,i_v,\bot)(i_{u^*},\bot)} && i_{v}\leq i_{u^*},\\
        &3.\;\pr{(i_u,i_v,\bot)(i_{u^*},[n])(i_u,[n])} &&\text{all } i_{v}, i_{u^*}\\
        &4.\;\prshort{(i_u,i_v,\bot)(i_{u^*})} && i_v,i_{u^*} \text{ both }\leq i_{u} \tag{V3}\\
        &5.\;\prequal{(i_u,i_v,\bot)(i_{u^*},i_{v^*})(i_{u_2})} && i_{u^*}\leq i_{u_2}\leq i_u,\;\; i_{v^*}\leq \min(i_{u},i_v)\\
        &6.\;\prlarger{(i_u,i_v,\bot)(i_{u^*},i_{v^*})(i_{u_2})} && i_{u^*}\leq i_{u_2}< i_u,\;\; i_{v^*}\leq \min(i_{u},i_v)\\
        &7.\;\problivious{(i_u,i_v,\bot)(i_{u^*},i_{v^*})} && \text{all }i_v,i_{u^*},i_{v^*}
    \end{align*}
Let $\mathcal{E}$ be the event: $u$ has profile $(i_u,i_v,\bot)$ with respect to $\M(\vecx_{\shortminus u^*})\;\wedge$ $u^*$ has rank $i_{u^*}$. Let the alternating path $\AP(\vecx,\vecx_{\shortminus u^*})$ be $(u_0,...,u_k)$. Each of them represents the probability of the event $\mathcal{E}\wedge \mathcal{E}_i$ where $\mathcal{E}_i$ are the following events:
\begin{itemize}
    \item $\mathcal{E}_1:= \text{$u^*$ is matched to $u$ in $\M(\vecx)$}$.
    \item $\mathcal{E}_2:= \text{$u^*$ is unmatched in $\M(\vecx)$}$.
    \item $\mathcal{E}_3:= \text{both $u$ and $u^*$ are matched in $\M(\vecx)$, but not to each other}$.
    \item $\mathcal{E}_4:= \text{$u^*$ causes an alternating path of length $2$ that unmatches $u$}$.
    \item $\mathcal{E}_5:= \text{$u^*$ causes an alternating path of length $>2$ that unmatches $u$. In the alternating path}$,\\
    \hspace*{3em} $u_1=v^*$ has rank $i_{v^*}$, and both $u_2$ and $u_{k-2}$ have equal (discretized) rank $i_{u_2}$.
    \item $\mathcal{E}_6:= \text{$u^*$ causes an alternating path of length $>2$ that unmatches $u$. In the alternating path}$,\\
    \hspace*{3em} $u_1=v^*$ has rank $i_{v^*}$, $u_2$ has rank $i_{u_2}$, and $u_{k-2}$ has a larger rank $>i_{u_2}$.
    \item $\mathcal{E}_7:= \text{$u^*$ is matched to a vertex of rank $i_{v^*}$ in $\M(\vecx)$}$.\\
    \hspace*{3em}We are oblivious to the final matching status of $u$ in $\M(\vecx)$.
\end{itemize}   
We also include one extra accumulation probability
\begin{align*}
    8.\;\pr{(i_u,[n],\bot)(i_{u^*},i_{v^*})(i_{u},\bot)}, && i_{v^*},i_{u^*} \text{ both }\leq i_{u}.
\end{align*}
It represents the probability of the event $\mathcal{E}_8$ where $u$ with rank $i_u$ is matched before introducing $u^*$, but becomes unmatched after $u^*$ gets introduced, and $u^*$ is matched to $v^*$ in $\M(\vecx)$, with ranks $i_{u^*}$ and $i_{v^*}$, respectively.
\end{definition}
We note that all of these probabilities have values in $[0,\frac{1}{n^2}]$, as $\frac{1}{n^2}$ is a simple probability upper bound for $u$ and $u^*$ to take values $i_u,i_{u^*}$ respectively. The probabilities $1-6$ form a partition of $\prminusus{(i_u,i_v,\bot)}$, and we introduce the following constraint:
\begin{constraint}
\phantomsection
\label{constarint:partition_of_u_v_bot}
For each $i_u,i_v,i_{u^*}\in[n]$, we have
\begin{align*}
    \frac{1}{n}\cdot\prminusus{(i_u,i_v,\bot)}
    =&\prpf{(i_u,i_v,\bot)(i_{u^*})}+\pr{(i_u,i_v,\bot)(i_{u^*},\bot)}\\
    &+\pr{(i_u,i_v,\bot)(i_{u^*},[n])(i_u,[n])}&\tag{C4}\\
    &+\prshort{(i_u,i_v,\bot)(i_{u^*})}\\
    &+\sum_{i_{v^*}=1}^{\min(i_u,i_v)}\sum_{i_{u_2}=i_{u^*}}^{i_u}\prequal{(i_u,i_v,\bot)(i_{u^*},i_{v^*})(i_{u_2})}\\
    &+\sum_{i_{v^*}=1}^{\min(i_u,i_v)}\sum_{i_{u_2}=i_{u^*}}^{i_u-1}\prlarger{(i_u,i_v,\bot)(i_{u^*},i_{v^*})(i_{u_2})}
\end{align*}
\end{constraint}
\begin{proof}
    The LHS probability indicates the probability of $\mathcal{E}$. The RHS sums up probabilities $1-6$ over their supports. We need to show that these supports exactly partition $\mathcal{E}$. We first note that \ranking{} is a greedy matching process, and hence one of the vertices must be matched.

    We start with the case where both $u$ and $u^*$ are matched. This case is split into disjoint cases $\mathcal{E}_1$ and $\mathcal{E}_3$. Note that for $u^*$ to be matched to $u$, the alternating path $\AP(\vecx,\vecx_{\shortminus u^*})$ needs to have the first three vertices $u^*,u,v$ respectively. By the monotonicity of the alternating path (\cref{Lem:alternating_path}, property 3), this implies $i_{u^*}\leq i_v$. Hence the indexing is valid.
    
    The case where $u^*$ is unmatched while $u$ remains matched is the event $\mathcal{E}_2$. For this case to happen, \cref{Lem:basic_matching_property_inserting}, property 1 requires $u^*$ to be a worse vertex than $v$, which requires $ i_v\leq i_{u^*}$.

    The remaining case is where $u^*$ is matched and $u$ is unmatched in $\M(\vecx)$. For this to happen, the alternating path needs to have the form $(u^*,...,v,u)$ with even length $k$. The length 2 case is recorded by $\mathcal{E}_4$. We further partition the case of alternating paths of length $>2$ into two sub-cases, where they differ by whether $u_2$ and $u_{k-2}$ have the same rank.

    Note that for cases $\mathcal{E}_4,\mathcal{E}_5,\mathcal{E}_6$ to happen, monotonicity requires $i_{u^*}\leq i_{u_2}\leq i_u$. Further, $v^*=u_1$ is the match of $u^*$ in $\M(\vecx)$; by the monotonicity property, it has rank $\leq i_{v}$ as $v$ is the last odd-indexed vertex. Also note that $u$ is unmatched in $\M(\vecx)$. Via the query-commit view, $(u,u^*)$ is queried at a time when $u^*$ is already matched. This implies $t_{uu^*}>t_{v^*u^*}$, and hence $i_{v^*}\leq i_u$. The above two facts give us the range bound $i_{v^*}\leq \min(i_{u},i_{v})$. In event $\mathcal{E}_4$, $v^*=v$ and hence this translates to $i_v\leq \min(i_u,i_v)$, which is $i_v\leq i_u$. This proves the index specifications for $\mathcal{E}_4,\mathcal{E}_5,\mathcal{E}_6$.
\end{proof}
Probabilities $7$ and $8$ are aggregated probability variables. We impose the following constraints on them:
\begin{constraint}
    For $i_u,i_v,i_{u^*},i_{v^*}$ such that $i_{u^*}<i_v$ and $i_{v^*}>i_u$:
    $$\problivious{(i_u,i_v,\bot)(i_{u^*},i_{v^*})} =0.$$
    For $i_u,i_v,i_{u^*}\in [n]^3$
    \begin{align*}
        \frac{1}{n}\cdot\prminusus{(i_u,i_v,\bot)}= \pr{(i_u,i_v,\bot)(i_{u^*},\bot)}+\sum_{i_{v^*}=1}^n\problivious{(i_u,i_v,\bot)(i_{u^*},i_{v^*})}\tag{C5}
    \end{align*}
    For $i_u,i_v,i_{u^*},i_{v^*}$ excluding $i_{u^*}<i_v$ and $i_{v^*}>i_u$:
    \begin{align*}
        \problivious{(i_u,i_v,\bot)(i_{u^*},i_{v^*})}
        \geq &\mathbf{1}_{\{i_{v^*}=i_u\}}\cdot\;\prpf{(i_u,i_v,\bot)(i_{u^*})}\\
    &+\mathbf{1}_{\{i_{v^*}=i_v\}}\cdot\prshort{(i_u,i_v,\bot)(i_{u^*})}\\
    &+\sum_{i_{u_2}=i_{u^*}}^{i_u}\prequal{(i_u,i_v,\bot)(i_{u^*},i_{v^*})(i_{u_2})}\tag{C6}\\
    &+\sum_{i_{u_2}=i_{u^*}}^{i_u-1}\prlarger{(i_u,i_v,\bot)(i_{u^*},i_{v^*})(i_{u_2})}
    \end{align*}
\end{constraint}
\begin{proof}
    The first constraint claims that it is impossible for $u^*$ to be better than $v$ (the match of $u$ in $\M(\vecx_{\shortminus u^*})$) while $u^*$ gets matched to a vertex worse than $u$ in $\M(\vecx)$. This property follows from \cref{Lem:basic_matching_property_inserting}, property 1 directly.

    Constraint C5 simply imposes that after inserting $u^*$, it is either unmatched (the first component of the RHS), or it is matched to $v^*$ with rank $i_{v^*}\in[n]$. Its correctness follows from the definition of these probability variables.

    Constraint C6 gives a lower bound for $\problivious{(i_u,i_v,\bot)(i_{u^*},i_{v^*})}$. We briefly explain each term on the RHS. The first term is the case where $u^*$ gets matched to $u$. When $i_u=i_{v^*}$, this case satisfies the condition that $u^*$ is matched to a vertex at $i_{v^*}$. Similarly, the second term accounts for the case where $\AP(\vecx,\vecx_{\shortminus u^*})=(u^*,v,u)$. If $i_{v^*}=i_v$, it also entails that $u^*$ gets matched to a vertex at $i_{v^*}$. The remaining two terms are just those cases where we explicitly write out $i_{v^*}$.
\end{proof}
\begin{constraint}
    For $i_u,i_{v^*},i_{u^*}$ s.t. both $i_{u^*}$ and $i_{v^*}$ are $\leq i_u$, we impose the following constraint.
    \begin{align*}
        \pr{(i_u,[n],\bot)(i_{u^*},i_{v^*})(i_{u},\bot)}=&\prshort{(i_u,i_{v^*},\bot)(i_{u^*})}\tag{C7}\\
        &+\sum_{i_v=i_{v^*}}^n\sum_{i_{u_2}=i_{u^*}}^{i_u} \prequal{(i_u,i_v,\bot)(i_{u^*},i_{v^*})(i_{u_2})}\\
        &+\sum_{i_v=i_{v^*}}^n\sum_{i_{u_2}=i_{u^*}}^{i_u-1} \prlarger{(i_u,i_v,\bot)(i_{u^*},i_{v^*})(i_{u_2})}
    \end{align*}
\end{constraint}
\begin{proof}
    $\pr{(i_u,[n],\bot)(i_{u^*},i_{v^*})(i_{u},\bot)}$ describes the cases where the introduction of $u^*$ causes $u$ to be unmatched, which are just the events $\mathcal{E}_4,\mathcal{E}_5$ and $\mathcal{E}_6$. We sum up all the valid indices over eligible $i_v$ and $i_{u_2}$. For the event $\mathcal{E}_4$ (the first term on the RHS), the match of $u^*$ is $v$, and hence to account for $u^*$ being matched to a vertex at $i_{v^*}$, we need $i_v=i_{v^*}$.
\end{proof}

\subsection{Detailed Profiles Partition of $\prminusus{(i_u,i_v,i_b)}$}
\begin{definition}
\phantomsection
\label{def:detailed_profile_u_v_b}
    For each fixed $i_u,i_v,i_b,i_{u^*}\in [n]$ s.t. $i_v\leq i_b$, we introduce the following detailed profiles:
    \begin{align*}
        &1.\;\prpf{(i_u,i_v,i_b)(i_{u^*})} && i_{u^*}\leq i_{v},\\
        &2.\;\prlo{(i_u,i_v,i_b)(i_{u^*},\bot)} && i_{b}\leq i_{u^*},\\
        &3.\;\prhi{(i_u,i_v,i_b)(i_{u^*},\bot)} && i_v\leq i_{u^*}\leq i_b, \tag{V4}\\
       &4.\;\pr{(i_u,i_v,i_b)(i_{u^*},[n])(i_u,i_b)} &&  i_{u^*}\leq i_u,\\
        &5.\;\pr{(i_u,i_v,i_b)(i_{u^*},[n])(i_u,[1,i_v])}
    \end{align*}
Let $\mathcal{E}$ be the event that $u$ has profile $(i_u,i_v,i_b)$ with respect to $\M(\vecx_{\shortminus u^*})\;\wedge$ $u^*$ has rank $i_{u^*}$. Each of them represents the probability of the event $\mathcal{E}\wedge \mathcal{E}_i$ where $\mathcal{E}_i$ are the following events:
\begin{itemize}
    \item $\mathcal{E}_1:= \text{$u^*$ is matched to $u$ in $\M(\vecx)$}$.
    \item $\mathcal{E}_2:= \text{$u^*$ is unmatched in $\M(\vecx)$}$; further, $x_b<x_{u^*}$, that is, $u^*$ is worse than $b$.
    \item $\mathcal{E}_3:= \text{$u^*$ is unmatched in $\M(\vecx)$}$; further, $x_b>x_{u^*}$, that is, $u^*$ is better than $b$.
    \item $\mathcal{E}_4:= \text{$u^*$ is matched in $\M(\vecx)$}$, and $u$ is matched to the backup $b$ (with respect to $\M(\vecx_{\shortminus u^*})$) in $\M(\vecx)$.
    \item $\mathcal{E}_5:= \text{$u^*$ is matched in $\M(\vecx)$}$, and $u$ is matched to a vertex $v'\neq u^*$ with rank $\leq x_v$ in $\M(\vecx)$.
\end{itemize}  
\end{definition}
We note that all of these probabilities have values in $[0,\frac{1}{n^2}]$. These probabilities form a partition of $\mathcal{E}$, and we introduce the following constraint:
\begin{constraint}
\phantomsection
\label{constarint:partition_of_u_v_b}
    For each fixed $i_u,i_v,i_b,i_{u^*}\in [n]$ s.t. $i_v\leq i_b$, we introduce the following constraint:
    \begin{align*}
        \frac{1}{n}\cdot \prminusus{(i_u,i_v,i_b)}=&\prpf{(i_u,i_v,i_b)(i_{u^*})}\tag{C8}\\
        &+\prlo{(i_u,i_v,i_b)(i_{u^*},\bot)}
        +\prhi{(i_u,i_v,i_b)(i_{u^*},\bot)}\\
        &+\pr{(i_u,i_v,i_b)(i_{u^*},[n])(i_u,i_b)}
        +\pr{(i_u,i_v,i_b)(i_{u^*},[n])(i_u,[1,i_v])}
    \end{align*}
\end{constraint}
\begin{proof}
    Assume $\mathcal{E}$. After inserting $u^*$, it is possible that $u^*$ is unmatched. We further partition this case into two separate cases $\mathcal{E}_2$ and $\mathcal{E}_3$, depending on whether $x_{u^*}<x_b$ or not. 

    If $u^*$ gets matched, we first isolate the case where $u$ is matched to $u^*$ as the \textsc{pf} case $\mathcal{E}_1$. Now assume $u^*$ and $u$ are not matched to each other. After introducing $u^*$, either $u$ gets a match at least as good as $v$ (its previous match), or it becomes worse off and gets matched to a vertex worse than $v$. By \cref{Lem:worse_match_is_always_backup}, the worse match of $u$ is always $b$. Cases $\mathcal{E}_4$ and $\mathcal{E}_5$ distinguish these two cases, where $\mathcal{E}_4$ accounts for the case where $u$ is made worse off by introducing $u^*$, while $\mathcal{E}_5$ accounts for the cases in which $u$ is not made worse off.

    Now we explain the indices. For $\mathcal{E}_1$, the first three vertices of the alternating path $\AP(\vecx,\vecx_{\shortminus u^*})$ are $u^*,u,v$; hence, by the monotonicity of the alternating path, $i_{u^*}\leq i_v$. By the definition of $\mathcal{E}_2$, we naturally have $i_b\leq i_{u^*}$. For $\mathcal{E}_3$, by definition we have $i_{u^*}\leq i_b$. By \cref{Lem:basic_matching_property_inserting}, property 1, for $u^*$ to be unmatched, we need $i_v\leq i_{u^*}$. Hence we have the final bound. For $\mathcal{E}_4$, introducing $u^*$ makes $u$ worse off; by \cref{Lem:basic_matching_property_inserting}, property 2, we need $i_{u^*}\leq i_u$.
\end{proof}
\subsection{Finer Profiles for Bad Events}
The probabilities $\Pr_{\textsc{short}},\Pr_{\textsc{equal}},$ and $\Pr_{\textsc{larger}}$ (\cref{def:detailed_profile_u_v_bot}) describe the bad events where introducing $u^*$ causes $u$ to be unmatched. We further partition these events to allow us to give a stronger bound with the extra information provided.

\begin{definition}
\phantomsection
\label{def:refined_short_probability}
    For the $\Pr_{\textsc{short}}$ probabilities, we further record the backup $b^*$ of $u^*$ with respect to $\M(\vecx)$. For $i_u,i_v,i_{u^*},i_{b^*}\in [n]^4$ such that $i_v,i_{u^*}\leq i_u$ and $i_v\leq i_{b^*}\leq i_u$, define
    \begin{align*}
        &\prshort{(i_u,i_v,\bot)(i_{u^*},i_v,i_{b^*})}  \tag{V5}
    \end{align*}
    This variable represents the probability that 
    \begin{align*}
        &u \text{ has profile }(i_u,i_v,\bot)\text{ with respect to }\M(\vecx_{\shortminus u^*})\\
        &\wedge u\text{ becomes unmatched in }\M(\vecx) \text{ via an alternating path of length $2$}\\
        &\wedge u^* \text{ has profile }(i_{u^*},i_v,i_{b^*})\text{ with respect to }\M(\vecx)
    \end{align*}
\end{definition}
This class of variables simply is a finer partition of $\prshort{(i_u,i_v,\bot)(i_{u^*})}$; thus, we have the following constraint.
\begin{constraint}
    For $i_u,i_v,i_{u^*}\in [n]^3$ such that $i_v,i_{u^*}\leq i_u$,
    \begin{align*}
        \prshort{(i_u,i_v,\bot)(i_{u^*})}=\sum_{i_{b^*}=i_v}^{i_u}\prshort{(i_u,i_v,\bot)(i_{u^*},i_v,i_{b^*})}  \tag{C9}
    \end{align*}
\end{constraint}
\begin{proof}
    We show that for any $\vecx$ that falls in the defined event of $\prshort{(i_u,i_v,\bot)(i_{u^*})}$, $u^*$ will have a backup $b^*$ with rank $x_{b^*}\in (x_v,x_u]$ with respect to $\M(\vecx)$. This implies that the backup $b^*$ satisfies $i_v\leq i_{b^*}\leq i_u$.

    Consider removing $v$ and observe the partial matching $\M^t(\vecx_{\shortminus v})$ at time $t=t_{uu^*}$. If $u^*$ is matched at this time, then, by \cref{lemma:early_match_better_match}, $u^*$ is matched to a vertex $b^*$ with rank $x_{b^*}<x_u$. If $u^*$ is not matched at this time, then $\AP^t(\vecx,\vecx_{\shortminus v})=(v,u^*)$. By \cref{Lem:alternating_path} property 4, $A^t(\vecx)\cup \{u^*\}=A^t(\vecx_{\shortminus v})$. Since $u$ is unmatched in $\M(\vecx)$, $u$ is available in $A^t(\vecx_{\shortminus v})$. Now both $u$ and $u^*$ are available at time $t_{uu^*}$ when they are queried, so they will be matched. In either case, $u^*$ is matched in $\M(\vecx_{\shortminus v})$ with a vertex $b^*$ with rank $\leq x_u$. By definition, $b^*$ is the backup of $u^*$ with respect to $\M(\vecx)$. By \cref{Lem:backup_has_large_rank}, we have $x_v<x_{b^*}$, and we are done with the proof.
\end{proof}

For $\Pr_\textsc{equal}$ and $\Pr_\textsc{larger}$, we instead define a different set of variables that reflects \cref{Lem:Blocker_in_alt_path_odd}. Note that this lemma pairs a better rank of $u^*$ with a worse one. We first define this pairing index set.
\begin{definition}[Pairing Index Set]
\phantomsection
\label{def:pairing_index_set}
   Fix $n_{\textsc{pairing}}\in[n]$. We define a pairing index set $I_{\textsc{pairing}}$ as follows:
   $$I_{\textsc{pairing}}:=\{(i_{u^*},i_{u^*}^+)\in [n_\textsc{pairing}]\times[n]\mid i_{u^*}\leq i_{u^*}^+\}.$$
\end{definition}
For a fixed rank vector $\vecx_{\shortminus u^*}$, each pair $(i_{u^*},i_{u^*}^{+})\in I_{\mathrm{pairing}}$ specifies two insertions of $u^*$, with discretized ranks $i_{u^*}$ and $i_{u^*}^{+}$, respectively. We record the joint event that the first insertion produces an $\mathrm{EQUAL}$ or $\mathrm{LARGER}$ alternating path that leaves $u$ unmatched, while the second insertion leaves $u^*$ unmatched. Whenever both events occur, \cref{Lem:Blocker_in_alt_path_odd} implies that every odd-indexed vertex in the alternating path caused by the first insertion is a blocker of $u^*$ in the second insertion.

We specify $n_{\textsc{pairing}}\in[n]$ to reduce the total number of pairing index sets we want to record. As we can see from the next definition, the variables defined will be large and it is better to reduce the total number of these variables. In practice, we notice that setting $n_{\textsc{pairing}}=\lfloor\frac{n}{2}\rfloor$ already gives the same LP objective on small $n$ instances, so we are running the final LP with this setting. 

\begin{definition}
\phantomsection
\label{def:pairing_probability}
    For $i_u,i_v,i_{v^*},i_{u_2}\in[n]^4$ and $(i_{u^*},i_{u^*}^+)\in I_{\textsc{pairing}}$ such that  $i_{v^*}\leq \min(i_u,i_v)$, $ i_v\leq i_{u^*}^+$, $\;\; i_{u^*}\leq i_{u_2}\leq \min(i_u,i_{u^*}^+)$, we initialize the variable
    \begin{align*}
        1.\;\prequal{(i_u,i_v,\bot)(i_{u^*},i_{v^*})(i_{u_2})(i_{u^*}^+,\bot)} \tag{V6}
    \end{align*}
    For $i_{v^*}\leq \min(i_u,i_v)$, $\;\; i_v\leq i_{u^*}^+$, $\;\;i_{u^*}\leq i_{u_2}\leq \min(i_u-1,i_{u^*}^+)$, we initialize the variable
    \begin{align*}
        2.\;\prlarger{(i_u,i_v,\bot)(i_{u^*},i_{v^*})(i_{u_2})(i_{u^*}^+,\bot)} \tag{V6}
    \end{align*}
    Formally, they are defined as the probabilities of the following events. Recall the events $\mathcal{E},\mathcal{E}_5,\mathcal{E}_6$ from \cref{def:detailed_profile_u_v_bot}. Let $\vecx$ be a random rank vector, and let $x_{u^*}^+$ be a uniformly sampled rank in $[\frac{i_{u^*}^+-1}{n},\frac{i_{u^*}^+}{n})$ independent of $\vecx$. Let $\vecx^+=\vecx_{\shortminus u^*}(x_{u^*}^+)$, i.e., $\vecx^+$ is the rank vector with $u^*$ permuted to rank $x_{u^*}^+$.
    \begin{align*}
        &1.\;\Pr[\mathcal{E}\wedge\; \mathcal{E}_5\;\wedge\; u^*\text{ becomes unmatched in $\M(\vecx^+)$}]\\
        &2.\;\;\Pr[\mathcal{E}\wedge\; \mathcal{E}_6\;\wedge\; u^*\text{ becomes unmatched in $\M(\vecx^+)$}]
    \end{align*}
\end{definition}
Intuitively, for $\tau\in\{\textsc{equal},\textsc{larger}\}$, when we randomly sample a rank vector $\vecx$ and then permute $u^*$ uniformly in $\left[\frac{i_{u^*}^+-1}{n},\frac{i_{u^*}^+}{n}\right)$ to form $\vecx^+:=\vecx_{\shortminus u^*}(x_{u^*}^+)$, with the corresponding pairing probability $\Pr_{\tau}[{(i_u,i_v,\bot)(i_{u^*},i_{v^*})(i_{u_2})(i_{u^*}^+,\bot)}]$, we have that the $\vecx$ before permutation led to an alternating path of the form $\tau$, i.e., $\mathcal{E}\wedge \mathcal{E}_5$ (or $\mathcal{E}\wedge \mathcal{E}_6$) happens for $\vecx$. And further, the new permuted rank vector $\vecx^+$ has $u^*$ unmatched in $\M(\vecx^+)$ while realizing rank $i_{u^*}^+$.

We briefly explain the indexing constraints. By \cref{def:detailed_profile_u_v_bot}, we naturally enforce $i_{u^*}\leq i_{u_2}\leq i_u,\;\; i_{v^*}\leq \min(i_{u},i_v)$ for the $\textsc{equal}$ probabilities and $i_{u^*}\leq i_{u_2}\leq i_u-1,\;\; i_{v^*}\leq \min(i_{u},i_v)$ for the $\textsc{larger}$ constraints. By \cref{Lem:Backup_in_alt_path}, $u_2$ is the backup of $v^*$ in $\M(\vecx)$ when the alternating path occurs. By \cref{Lem:Backup_in_alt_path}, $v^*$ is matched to $u_2$ in $\M(\vecx_{\shortminus u^*})$. It follows from \cref{Lem:basic_matching_property_inserting} property 1 that for $u^*$ to be unmatched, its new permuted rank $x_{u^*}^+$ needs to be $>x_{u_2}$. Hence we enforce $i_{u^*}^+\geq i_{u_2}$. Further, by \cref{Lem:basic_matching_property_inserting}, property 1, $u^*$ is guaranteed a match when $x_{u^*}^+<x_{v}$, so we further enforce $i_{u^*}^+\geq i_v$ in order for $u^*$ to become unmatched after the permutation. Combining these indexing rules gives the indexing specification in the definition above.

The definition naturally leads to the following constraint.
\begin{constraint}
    For admissible ranges of $i_u,i_v,i_{v^*},i_{u_2}\in[n]^4$ and $(i_{u^*},i_{u^*}^+)\in I_{\textsc{pairing}}$, we have:
    \begin{align*}
        &\prequal{(i_u,i_v,\bot)(i_{u^*},i_{v^*})(i_{u_2})(i_{u^*}^+,\bot)}\leq \prequal{(i_u,i_v,\bot)(i_{u^*},i_{v^*})(i_{u_2})}\tag{C10}\\
        &\prlarger{(i_u,i_v,\bot)(i_{u^*},i_{v^*})(i_{u_2})(i_{u^*}^+,\bot)}\leq \prlarger{(i_u,i_v,\bot)(i_{u^*},i_{v^*})(i_{u_2})}
    \end{align*}
\end{constraint}
\begin{proof}
    By definition, the $\vecx$ before resampling needs to satisfy $\mathcal{E}\wedge \mathcal{E}_5$ and $\mathcal{E}\wedge \mathcal{E}_6$ respectively, which are the RHS probabilities.
\end{proof}
Next, we use the inclusion-exclusion principle to derive a lower bound for these probabilities:
\begin{constraint}
    Fix $i_u,i_v\in[n]^2$ and $(i_{u^*},i_{u^*}^+)\in I_{\textsc{pairing}}$ such that $i_{u^*}\leq i_u$ and $i_v\leq i_{u^*}^+$.
    \begin{align*}
&\sum_{i_{v^*}=1}^{\min(i_u,i_v)}\sum_{i_{u_2}=i_{u^*}}^{\min(i_u,i_{u^*}^+)}\prequal{(i_u,i_v,\bot)(i_{u^*},i_{v^*})(i_{u_2})(i_{u^*}^+,\bot)}\\
&+\sum_{i_{v^*}=1}^{\min(i_u,i_v)}\sum_{i_{u_2}=i_{u^*}}^{\min(i_u-1,i_{u^*}^+)}\prlarger{(i_u,i_v,\bot)(i_{u^*},i_{v^*})(i_{u_2})(i_{u^*}^+,\bot)}\\
\geq &\sum_{i_{v^*}=1}^{\min(i_u,i_v)}\sum_{i_{u_2}=i_{u^*}}^{i_u}\prequal{(i_u,i_v,\bot)(i_{u^*},i_{v^*})(i_{u_2})}\tag{C11}\\
&+\sum_{i_{v^*}=1}^{\min(i_u,i_v)}\sum_{i_{u_2}=i_{u^*}}^{i_u-1}\prlarger{(i_u,i_v,\bot)(i_{u^*},i_{v^*})(i_{u_2})}\\
&+\pr{(i_u,i_v,\bot)(i_{u^*}^+,\bot)}-\frac{1}{n}\prminusus{(i_u,i_v,\bot)}
    \end{align*}
\end{constraint}
Although this constraint might look complicated, it is essentially expressing the following: Fix $\vecx_{\shortminus u^*}$. Let $p_1$ be the probability that inserting $u^*$ at $i_{u^*}$ causes an $\textsc{equal}$ or a $\textsc{larger}$ alternating path event. Let $p_2$ be the probability of the event: $u^*$ inserted at $i_{u^*}^+$ is unmatched. The inequality expresses the inclusion-exclusion principle 
$$\pr{\text{both happen}}\geq p_1+p_2-1.$$
When expectations over $\vecx_{\shortminus u^*}$ and also the rank of $u^*$ are taken on both sides, we get the constraint (C11).
\begin{proof}
    This is essentially the inclusion-exclusion principle. We conduct the following experiment: let $\vecx$ be a uniform random rank vector. And we permute the rank of $u^*$ uniformly at random in $[\frac{i_{u^*}^+-1}{n},\frac{i_{u^*}^+}{n})$, forming a new rank vector $\vecx^+=\vecx_{\shortminus u^*}(x_{u^*}^+)$. We explain what each term represents here.

    Define the following four events
    \begin{align*}
        &A:=\{\text{$u$ has profile $(i_u,i_v,\bot)$ with respect to $\vecx_{\shortminus u^*}$}\}\\
        &B:=\{\text{$u^*$ has rank $i_{u^*}$ in $\vecx$}\}\\
        &C:=\{\text{$u^*$ is unmatched in $\M(\vecx^+)$}\}\\
        &D:=\{\text{$u^*$ causes an alternating path of length $>2$ that unmatches $u$ in $\M(\vecx)$}\}
    \end{align*} 
    It follows from the definition that $\prminusus{(i_u,i_v,\bot)}=\pr{A}$. Hence $\frac{1}{n}\prminusus{(i_u,i_v,\bot)}=\pr{A\cap B}$, as $x_{u^*}$ is independently sampled in $[0,1)$. Further,
    $$\pr{A\cap B\cap C}=\frac{1}{n}\pr{A\cap C}=\pr{(i_u,i_v,\bot)(i_{u^*}^+,\bot)}.$$
    The first equality comes from the fact that $B$ is independent of $A$ and $C$, and it happens with probability $\frac{1}{n}$. The second equality holds because $A\cap C$ is a conditional event, conditioning on sampling $x_{u^*}^+\in[\frac{i_{u^*}^+-1}{n},\frac{i_{u^*}^+}{n})$. The RHS probability $\pr{(i_u,i_v,\bot)(i_{u^*}^+,\bot)}$ is the unconditional probability when the rank of $u^*$ ($x^+_{u^*}$) is sampled uniformly in $[0,1)$. To obtain equality, we need to multiply $\pr{A\cap C}$ by $\frac{1}{n}$ to remove the conditioning.
    
    On the other hand, the first two summands on the RHS represent $\pr{A\cap B\cap D}$. That is
    \begin{align*}
       \pr{A\cap B\cap D}= &\sum_{i_{v^*}=1}^{\min(i_u,i_v)}\sum_{i_{u_2}=i_{u^*}}^{i_u}\prequal{(i_u,i_v,\bot)(i_{u^*},i_{v^*})(i_{u_2})}\\
&+\sum_{i_{v^*}=1}^{\min(i_u,i_v)}\sum_{i_{u_2}=i_{u^*}}^{i_u-1}\prlarger{(i_u,i_v,\bot)(i_{u^*},i_{v^*})(i_{u_2})}
    \end{align*}
    This is because $A\cap B\cap D$ implies that either an $\textsc{equal}$ or a $\textsc{larger}$ alternating path event happens. We sum over all the eligible indices for $i_{v^*}$ and $i_{u_2}$ as defined in \cref{def:detailed_profile_u_v_bot}.
    
    The LHS of the constraint reflects $\pr{A\cap B\cap C\cap D}$, as $A\cap B\cap C\cap D$ simply reflects the event defined in \cref{def:pairing_probability}, without specifying $i_{v^*}$ and $i_{u_2}$. Here we sum over all the eligible indices for the LHS term. By the inclusion-exclusion principle, we have
    $$\pr{A\cap B\cap C\cap D}\geq \pr{A\cap B\cap D}+\pr{A\cap B\cap C}-\pr{ A\cap B},$$
    which is constraint (C11).
\end{proof}
\section{Flow Network}
\phantomsection
\label{sec:flow_network}
One can observe that even in the detailed profiles (\cref{def:detailed_profile_u_bot_bot,def:detailed_profile_u_v_bot,def:detailed_profile_u_v_b}), we have not specified the final backup $b'$ of $u$ in $\M(\vecx)$. For some of the profiles, we even omitted the final match $v'$ of $u$ in $\M(\vecx)$. In order to deduce the final profile of $u$ with respect to $\M(\vecx)$ so that we can approximate the final match coarse profiles $\pr{(i_u,i_{v'},i_{b'})}$ in \cref{def:coarse_profile}, we design a flow network that marks the detailed profiles (restricted to those where $u$ is matched) as sources, and the final match coarse profiles as sinks. We will maintain bounds so that each source detailed profile $s$ needs to send $\pr{s}$ unit of flow to the sinks, while making sure that only the eligible final match profiles get to receive the flow. For example, in \cref{def:detailed_profile_u_bot_bot}, we defined one of the detailed profile probabilities as $\pr{(i_u,\bot,\bot)(i_{u^*},i_{v^*})(i_u,[i_{u^*},n])}$. We specified that for any $\vecx$ represented by this probability, the match of $u$ in $\M(\vecx)$ has rank in $[i_{u^*},n]$. By \cref{Lem:Backup_in_alt_path}, we can also infer that $u$ has no backup with respect to $\M(\vecx)$. So the possible final match profile of $u$
 with respect to $\M(\vecx)$ is inside the following set.
 $$ \{i_u\}\times[i_{u^*},n]\times\{\bot\}.$$
In our flow network, we will make sure the set of possible sinks reachable by $\pr{(i_u,\bot,\bot)(i_{u^*},i_{v^*})(i_u,[i_{u^*},n])}$ is this set. One might attempt to pair up each detailed profile with all of its possible final match coarse profiles, but this effectively loses the small size we have for the LP. 

We will maintain a flow network that is small enough in size and is able to enforce the properties described above. Any possible real matching scenario can be represented by one flow in the flow network, so the worst case flow (which will be computed by our minimization LP) lower bounds the worst case actual matching scenario. The following is a flow network example. 

\definecolor{profilefill}{RGB}{222,234,247}
\definecolor{profileborder}{RGB}{112,148,185}
\definecolor{leaffill}{RGB}{226,239,221}
\definecolor{leafborder}{RGB}{119,157,108}

\newcommand{\GraphX}{-1}
\newcommand{\GraphY}{0}
\newcommand{\LegendX}{5}
\newcommand{\LegendY}{1}

\newcommand{\DiagramScale}{0.8}

\begin{figure}[htbp]
\centering
\begin{tikzpicture}[
  scale=\DiagramScale,
  transform shape,
  font=\small,
  >={Stealth[length=1.8mm,width=1.3mm]},
  profile/.style={
    circle,
    draw=profileborder,
    fill=profilefill,
    line width=.65pt,
    minimum size=9mm,
    inner sep=1pt
  },
  leaf/.style={
    profile,
    draw=leafborder,
    fill=leaffill
  },
  vertex/.style={
    circle,
    draw=black!35,
    line width=.65pt,
    fill=black!2,
    minimum size=7mm,
    inner sep=0pt
  },
  flow/.style={
    ->,
    draw=black,
    line width=.75pt
  },
  legendmark/.style={
    circle,
    minimum size=3mm,
    inner sep=0pt,
    line width=.5pt
  },
  legendtext/.style={
    anchor=west,
    align=left,
    inner sep=0pt
  }
]

\path[use as bounding box]
  (-5,-3.5) rectangle (5,2.6);

\begin{scope}[overlay, shift={(\GraphX,\GraphY)}]

  \node[profile] (s1) at (-4.5,2) {$s_1$};
  \node[profile] (s2) at (-1.5,2) {$s_2$};
  \node[profile] (s3) at (1.5,2)    {$s_3$};
  \node[profile] (s4) at (4.5,2)  {$s_4$};

  \foreach \k/\x in {1/-4.5,2/-1.5,3/1.5,4/4.5}{
    \node[leaf] (t\k) at (\x,-2.25) {$t_{\k}$};
  }

  \node[vertex] (b)  at (0,.65)   {};
  \node[vertex] (b1) at (-3,-.75) {};
  \node[vertex] (b2) at (3,-.75)  {};

  \draw[flow] (s1) -- (b1);
  \draw[flow] (s2) -- (b1);
  \draw[flow] (s3) -- (b);
  \draw[flow] (s3) -- (b2);
  \draw[flow] (s4) -- (b2);

  \draw[flow] (b) -- (b1);
  \draw[flow] (b) -- (b2);
  \draw[flow] (b1) -- (t1);
  \draw[flow] (b1) -- (t2);
  \draw[flow] (b2) -- (t3);
  \draw[flow] (b2) -- (t4);

  \node at (0,-3.15) {Flow network example};

\end{scope}

\begin{scope}[
  overlay,
  shift={(\LegendX,\LegendY)},
  font=\scriptsize
]
  \node[
    legendmark,
    draw=profileborder,
    fill=profilefill
  ] at (0,.6) {};
  \node[legendtext] at (.4,.6)
    {Detailed profile};

  \node[
    legendmark,
    draw=black!35,
    fill=black!2
  ] at (0,0) {};
  \node[legendtext] at (.4,0)
    {Set of final match profiles};

  \node[
    legendmark,
    draw=leafborder,
    fill=leaffill
  ] at (0,-.6) {};
  \node[legendtext] at (.4,-.6)
    {Final match profile};

\end{scope}
\end{tikzpicture}
\end{figure}
In this example network, each detailed profile source $s_i$ sends $\Pr[s_i]$ unit of flow into the network. The intermediate nodes, representing sets of final match profiles, satisfy flow conservation, where incoming flow equals outgoing flow. Each sink $t_i$ represents a specific final match coarse profile $(i_{u},i_{v'},i_{b'})$.

\subsection{Canonical Cover of Final Match Profiles}
We first define the set of intermediate nodes in our flow network. First, we design a binary tree that is rooted at $[n]$ or $[n]_{\bot}$ and recursively splits the interval until singleton indices are reached. We will define a \emph{canonical interval cover} that partitions each interval $[a,b]$ using tree nodes. With the canonical interval covers defined, we will further define a \emph{canonical box cover} that partitions any subsets of final match profiles represented by $[a,b]\times[c,d]\times[e,f]$ using the product of canonical interval covers. For ease of definition, we will view $\bot$ as $n+1$ in this subsection. 
\begin{definition}[Binary Interval Tree]
\phantomsection
\label{def:interval_tree}
For any integer $k\geq 1$, let the binary interval tree $T_k$ be a binary tree with root $[k]$. For each node $[i,j]\subseteq [k]$, evenly split it to form its two children so that
$$\textsc{CHILD}([\;i,\;j\;])=\left\{ \left[\;i,\; \lfloor \frac{i+j}{2}\rfloor\;\right],\;\left[\;\lfloor \frac{i+j}{2}\rfloor+1,\;j\;\right]\right\}.$$ 
A tree node has no child if it is a singleton index set $[i,i]=\{i\}$.
\end{definition}
\begin{definition}[Canonical Interval Cover]
\phantomsection
\label{def:canonical_interval _cover}
For an interval $[i,j]\subseteq [k]$, define its canonical tree cover $TC_k(\;[i,\;j]\;)$ as the unique smallest subset of tree nodes in $T_k$ that partitions $[i,j]$. Formally, 
$$TC_k(\;[i,\;j]\;)=\argmin_{S} \left\{|S|\; \middle|\; S\subseteq T_k \text{ s.t.} \biguplus_{I\in S}I=[i,j] \right\}.$$
 Equivalently, $TC_k(\;[i,\;j]\;)$ contains the set of maximal tree nodes $[a,b]\in T_k$ that are contained in $[i,j]$.  
\end{definition}
As an example, consider the binary interval tree $T_4$. Its nodes consist of the set
$$\bigg\{[1,4],\;[1,2],\;[3,4],\;\{1\},\;\{2\},\;\{3\},\;\{4\}\bigg\}$$
The canonical cover of the interval $[2,4]$ will be
$$TC_4\left([2,4]\right)=\bigg\{\{2\},\;[3,4]\bigg\}.$$

We use canonical covers to give the decompositions of different support boxes $[a,b]\times[c,d]\times[e,f]$ a common structure. If covers were chosen case by case, overlapping regions could be subdivided differently, forcing their flows to travel far down the flow graph before reaching common nodes and merging. By consistently using maximal nodes from the same interval trees, canonical covers allow different sources to share larger intermediate boxes, so their flows can merge earlier. This reduces unnecessary duplication in the flow network and helps keep the LP small.

Next, we define the binary box DAG defined on the product of binary interval tree nodes to capture the final match profile tuples $(i_u,i_{v'},i_{b'})$.
\begin{definition}[Binary Box DAG]
\phantomsection
\label{def:binary_box_tree}
For integers $k_1,k_2,k_3$, we define the binary box DAG $\mathcal{B}_{k_1,k_2,k_3}=(V,E)$ as a directed acyclic graph where nodes are the product of tree nodes
$$V=\{I_1\times I_2\times I_3 \mid I_i\in T_{k_i}\}.$$
A singleton box node $\{i_1\}\times\{i_2\}\times\{i_3\}$ has no child. For each non-singleton box $I_1\times I_2\times I_3$, we split it into two boxes along its longest coordinate $I_j$, where ties are broken with smaller $j$. That is, $j\in \{1,2,3\}$ is the unique index such that for any other $j'\neq j$:
$$|I_j|>|I_{j'}| \text{ or }\left( |I_j|=|I_{j'}| \wedge j<j'\right)$$
The children of $I_1\times I_2\times I_3$ are the two boxes where $I_j$ is split into its children in $T_{k_j}$. For example, suppose $j=2$. Then the two child boxes are 
$$\textsc{CHILD}(I_1\times I_2\times I_3):=\{I_1\times I\times I_3 \mid I\in \text{CHILD}(I_2)\}.$$
\end{definition}
One can view the binary box DAG $\mathcal{B}_{k_1,k_2,k_3}$ as a subgraph of $T_{k_1}\square\; T_{k_2}\square\; T_{k_3}$, where $\square$ represents the Cartesian product of two graphs. We take $\mathcal{B}_{k_1,k_2,k_3}$ as the subgraph where edges are pruned so that instead of having $6$ child boxes for each box (where each side can be split in half), we have only $2$ child boxes by splitting the longest side.

\begin{definition}[Canonical Box Cover]
\phantomsection
\label{def:canonical_box _cover}
For a $3$-dimensional box 
$$[i_1,j_1]\times[i_2,j_2]\times[i_3,j_3]\subseteq [k_1]\times[k_2]\times[k_3],$$
define its canonical box cover as the Cartesian product of the canonical tree covers,
$$BC_{k_1,k_2,k_3}\left(\;[i_1,j_1]\times[i_2,j_2]\times[i_3,j_3]\;\right):=TC_{k_1}(\;[i_1,\;j_1]\;)\times TC_{k_2}(\;[i_2,\;j_2]\;)\times TC_{k_3}(\;[i_3,\;j_3]\;).$$  
\end{definition}
It is easy to see that the canonical box cover is a subset of nodes in $\mathcal{B}_{k_1,k_2,k_3}$. It also follows from the definition that the canonical box cover partitions the original box.
\begin{fact}
For any $3$-dimensional box 
$$[i_1,j_1]\times[i_2,j_2]\times[i_3,j_3]\subseteq [k_1]\times[k_2]\times[k_3],$$
denote its canonical box cover by $BC$, namely $BC_{k_1,k_2,k_3}\left(\;[i_1,j_1]\times[i_2,j_2]\times[i_3,j_3]\;\right)$.
Then every box $b\in BC$ is a node in $\mathcal{B}_{k_1,k_2,k_3}$. Further
$$\biguplus_{b\in BC} b=[i_1,j_1]\times[i_2,j_2]\times[i_3,j_3].$$
\end{fact}
\begin{proof}
    Fix $b=I_1\times I_2\times I_3\in BC$. For each $\ell\in \{1,2,3\}$, we have $I_\ell\in TC_{k_{\ell}}([i_\ell,\;j_\ell])\subseteq T_{k_\ell}$. By definition, $b$ is a node in $\mathcal{B}_{k_1,k_2,k_3}$. To show that the disjoint union of $b\in BC$ partitions the original box, we use the fact that each tree cover partitions the corresponding interval $[i_{\ell},j_\ell]$. It follows that the Cartesian product of the tree covers is also a partition of the Cartesian product of the intervals. 
\end{proof}
Because we are dealing with final match profiles, by \cref{Lem:backup_has_large_rank}, any eligible final match profile $(i_u,i_{v'},i_{b'})$ needs to satisfy the property that $i_{v'}\leq i_{b'}$. Thus we can further reduce the boxes and the canonical box cover by removing the boxes that do not contain any valid final match profiles.
\begin{definition}[Eligible Box]
    A final match profile triplet $(i_u,i_{v'},i_{b'})$ is eligible if $i_{v'}\leq i_{b'}$.
    We say a box $b=[i_1,j_1]\times[i_2,j_2]\times[i_3,j_3]$ is an eligible box if $i_2\leq j_3$.
\end{definition}
We will only work with eligible boxes and prune the box cover to only the eligible boxes.
\begin{fact}
    For an eligible box $I_1\times I_2\times I_3 \subseteq [k_1]\times [k_2]\times [k_3]$, let its eligible canonical box cover be 
    $$\left\{b\in BC_{k_1,k_2,k_3}(I_1\times I_2\times I_3)\mid b\text{ is eligible}\right\}.$$
    Then every eligible final match profile triplet $(i_u,i_{v'},i_{b'})$ in $I_1\times I_2\times I_3$ is covered by the eligible canonical box cover.
\end{fact}
\begin{proof}
    Every eligible triplet $(i_u,i_{v'},i_{b'})$ must be contained in some box $b=[i_1,j_1]\times[i_2,j_2]\times[i_3,j_3]$ in the unfiltered canonical box cover. This implies 
    $i_2\leq i_{v'}\leq i_{b'}\leq j_3$. Hence $b$ is eligible.
\end{proof}
For ease of notation, from now on, we will use the same notation $BC$ to represent the eligible canonical box cover instead of the unfiltered canonical box cover. 

 The box cover might be a little intricate to understand initially. We will give an illustrative example on how we will use the canonical box covers. Suppose we want to direct $p=\pr{(i_u,\bot,\bot)(i_{u^*},i_{v^*})(i_u,[i_{u^*},n])}$ units of flow to all of its possible final match profile variables (this is the detailed profile we discussed earlier). Suppose further $i_u=1$, $i_{u^*}=2$ and $n=4$. By the same reasoning as before, its final match profile lies in the set (we assumed $\bot=n+1$)
 $$\{i_u\}\times[i_{u^*},n]\times\{\bot\}=\{1\}\times[2,4]\times\{5\}.$$
 The canonical box cover with respect to the binary box DAG $\mathcal{B}_{n,n,n+1}=\mathcal{B}_{4,4,5}$ consists of two boxes
 $$\{1\}\times \{2\}\times\{5\}\quad\text{and}\quad \{1\}\times[3,4]\times\{5\},$$
  so a total $p$ unit of flow will be directed into these two nodes. One of them already represents a single final match profile $(1,2,5)$ and we do not further direct its flow. The flow entering $\{1\}\times[3,4]\times\{5\}$ will be directed further down the stream into its children in $\mathcal{B}_{4,4,5}$, until singleton boxes (representing a single final match profile) are reached.

\subsection{Flow Map from Detailed Profile Probabilities}
By \cref{constraint:coarse_profile_partition_whole_event_space}, we know that $\Pr_{\shortminus u^*}$ probabilities partition the whole probability space. Further, by \cref{constarint:partition_of_u_bot_bot,constarint:partition_of_u_v_bot,constarint:partition_of_u_v_b}, the detailed profiles defined in \cref{def:detailed_profile_u_bot_bot,def:detailed_profile_u_v_bot,def:detailed_profile_u_v_b} partition each $\Pr_{\shortminus u^*}$. The flow network we construct will have the following properties:
\begin{enumerate}
    \item Sources are the detailed profiles in which $u$ is matched in $\M(\vecx)$, from \cref{def:detailed_profile_u_bot_bot,def:detailed_profile_u_v_bot,def:detailed_profile_u_v_b}. The sources together partition the whole event: $u$ is matched.
    \item Sinks are quadruples of the form $(i_{u^*})(i_u,i_{v'},i_{b'})$ where $\{i_u\}\times\{i_{v'}\}\times\{i_{b'}\}\in \mathcal{B}_{n,n,n+1}$ are singleton eligible boxes. In addition to the final match profile of $u$ with respect to $\M(\vecx)$, we also record the index rank of $u^*$. This allows us to deduce both $\pr{(i_u,i_{v'},i_{b'})}$ and $\pr{(i_u,i_{v'})(i_{u^*})}$ in the future.
    \item Intermediate nodes are tuples $(i_{u^*})(b)$ where $b$ is a non-singleton eligible box in $\mathcal{B}_{n,n,n+1}$. An intermediate node $(i_{u^*})(b_1)$ has an edge to another non-source node $(i_{u^*})(b_2)$ if and only if $b_1$ has $b_2$ as a child in $\mathcal{B}_{n,n,n+1}$.
    \item If a sink $v$ is not reachable by a source $s$, then we will prove that the corresponding detailed profile $s$ guarantees that $u$ does not have a final match profile of the form $v$.
    \item Each edge has unlimited capacity.
\end{enumerate}
The most important property is $4$. It essentially regulates that if any detailed profile $s$ leads to a possible outcome final match profile $v$, then it is reachable by some path in the flow network. Hence any actual probability distribution between $s,v$ can be simulated by a flow in the network.

The remaining non-trivial step is to construct the entry edges connecting each detailed-profile source to one or more intermediate nodes. We call these the entry nodes. For each source $s$, we show that its entry nodes contain every possible final match profile $v$ that can occur under $s$. By property 3 and the construction of our binary box DAG, every eligible $v$ contained in an entry box is a sink node reachable from that box. Thus, every $v$ that can occur under $s$ is reachable from it. Equivalently, if a sink $v$ is not reachable from $s$, its corresponding final profile cannot occur under $s$, establishing Property 4.

Now we formally define the entry nodes. The flow network can be represented in our LP by recording the flow values on each edge. So in our LP, we will introduce two types of flow variables:
\begin{itemize}
    \item Entry flow variable $e_{s\to b}^{i_{u^*}}$, representing the amount of flow that goes from a detailed profile $s$ to the entry node $(i_{u^*})(b)$.
    \item Intermediate flow variable $f_{b_1\to b_2}^{i_{u^*}}$, representing the amount of flow that goes from an intermediate node to a non-source node.
\end{itemize}

For brevity, we introduce the following notation
\[
\overline{i_b}
:=
\begin{cases}
i_b, & i_{u^*}>i_u,\\
\bot, & i_{u^*}\leq i_u.
\end{cases}
\]
\begin{definition}[Entry flow variables from detailed profile]
\phantomsection
\label{def:entry_flow_variables}
\Cref{tab:u_flow_entry_boxes} gives the construction for the entry flows. The left-hand column of the table gives the
detailed-profile probability $\Pr[s]$ of a source $s$.
The right-hand column gives one or two support boxes $\beta$.
For each support box $\beta$, we introduce an entry flow
variable from $s$ to $(i_{u^*})(b)$ for every eligible box
$b\in BC_{n,n,n+1}(\beta)$.
We initialize a disjoint copy of the flow network for each
$i_{u^*}\in[n]$.
\end{definition}
\begingroup
\small
\renewcommand{\arraystretch}{1.4}
\setlength{\tabcolsep}{4pt}
\captionsetup{font=small}
\begin{longtable}{
  @{}
  >{\raggedright\arraybackslash}p{.52\linewidth}
  >{\raggedright\arraybackslash}p{.44\linewidth}
  @{}
}
\toprule
Detailed-profile probability $\Pr[s]$
&
Support box(es) $\beta$
\\
\midrule
\endfirsthead
\endhead

\endfoot
\endlastfoot


$\pr{(i_u,\bot,\bot)
(i_{u^*},i_{v^*})(i_u,[i_{u^*},n])}$
&
$\{i_u\}\times[i_{u^*},n]\times\{\bot\}$
\\[2pt]

$\prpf{(i_u,\bot,\bot)(i_{u^*})}$
&
$\{i_u\}\times\{i_{u^*}\}\times\{\bot\}$
\\[2pt]

\midrule


$\prpf{(i_u,i_v,\bot)(i_{u^*})}$
&
$\{i_u\}\times\{i_{u^*}\}\times\{i_v\}$
\\[2pt]

$\pr{(i_u,i_v,\bot)(i_{u^*},\bot)}$
&
$\{i_u\}\times\{i_v\}\times\{i_{u^*}\}$
\\[2pt]

$\pr{(i_u,i_v,\bot)
(i_{u^*},[n])(i_u,[n])}$
s.t. $i_{u^*}<i_v$
&
$\begin{gathered}
\{i_u\}\times[i_{u^*},i_v-1]\times\{i_v\},\;\;
\{i_u\}\times\{i_v\}\times[i_v,\bot]
\end{gathered}$
\\[2pt]

$\pr{(i_u,i_v,\bot)
(i_{u^*},[n])(i_u,[n])}$  
s.t. $i_{u^*}\geq i_v$
&
$\{i_u\}\times\{i_v\}\times[i_{u^*},\bot]$
\\[2pt]

\midrule


$\prpf{(i_u,i_v,i_b)(i_{u^*})}$
&
$\{i_u\}\times\{i_{u^*}\}\times\{i_v\}$
\\[2pt]

$\prlo{(i_u,i_v,i_b)(i_{u^*},\bot)}$
&
$\{i_u\}\times\{i_v\}\times\{i_b\}$
\\[2pt]

$\prhi{(i_u,i_v,i_b)(i_{u^*},\bot)}$
&
$\{i_u\}\times\{i_v\}\times\{i_{u^*}\}$
\\[2pt]

$\pr{(i_u,i_v,i_b)
(i_{u^*},[n])(i_u,i_b)}$
&
$\{i_u\}\times\{i_b\}\times[i_b,\bot]$
\\[2pt]

$\pr{(i_u,i_v,i_b)
(i_{u^*},[n])(i_u,[1,i_v])}$ s.t. $i_{u^*}<i_v$
&
$\begin{gathered}
\{i_u\}\times[i_{u^*},i_v-1]\times\{i_v\},\;
\{i_u\}\times\{i_v\}\times[i_v,\overline{i_b}]
\end{gathered}$
\\[2pt]

$\pr{(i_u,i_v,i_b)
(i_{u^*},[n])(i_u,[1,i_v])}$ s.t. $i_{u^*}\geq i_v$
&
$\begin{gathered}
\{i_u\}\times\{i_v\}\times[\min\{i_b,i_{u^*}\},\overline{i_b}]
\end{gathered}$
\\
\bottomrule
\caption{Entry flow correspondence table for detailed profiles}
\label{tab:u_flow_entry_boxes}\\
\end{longtable}
\endgroup

\begin{lemma}[Coverage of the entry boxes]
\phantomsection
\label{lem:entry_box_coverage}
Let $s$ be a detailed-profile source in
\Cref{tab:u_flow_entry_boxes}, and let
$\beta_1,\ldots,\beta_m$ be its listed support boxes.
For every realization $\vecx$ belonging to $s$, the final
match profile $(i_u,i_{v'},i_{b'})$ of $u$ with respect to
$\M(\vecx)$ satisfies
\[
    (i_u,i_{v'},i_{b'})
    \in \bigcup_{r=1}^{m}\beta_r.
\]
Consequently, the corresponding sink
$(i_{u^*})(i_u,i_{v'},i_{b'})$ is reachable from $s$.
\end{lemma}
\begin{proof}
We prove the claim for each class of detailed profile $s$.

\noindent $\bm{\pr{(i_u,\bot,\bot)
(i_{u^*},i_{v^*})(i_u,[i_{u^*},n])}:}$ For any $\vecx$ represented, by its definition in \cref{def:detailed_profile_u_bot_bot}, $u$ is matched to $v'$ in $\M(\vecx)$ with $i_{v'}\in[i_{u^*},n]$. We also know that $u$ is unmatched in $\M(\vecx_{\shortminus u^*})$, so by \cref{Lem:worse_match_is_always_backup}, $u$ has no backup in $\M(\vecx)$. Its final profile must be in $\{i_u\}\times[i_{u^*},n]\times\{\bot\}$.

\medskip
\noindent $\bm{\prpf{(i_u,\bot,\bot)(i_{u^*})}:}$ For any $\vecx$ represented, $u$ is matched to $u^*$ in $\M(\vecx)$. Again because $u$ is unmatched in $\M(\vecx_{\shortminus u^*})$, $u$ has no backup in $\M(\vecx)$. The final profile has to be $\{i_u\}\times\{i_{u^*}\}\times\{\bot\}$.

\medskip
\noindent $\bm{\prpf{(i_u,i_v,\bot)(i_{u^*})}:}$ For any $\vecx$ represented, $u$ is matched to $u^*$ in $\M(\vecx)$. Because $u$ is matched to $v$ in $\M(\vecx_{\shortminus u^*})$, by \cref{Lem:Backup_in_alt_path}, $u$ is the first odd-indexed vertex in $\AP(\vecx,\vecx_{\shortminus u^*})$, so its backup in $\M(\vecx)$ is its match in $\M(\vecx_{\shortminus u^*})$, which is $v$. The final profile then has to be $\{i_u\}\times\{i_{u^*}\}\times\{i_v\}$.

\medskip
\noindent $\bm{\pr{(i_u,i_v,\bot)(i_{u^*},\bot)}:}$ For any $\vecx$ represented, $u^*$ is unmatched in $\M(\vecx)$. So $\M(\vecx)=\M(\vecx_{\shortminus u^*})$. Further, $u$ has no backup with respect to $\M(\vecx_{\shortminus u^*})$, which means that it becomes unmatched in $\M(\vecx_{\shortminus vu^*})$, when $v$ is also removed. Now consider reintroducing $u^*$ into the graph; by \cref{Lem:basic_matching_property_inserting}, $u^*$ is matched to a vertex with rank $\leq x_{u}$ in $\M(\vecx_{\shortminus v})$. So the alternating path $\AP(\vecx,\vecx_{\shortminus v})$ satisfies: 1. the first odd-indexed vertex is $u$ and 2. $u^*$ is some even-indexed vertex whose match in $\M(\vecx_{\shortminus v})$ has rank $\leq x_u$. These two properties together imply that $u^*$ is the third vertex in the alternating path, as otherwise the match of $u^*$, by \cref{Lem:alternating_path} property 3, has to be $>x_u$, which creates a contradiction. Now since $(u,u^*)\in \M(\vecx_{\shortminus v})$, we know that the final match profile of $u$ has to be $\{i_u\}\times\{i_v\}\times\{i_{u^*}\}$ in $\M(\vecx)$.

\medskip
\noindent $\bm{\pr{(i_u,i_v,\bot)
(i_{u^*},[n])(i_u,[n])}}$ \textbf{s.t.} $\bm{i_{u^*}<i_v:}$ By definition in \cref{def:detailed_profile_u_v_bot}, both $u$ and $u^*$ are matched in $\M(\vecx)$ but not to each other. This implies that $u$ is not made worse off by introducing $u^*$. If $u$ is made worse off, then \cref{Lem:worse_match_is_always_backup} implies that $u$ is unmatched in $\M(\vecx)$, contradicting the definition. If $u$ is not in the alternating path $\AP(\vecx,\vecx_{\shortminus u^*})$, in which case it is not affected by $u^*$ and continues to match $v$ in $\M(\vecx)$; in which case, by \cref{Lem:backup_has_large_rank}, the backup either does not exist, in which case it has rank $\bot$, or the backup exists with rank $>x_v$. In this sub-case, the final match profile of $u$ has the form $\{i_u\}\times\{i_v\}\times[i_v,\bot]$ which is the second $\beta$ listed in the table. Suppose $u$ is in the alternating path. Because it is not made worse off
by introducing $u^*$, it will be an odd-indexed vertex. Its new match $v'$ is an even-indexed vertex, which, by monotonicity of the alternating path, has rank $(x_{u^*},x_{v})$. Its new backup is its old match in $\M(\vecx_{\shortminus u^*})$, which is $v$. So it has a final match profile of the form
$\{i_u\}\times[i_{u^*},i_v]\times\{i_v\}$. The case $\{i_u\}\times \{i_v\}\times\{i_v\}$ is already accounted for, so we remove it and take $\{i_u\}\times[i_{u^*},i_v-1]\times\{i_v\}$.

\medskip
\noindent $\bm{\pr{(i_u,i_v,\bot)
(i_{u^*},[n])(i_u,[n])}}$ \textbf{s.t.} $\bm{i_{u^*}\geq i_v:}$ Assume $u^*$ does not affect $u$ when inserted. Then $u$ is matched to $v$ in $\M(\vecx)$. We analyze the backup of $u$ in $\M(\vecx)$ by looking at what happens when $u^*$ gets inserted into $\M(\vecx_{\shortminus vu^*})$. Because $u$ has no backup with respect to $\M(\vecx_{\shortminus u^*})$, $u$ is hence unmatched in $\M(\vecx_{\shortminus vu^*})$. Introducing $u^*$ either does not affect the matching of $u$, in which case $u$ is not matched in $\M(\vecx_{\shortminus v})$, showing that it does not have a backup with respect to $\M(\vecx)$, or it rematches $u$. In such a case, $u$ is an odd-indexed vertex in the alternating path $\AP(\vecx_{\shortminus v}, \vecx_{\shortminus vu^*})$. By monotonicity, the match of $u$ in $\vecx_{\shortminus v}$ has rank $\geq i_{u^*}$, implying $u$ has a backup with rank in $[i_{u^*}, n]$ in $\M(\vecx)$. So the final match profile of $u$ falls in $\{i_u\}\times\{i_v\}\times[i_{u^*},\bot]$. On the other hand, if $u$ is affected by $u^*$, since it is still matched, it becomes better off (when it becomes worse off, it is necessarily unmatched by \cref{Lem:worse_match_is_always_backup}). So $u$ is an odd-indexed vertex in the alternating path $\AP(\vecx,\vecx_{\shortminus u^*})$. Its match in $\M(\vecx)$ is an even-indexed vertex with rank in $[i_{u^*},i_{v}]$, and its backup is $v$. Because we conditioned on $i_{u^*}\geq i_v$, this implies that the final match profile of $u$ in $\M(\vecx)$ is $(i_u,i_v,i_v)$, which is included in $\{i_u\}\times\{i_v\}\times[i_{u^*},\bot]$. 

\medskip
\noindent $\bm{\prpf{(i_u,i_v,i_b)(i_{u^*})}:}$ Using the same reasoning as for $\prpf{(i_u,i_v,\bot)(i_{u^*})}$, we can argue that the final match profile of $u$ is $\{i_u\}\times\{i_{u^*}\}\times\{i_v\}$.

\medskip
\noindent $\bm{\prlo{(i_u,i_v,i_b)(i_{u^*},\bot)}:}$ For any $\vecx$ represented, $u^*$ is unmatched in $\M(\vecx)$. We use the min-rank candidate match lemma to show that $u$ is matched to $b$ in $\M(\vecx_{\shortminus v})$. First note that $(u,v)\in \M(\vecx)$, so deleting them together does not change the matching, which means $\M(\vecx)-\{(u,v)\}=\M(\vecx_{\shortminus uv})$. Since $u^*$ is not matched in $\M(\vecx)$, it is also not matched in $\M(\vecx_{\shortminus uv})$, so further deleting it does not affect the matching. I.e. $\M(\vecx_{\shortminus uv})=\M(\vecx_{\shortminus uvu^*})$. Note that $u$ is matched to $b$ in $\M(\vecx_{\shortminus vu^*})$, so the min-rank candidate of $u$ in the set $\CM_{\vecx_{\shortminus uvu^*}}(u=x_u)$ is $b$. Since the matching is the same for $\M(\vecx_{\shortminus uvu^*})$ and $\M(\vecx_{\shortminus uv})$ with $u^*\in N(u)$ an unmatched neighbor, the candidate match set satisfies
$$\CM_{\vecx_{\shortminus uv}}(u=x_u)=\CM_{\vecx_{\shortminus uvu^*}}(u=x_u)\cup\{u^*\}.$$
By the event definition \cref{def:detailed_profile_u_v_b}, we have $x_b<x_{u^*}$. So the min-rank candidate of $u$ in $\M(\vecx_{\shortminus uv}(u=x_u))$ remains $b$. By the min-rank candidate match lemma (\cref{Lem:matching_description_by_min_rank_candidate}), $u$ matches $b$ in $\M(\vecx_{\shortminus v})$. So $b$ is still the backup of $u$ with respect to $\M(\vecx)$. The final match profile of $u$ is hence $\{i_u\}\times\{i_{v}\}\times\{i_b\}$.

\medskip
\noindent $\bm{\prhi{(i_u,i_v,i_b)(i_{u^*},\bot)}:}$ With the same line of reasoning as the $\textsc{LOW}$ case, the min-rank candidate of $u$ in $\CM_{\vecx_{\shortminus uv}}$ is the better vertex among $\{b,u^*\}$. In the $\textsc{HIGH}$ case, $x_{u^*}<x_b$ so $u$ is matched to $u^*$ in $\M(\vecx_{\shortminus v})$. So $u^*$ is the backup of $u$ with respect to $\M(\vecx)$ and the final match profile of $u$ is $\{i_u\}\times\{i_{v}\}\times\{i_{u^*}\}$.

\medskip
\noindent $\bm{\pr{(i_u,i_v,i_b)(i_{u^*},[n])(i_u,i_b)}:}$ For $\vecx$ represented here, $u$ gets matched to $b$ in $\M(\vecx)$. Its backup in $\M(\vecx)$ either does not exist, in which case its rank is $\bot$, or $u$ has a backup which, by \cref{Lem:backup_has_large_rank}, lies in $[i_b,n]$. So the final match profile of $u$ takes the form $\{i_u\}\times\{i_b\}\times[i_b,\bot]$.

\medskip
\noindent $\bm{\pr{(i_u,i_v,i_b)(i_{u^*},[n])(i_u,[1,i_v])}}$ \textbf{s.t.} $\bm{i_{u^*}<i_v:}$ By definition \cref{def:detailed_profile_u_v_b}, both $u$ and $u^*$ are matched in $\M(\vecx)$ and further, $u$ is not made worse off by introducing $u^*$ as its match has rank $\leq x_v$ in $\M(\vecx)$. First consider the case where $u$ is not affected at all by inserting $u^*$. In such a case, $u$ still matches $v$ in $\M(\vecx)$. Now we reason about the backup of $u$ in $\M(\vecx)$. Consider removing $v$ to form the match $\M(\vecx_{\shortminus v})$. We reason about this match again by considering adding $u^*$ into $\M(\vecx_{\shortminus vu^*})$. Since $u$ has a backup $b$ with respect to $\M(\vecx_{\shortminus u^*})$, it is matched to $b$ in $\M(\vecx_{\shortminus vu^*})$. By \cref{Lem:basic_matching_property_inserting}, property 2, inserting $u^*$ does not make $u$ worse off if $x_{u^*}>x_u$, which is guaranteed if $i_{u^*}>i_u$. What this means is that if $i_{u^*}>i_u$, then $u$ is matched to a vertex at least as good as $b$ in $\M(\vecx_{\shortminus v})$. If we do not have $i_{u^*}>i_u$, any backup situation is possible provided that $i_{b'}\geq i_{v'}=i_v$. The expression $\overline{i_b}$ represents the upper bound for the new backup of $u$ with respect to $\M(\vecx)$. That is, $u$ has a final match profile in $\{i_u\}\times\{i_v\}\times[i_v,\overline{i_b}]$ when $u^*$ does not affect the matching of $u$. On the other hand, suppose $u$ is affected, i.e., it lies in the alternating path $\AP(\vecx,\vecx_{\shortminus u^*})$. Because $u$ does not become worse off, it is hence an odd-indexed vertex with its new match $v'$ having rank $i_{v'}\in[i_{u^*},i_v]$ and its new backup being $v$. So its final match profile lies in $\{i_u\}\times[i_{u^*},i_v]\times\{i_v\}$. Again, since $(i_u,i_v,i_v)$ is captured by the other box already, we delete this case and retain $\{i_u\}\times[i_{u^*},i_v-1]\times\{i_v\}$.

\medskip
\noindent $\bm{\pr{(i_u,i_v,i_b)(i_{u^*},[n])(i_u,[1,i_v])}}$ \textbf{s.t.} $\bm{i_{u^*}\geq i_v:}$ Assume $u^*$ does not affect $u$ when inserted. Then $u$ is matched to $v$ in $\M(\vecx)$. We still analyze the backup of $u$ in $\M(\vecx)$ by looking at what happens when $u^*$ gets inserted into $\M(\vecx_{\shortminus vu^*})$. The upper-bound reasoning still holds, so the match of $u$ in $\M(\vecx_{\shortminus v})$ is still upper-bounded by $\overline{i_b}$. For the lower bound, if the match of $u$ in $\M(\vecx_{\shortminus v})$ is better than $b$, then it is an odd-indexed vertex in $\AP(\vecx_{\shortminus v},\vecx_{\shortminus vu^*})$, and hence the better match of $u$ has its rank lower-bounded by $x_{u^*}$. This is where we conclude that the match of $u$ in $\M(\vecx_{\shortminus v})$, or equivalently, the backup of $u$ in $\M(\vecx)$ lies in $\left[\min\{i_b,i_{u^*}\},\xoverline{i_b}\right]$. Assume $u^*$ affects $u$ when inserted. It can only make $u$ better off by the restriction we inserted to $\vecx$ realizing this detailed profile. This again implies $u$ is an odd-indexed vertex. So this only happens, by monotonicity of alternating path vertices, when $x_{u^*}<x_{v}$. When $i_{u^*}\geq i_{v}$, this means that the new match of $u$ lies in $[i_{u^*},i_v]=\{i_v\}$ and also has a backup $v$ at rank $i_{v}$. So the final match profile of $u$ with respect to $\M(\vecx)$ is $\{i_u\}\times\{i_v\}\times\{i_v\}$. Since this can only happen when $x_{u^*}\leq x_v$, we are restricted to the case $i_{u^*}=i_v$ and this final match profile is included by $\{i_u\}\times\{i_v\}\times \left[\min\{i_b,i_{u^*}\},\xoverline{i_b}\right]$.
\end{proof}
Next we formally define the flow variables.
\begin{definition}[Flow variables from detailed profile]
\phantomsection
\label{def:flow_variables_detailed_profile}
For each fixed $i_{u^*}\in [n]$, detailed profile $s$, and eligible entry box $b\in BC_{n,n,n+1}(\beta)$, where $\beta$ is the corresponding support box in \Cref{tab:u_flow_entry_boxes}, we add the flow variable
\begin{align*}
    e_{s\to b}^{i_{u^*}}\tag{V7}
\end{align*}
representing the amount of flow from $s$ to the entry node $(i_{u^*})(b)$. We recursively introduce the remaining flow variables as
follows. 

Whenever a node $(i_{u^*})(b)$ has an incoming
flow variable, we introduce
\[
    f_{b\to b'}^{i_{u^*}}\tag{V7}
\]
for each eligible child $b'\in\textsc{CHILD}(b)$.
Each variable is introduced only once. We repeat this
process until no new flow variables are introduced.
\end{definition}
We complete the flow network by adding flow preservation constraints.
\begin{constraint}[Source flow preservation]
\label{constraint:u_flow_sources}
For each $i_{u^*}\in[n]$ and each detailed-profile source
$s$ with $u^*$ at rank $i_{u^*}$, impose
\[
    \sum_{b}
    e_{s\to b}^{i_{u^*}}
    =
    \Pr[s]. \tag{C12}
\]
\end{constraint}

\begin{constraint}[Flow conservation]
\label{constraint:u_flow_conservation}
For each $i_{u^*}\in[n]$ and each non-singleton box $b$ such that $(i_{u^*})(b)$ has at least one incoming flow defined, impose
\[
    \sum_{s}
    e_{s\to b}^{i_{u^*}}
    +
    \sum_{a}
    f_{a\to b}^{i_{u^*}}
    =
    \sum_{c}
    f_{b\to c}^{i_{u^*}} \tag{C12}
\]
\end{constraint}
For each final matching profile $(i_u,i_{v'},i_{b'})(i_{u^*})$, which corresponds to a sink node $(i_{u^*})(\{i_u\}\times\{i_{v'}\}\times\{i_{b'}\})$, we collect the incoming flow and show that the aggregated flow value represents the probability of $\vecx$ realizing the corresponding final match profile.
\begin{definition}[Final matching expressions]
\phantomsection
\label{def:final_matching_expression_Q}
For each
$(i_u,i_{v'},i_{b'},i_{u^*})
\in[n]^2\times[n]_{\bot}\times[n]$
such that $i_{b'}\geq i_{v'}$, let
\[
    t=\{i_u\}\times\{i_{v'}\}\times\{i_{b'}\}.
\]
Define the final match expression
\[
    Q[(i_u,i_{v'},i_{b'})(i_{u^*})]
    :=
    \sum_{s}
        e_{s\to t}^{i_{u^*}}
    +
    \sum_{b}
        f_{b\to t}^{i_{u^*}} \tag{E1}
\]
Empty sums are interpreted as zero.
\end{definition}
\begin{claim}
We can interpret $Q[(i_u,i_{v'},i_{b'})(i_{u^*})]$ as the probability of the following event:
$$
\text{$u$ has profile $(i_u,i_{v'},i_{b'})$ with respect to $\M(\vecx)$ with $u^*$ having rank $i_{u^*}$}.
$$
More precisely, when the detailed profile probabilities take their true values, we can choose a flow assignment satisfying \cref{constraint:u_flow_sources,constraint:u_flow_conservation} so that this interpretation holds.
\end{claim}
\begin{proof}
For every realization $\vecx$ in which $u$ is matched,
let $s(\vecx)$ be its corresponding source detailed profile,
and let $t(\vecx)$ be the final match profile of $u$ with respect to $\M(\vecx)$.
The source is unique because the source detailed profiles partition
the event that $u$ is matched.

By \cref{lem:entry_box_coverage}, there exists some entry flow $e^{i_{u^*}}_{s(\vecx)\to b}$ defined such that $t(\vecx)$ is covered by $b$. Because $t(\vecx)$ is an actual final match profile, it is hence eligible and there exists a path $\pi(\vecx)=s(\vecx)\to b=b_0\to b_1\to ...\to b_m=t(\vecx)$ in $\mathcal{B}_{n,n,n+1}$ where $f^{i_{u^*}}_{b_i\to b_{i+1}}$ is defined for every edge in the path. 

Now assign each entry and internal flow variable the probability
that the corresponding edge belongs to $\pi(\vecx)$:
\[
\begin{aligned}
    e_{s\to b}^{i_{u^*}}
    &:=
    \Pr\left[
        (s,b)\in\pi(\vecx) \wedge \text{rank of }u^*=i_{u^*}
    \right],\\
    f_{b\to b'}^{i_{u^*}}
    &:=
    \Pr\left[
        (b,b')\in\pi(\vecx) \wedge \text{rank of }u^*=i_{u^*}
    \right].
\end{aligned}
\]

Note that $\pi(\vecx)$ exists for every $\vecx$ where $u$ is matched, which means that every $s(\vecx)$ always enters some box $b$. Hence for any detailed profile $s$ in which $u$ is matched, the entry flow variables satisfy
\[
    \sum_{b}
        e_{s\to b}^{i_{u^*}}
    =
    \Pr_{\vecx}[s(\vecx)=s].
\]
At every intermediate node $b$, since $b$ is not a singleton, it is not $t(\vecx)$ for any $\vecx$, so it cannot be the end of any path $\pi(\vecx)$. We are guaranteed equal incoming and leaving flow for $b$. That is,
\[
    \sum_{s}
    e_{s\to b}^{i_{u^*}}
    +
    \sum_{a}
    f_{a\to b}^{i_{u^*}}
    =
    \sum_{c}
    f_{b\to c}^{i_{u^*}}.
\]
Finally, fix a final match profile
$t=(i_u,i_{v'},i_{b'})$.
A selected path enters $t$ exactly when $t(\vecx)=t$.
Consequently, 
\[
    Q[(i_u,i_{v'},i_{b'})(i_{u^*})]
    =
    \Pr_{\vecx}[t(\vecx)=t\; \wedge \;u^*\text{ having rank $i_{u^*}$}]=    \sum_{s}
    e_{s\to t}^{i_{u^*}}
    +
    \sum_{b}
    f_{b\to t}^{i_{u^*}}
\]
By the definition of $t(\vecx)$, this is precisely the
claimed event probability. This proves that for every graph and its induced true detailed profile probabilities, there exists a feasible flow assignment whose $Q$-value equals the final matching profile probabilities.
\end{proof}
\subsection{Flow Map from Victim Analysis}
\phantomsection
\label{sec:victim_analysis_flow}
Consider an alternating path $\AP(\vecx,\vecx_{\shortminus u^*})$ of length $>2$ where $u^*$ unmatches $u$. It contains at least the following disjoint vertices (as it has even length $>2$).
$$\AP(\vecx,\vecx_{\shortminus u^*})=(u^*,v^*,u_2,...,v,u)$$
Suppose this event happens with probability $p$. In this event, $u$ is unmatched and hence we cannot add the probability mass $p$ to the flow network as we did earlier. However, we know that all the remaining four vertices other than $u$ are matched. Since we picked $u$ uniformly at random with probability $\frac{1}{|V|}$, we have in total $\frac{4}{|V|}$ probability of choosing one of the remaining four vertices as the designated $u$ vertex\footnote{We omit disjointness considerations in this informal discussion. They will be addressed in the formal proof.}. So this bad event for $u$ actually induces a total probability mass of $4p$ across the whole event space for the uniformly random vertex $u$ to be matched. 

We call the uniform random vertex whose final matching profile we want to calculate the \emph{pivot} vertex. In the following flow network, we still start at the detailed profile probabilities with respect to $u$ and $u^*$ defined earlier, but we will not count the final matching probability of $u$, as we did in the previous flow network. We will instead pick vertices that are related to the matching event of $u$ and $u^*$ as the pivot vertex, and provide a bound for the final matching profile probabilities for the pivot vertex. Recall in \cref{sec:LP_setting_and_coarse_profile_probability}, we mentioned that the final matching profile probabilities $\pr{(i,j,k)}$ have the following equivalent interpretation.
\begin{itemize}
    \item The probability for a uniformly random vertex to have final matching profile $(i,j,k)$ with respect to $\M(\vecx)$.
    \item The expected number of vertices in $V$ to have final matching profile $(i,j,k)$ with respect to $\M(\vecx)$, normalized by $\frac{1}{|V|}$.
\end{itemize}
These pivot vertices will depend on $u$, and hence we do not argue that they are uniform random vertices. But they will contribute to the expected number of vertices having the respective final match profiles. For example, in the earlier specified alternating path, $v^*$ is matched to $u^*$ and has a backup $u_2$ with respect to $\M(\vecx)$. This directly implies that in expectation, there are at least $p|V|$ vertices to have final matching profile $(i_{v^*},i_{u^*},i_{u_2})$, as the expected number of such alternating paths, normalized by $\frac{1}{|V|}$, is $p$.

Now we formally define the entry flow variables through victim analysis. Whenever $u^*$ causes an alternating path of length $k\geq 4$, denote the path as 
$$\AP(\vecx,\vecx_{\shortminus u^*})=(u^*,v^*,u_2,u_3,...,v,u),$$
where $u_3$ might coincide with $v$ if the alternating path has length exactly $4$. If such an event happens, we use $v$ instead of $u_3$ to represent the vertex. 
\begin{definition}[Entry flow variables from victim analysis]
\phantomsection
\label{def:victim_entry_flow_variables}
\Cref{tab:victim_flow_entry_boxes} gives the construction of
the entry flows for victim analysis.
The left-hand column gives the detailed-profile probability
$\Pr[s]$, the middle column specifies the pivot vertex $w$,
and the right-hand column gives its support box $\beta$.
In the regular flow graph, the coordinates of $\beta$ represent the rank of $w$,
the rank of its match in $\M(\vecx)$, and the rank of its backup in $\M(\vecx)$, respectively. In the pairing flow graphs, the coordinates of $\beta$ represent the rank of $w$,
the rank of its match in $\M(\vecx^+)$, and the rank of its backup in $\M(\vecx^+)$, respectively, where $\vecx^+$ is defined in \cref{def:pairing_probability}.

There will be two classes of flow graphs: the regular flow graph and the pairing flow graphs. The regular flow graph uses one common copy of the flow network,
with each non-source node labeled by a single $b\in \mathcal{B}_{n,n,n+1}$. For the pairing flow graphs, we initialize a disjoint graph copy for each $i_{u^*}$ appearing in $I_{\mathrm{pairing}}$ (recall its definition in \cref{def:pairing_index_set}), with box nodes denoted by $(i_{u^*})(b)$.

For each listed source-pivot pair $(s,w)$, introduce
a source node with supply $\Pr[s]$ in its corresponding
flow graph, with entry edges to all eligible boxes
$b\in BC_{n,n,n+1}(\beta)$.
The entry and internal flow variables are formally
defined in \cref{def:victim_internal_flow_variables}.
\end{definition}

\begingroup
\small
\renewcommand{\arraystretch}{1.4}
\setlength{\tabcolsep}{4pt}
\captionsetup{font=small}

\edef\pivotcolumnwidth{\the\dimexpr .2\linewidth\relax}

\def\victimpivot#1{%
  \makebox[\pivotcolumnwidth][c]{%
    \makebox[0pt][l]{\hspace*{-5em}$#1$}%
  }%
}

\begin{longtable}{
  @{}
  >{\raggedright\arraybackslash}p{.5\linewidth}
  c
  >{\raggedright\arraybackslash}p{.27\linewidth}
  @{}
}

\toprule
Detailed-profile probability $\Pr[s]$
&
 \hspace*{-9em}\makebox[\pivotcolumnwidth][c]{Pivot $w$}
&
Support box $\beta$
\\
\midrule
\endfirsthead
\endhead

\endfoot
\endlastfoot

\multicolumn{3}{@{}l}{\textbf{Regular flow graph}}
\\
\midrule


$\prequal{(i_u,i_v,\bot)
(i_{u^*},i_{v^*})(i_{u_2})}$
&
\victimpivot{v^*}
&
$\{i_{v^*}\}\times\{i_{u^*}\}\times\{i_{u_2}\}$
\\[5pt]

$\prequal{(i_u,i_v,\bot)
(i_{u^*},i_{v^*})(i_{u_2})}$
&
\victimpivot{v}
&
$\{i_v\}\times\{i_{u_2}\}\times\{i_u\}$
\\[5pt]

\midrule


$\prlarger{(i_u,i_v,\bot)
(i_{u^*},i_{v^*})(i_{u_2})}$
&
\victimpivot{v^*}
&
$\{i_{v^*}\}\times\{i_{u^*}\}\times\{i_{u_2}\}$
\\[5pt]

$\prlarger{(i_u,i_v,\bot)
(i_{u^*},i_{v^*})(i_{u_2})}$
&
\victimpivot{u_3}
&
$[i_{v^*},i_v]\times\{i_{u_2}\}\times[i_{u_2},i_u]$
\\[5pt]

$\prlarger{(i_u,i_v,\bot)
(i_{u^*},i_{v^*})(i_{u_2})}$
&
\victimpivot{v}
&
$\{i_v\}\times[i_{u_2}+1,i_u]\times\{i_u\}$
\\[5pt]

\midrule


$\prshort{(i_u,i_v,\bot)(i_{u^*})}$
&
\victimpivot{v}
&
$\{i_v\}\times\{i_{u^*}\}\times\{i_u\}$
\\[5pt]

\midrule


$\pr{(i_u,i_v,\bot)(i_{u^*},\bot)}$
&
\victimpivot{u}
&
$\{i_u\}\times\{i_v\}\times\{i_{u^*}\}$
\\[5pt]

$\prhi{(i_u,i_v,i_b)(i_{u^*},\bot)}$
&
\victimpivot{u}
&
$\{i_u\}\times\{i_v\}\times\{i_{u^*}\}$
\\[5pt]

\midrule


$\prpf{(i_u,\bot,\bot)(i_{u^*})}$
&
\victimpivot{u}
&
$\{i_u\}\times\{i_{u^*}\}\times\{\bot\}$
\\[5pt]

$\pr{(i_u,\bot,\bot)
(i_{u^*},i_{v^*})(i_u,[i_{u^*},n])}$
&
\victimpivot{v^*}
&
$\{i_{v^*}\}\times\{i_{u^*}\}\times[i_{u^*},n]$
\\[5pt]

\midrule
\multicolumn{3}{@{}l}{\textbf{Pairing flow graph}}
\\
\midrule


$\begin{gathered}
\prequal{(i_u,i_v,\bot)
(i_{u^*},i_{v^*})(i_{u_2})(i_{u^*}^+,\bot)}
\end{gathered}$
&
\victimpivot{u_2}
&
$\{i_{u_2}\}\times\{i_{v^*}\}\times[i_{v^*},i_v]$
\\[5pt]

\midrule


$\begin{gathered}
\prlarger{(i_u,i_v,\bot)
(i_{u^*},i_{v^*})(i_{u_2})(i_{u^*}^+,\bot)}
\end{gathered}$
&
\victimpivot{u_2}
&
$\{i_{u_2}\}\times\{i_{v^*}\}\times[i_{v^*},i_v]$
\\[5pt]

$\begin{gathered}
\prlarger{(i_u,i_v,\bot)
(i_{u^*},i_{v^*})(i_{u_2})(i_{u^*}^+,\bot)}
\end{gathered}$
&
\victimpivot{u_{k-2}}
&
$[i_{u_2}+1,i_u]\times[i_{v^*},i_v]\times\{i_v\}$
\\

\bottomrule
\caption{Entry flow correspondence table for victim analysis}
\label{tab:victim_flow_entry_boxes}\\
\end{longtable}
\endgroup

\begin{lemma}[Coverage of the victim-analysis entry boxes]
\phantomsection
\label{lem:victim_entry_box_coverage}
Let $(s,w)$ be a source in
\Cref{tab:victim_flow_entry_boxes}, with support box $\beta$.

In the regular flow graph, for every realization $\vecx$ belonging to a
detailed profile $s$, the final match profile
$(i_w,i_{v'},i_{b'})$ of its listed pivot $w$ with respect
to $\M(\vecx)$ satisfies
\[
    (i_w,i_{v'},i_{b'})\in\beta.
\]

In the pairing flow graph, for a pairing detailed profile $s$ with indices
$(i_{u^*},i_{u^*}^+)$, consider its defining experiment:
sample $\vecx$, independently sample $x_{u^*}^+$ uniformly from
$
    \left[
        \frac{i_{u^*}^+-1}{n},
        \frac{i_{u^*}^+}{n}
    \right) 
\text{ and set }
    \vecx^+
    :=\vecx_{\shortminus u^*}(x_{u^*}^+).
$
For every joint realization $(\vecx,\vecx^+)$
satisfying the event defining $s$, the final match profile
$(i_w,i_{v'},i_{b'})$ of the listed pivot $w$ with respect
to $\M(\vecx^+)$ satisfies
\[
    (i_w,i_{v'},i_{b'})\in\beta.
\]
\end{lemma}

\begin{proof}
We prove the claim for each class of detailed profile $s$
and its listed pivot vertices.

\noindent
$\bm{\prequal{(i_u,i_v,\bot)
(i_{u^*},i_{v^*})(i_{u_2})}}$,
\textbf{with pivots $\bm{v^*}$ and $\bm{v}$:} By \cref{def:detailed_profile_u_v_bot}, for any $\vecx$ represented by $\prequal{(i_u,i_v,\bot)(i_{u^*},i_{v^*})(i_{u_2})}$, the alternating path satisfies $i_{u_2}=i_{u_{k-2}}$. Vertices $v^*$ and $v$ are the first and last odd-indexed vertices. By \cref{Lem:alternating_path}, their matches in $\M(\vecx)$ are $u^*$ and $u_{k-2}$ respectively. By \cref{Lem:Backup_in_alt_path}, their backups with respect to $\M(\vecx)$ are $u_2$ and $u$ respectively. So they have final match profiles $(i_{v^*},i_{u^*},i_{u_2})$ and $(i_{v},i_{u_{k-2}},i_{u})=(i_{v},i_{u_2},i_{u})$ respectively.

\medskip
\noindent
$\bm{\prlarger{(i_u,i_v,\bot)(i_{u^*},i_{v^*})(i_{u_2})}}$,
\textbf{with pivots $\bm{v^*}$, $\bm{u_3}$, and $\bm{v}$:} Note that by definition, any $\vecx$ represented by $\prlarger{(i_u,i_v,\bot)(i_{u^*},i_{v^*})(i_{u_2})}$ has an alternating path of length $>2$. Further, we know that the second even-indexed vertex $u_2$ has a different rank from the second-to-last even-indexed vertex $u_{k-2}$. We can hence infer that the alternating path in fact has length $\geq 6$. The three pivots $v^*$, $u_3$, and $v$ listed here are the first, second, and last odd-indexed vertices in the path. Again, by \cref{Lem:alternating_path}, property $2$, their matches in $\M(\vecx)$ are $u^*,u_2,u_{k-2}$ respectively. Their backups, by \cref{Lem:Backup_in_alt_path}, are $u_2,u_4,$ and $u$ respectively. By the monotonicity property of the alternating path, we have $i_{u^*}\leq i_{u_2}\leq i_{u_4}\leq i_{u_{}k-2}\leq i_u$ and $i_{v^*}\leq i_{u_3}\leq i_{v}$. Further, the definition of $\textsc{LARGER}$ probabilities requires $i_{u_2}<i_{u_{k-2}}$. Hence the final match profiles are restricted to the corresponding supports $\beta$ in \Cref{tab:victim_flow_entry_boxes}.

\medskip
\noindent
$\bm{\prshort{(i_u,i_v,\bot)(i_{u^*})}}$, \textbf{with pivot $\bm{v}$:} Any $\vecx$ represented by $\prshort{(i_u,i_v,\bot)(i_{u^*})}$ has an alternating path of length $2$. So the alternating path is exactly $(u^*,v,u)$. Hence $v$ has a final match profile $(i_v,i_{u^*},i_u)$.

\medskip
\noindent
$\bm{\pr{(i_u,i_v,\bot)(i_{u^*},\bot)}}$, \textbf{with pivot $\bm{u}$ and }$\bm{\prhi{(i_u,i_v,i_b)(i_{u^*},\bot)}}$, \textbf{with pivot $\bm{u}$:} In $\vecx$ represented here, introducing $u^*$ does not change the matching as it is unmatched in $\M(\vecx)$. So $u$ is matched to $v$. We only need to show that $u^*$ is the backup of $u$. We analyze the match of $u$ in $\M(\vecx_{\shortminus v})$ by looking at its candidate match set $\CM_{\vecx_{\shortminus uv}}(u=x_u)$. Note that since $(u,v)\in \M(\vecx)$, by \cref{Lem:basic_matching_property_removing}, removing them together does not change the matching, which means that $u^*$ is also unmatched in $\M(\vecx_{\shortminus uv})$. Hence further removing $u^*$ does not change the matching, i.e. $\M(\vecx_{\shortminus uv})=\M(\vecx_{\shortminus uvu^*})$. Since $u$ is either unmatched or matched to $b$ in $\M(\vecx_{\shortminus uvu^*}(u=x_u))$ we know that $\CM_{\vecx_{\shortminus uvu^*}}(u=x_u)$ is either empty or has $b$ as the min-rank candidate (this is by \cref{Lem:matching_description_by_min_rank_candidate}). Now because $u^*$ is unmatched in $\M(\vecx_{\shortminus uv})$, we have 
$$\CM_{\vecx_{\shortminus uv}}(u=x_u)=\CM_{\vecx_{\shortminus uvu^*}}(u=x_u)\cup \{u^*\}.$$
So the min-rank match candidate for $u$ in $\CM_{\vecx_{\shortminus uv}}(u=x_u)$ is either $u^*$ or $b$ (if $b$ exists). In both cases $\pr{(i_u,i_v,\bot)(i_{u^*},\bot)}$ and $\prhi{(i_u,i_v,i_b)(i_{u^*},\bot)}$, $u^*$ will be the min-rank candidate. So $u$ will be matched to $u^*$ in $\M(\vecx_{\shortminus v})=\M(\vecx_{\shortminus uv}(u=x_u))$.

\medskip
\noindent
$\bm{\prpf{(i_u,\bot,\bot)(i_{u^*})}}$, \textbf{with pivot $\bm{u}$:} In here, $u$ is matched to $u^*$ and when $u^*$ is removed, $u$ becomes unmatched. So $u$ has a final match profile $(i_u,i_{u^*},\bot)$.

\medskip
\noindent
$\bm{\pr{(i_u,\bot,\bot)(i_{u^*},i_{v^*})(i_u,[i_{u^*},n])}}$,
\textbf{with pivot $\bm{v^*}$:} Note that by introducing $u^*$, $u$ becomes matched. Further, by its definition, $u$ is not matched to $u^*$. So the alternating path caused by $u^*$ has length $\geq 3$, as $u$ is an odd-indexed vertex in it that is not $v^*$. This means that $u_2$, which is the backup of $v^*$ in $\M(\vecx)$, exists. We can hence conclude that $v^*$ has a final match profile in $\{i_{v^*}\}\times\{i_{u^*}\}\times[i_{u^*},n]$.

\medskip
\noindent
$\bm{\prequal{(i_u,i_v,\bot)(i_{u^*},i_{v^*})(i_{u_2})(i_{u^*}^+,\bot)}}$, \textbf{with pivot $\bm{u_2}$:} Fix a realized pair $(\vecx, \vecx^+)$ represented by $\prequal{(i_u,i_v,\bot)(i_{u^*},i_{v^*})(i_{u_2})(i_{u^*}^+,\bot)}$. All vertices have their ranks fixed except $u^*$ when we compare $\vecx$ and $\vecx^+$. We know that $u^*$ causes an alternating path in $\M(\vecx)$ and it becomes unmatched in $\M(\vecx^+)$, and hence we know that $\M(\vecx^+)=\M(\vecx_{\shortminus u^*})$, which, by the alternating path lemma, implies $u_2$ is matched to $v^*$ in $\M(\vecx^+)$. Now we analyze its backup. By \cref{Lem:Backup_in_alt_path}, $u_3$ is the backup of $u_2$ with respect to $\M(\vecx_{\shortminus u^*})$. This also implies that $u_3$ is the backup of $u_2$ with respect to $\M(\vecx_{\shortminus u^*}^+)$. By the min-rank candidate lemma, the fact that $u_2$ gets matched to $u_3$ in $\M(\vecx^+_{\shortminus v^*u^*})$ implies that $u_3$ is the min-rank candidate match in the set $\CM_{\vecx_{\shortminus v^*u_2u^*}}(u_2=x_{u_2})$. Now since $u^*$ is unmatched in $\M(\vecx^+)$ and $(u_2,v^*)\in \M(\vecx^+)$, removing $u_2,v^*$ together does not change the result of $u^*$ being unmatched. This implies 
$$\M(\vecx^+_{\shortminus v^*u_2})=\M(\vecx^+_{\shortminus v^*u_2 u^*}).$$
This implies that the only two possible states of $\CM_{\vecx^+_{\shortminus v^*u_2}}(u_2=x_{u_2})$ are either
$$\CM_{\vecx^+_{\shortminus v^*u_2u^*}}(u_2=x_{u_2})\quad\text{or}\quad \CM_{\vecx^+_{\shortminus v^*u_2u^*}}(u_2=x_{u_2})\cup\{u^*\}.$$
In either case, $u_3$ with rank $x_{u_3}\leq x_v< x_{u^*}^+$ is going to be the best choice of $u_2$. The inequality $x_v<x_{u^*}^+$ follows from \cref{Lem:basic_matching_property_inserting}, as when $x_{u^*}^+<x_v$, we are guaranteed that it is matched in $\vecx^+=\vecx_{\shortminus u^*}(x^+_{u^*})$. Now we can conclude that the final match profile of $u_2$ in $\M(\vecx^+)$ is $(i_{u_2},i_{v^*},i_{u_3})$. By monotonicity of the alternating path, we have $i_{u_3}\in[i_{v^*},i_v]$, which gives the support $\beta$ in the table. 

\medskip
\noindent
$\bm{\prlarger{(i_u,i_v,\bot)
(i_{u^*},i_{v^*})(i_{u_2})(i_{u^*}^+,\bot)}}$, \textbf{with pivots $\bm{u_2}$ and $\bm{u_{k-2}}$:}
The analysis is exactly the same as in the previous case. $u_2$ and $u_{k-2}$ are the second and second-to-last even-indexed vertices in the alternating path $\AP(\vecx,\vecx_{\shortminus u^*})$. So they are matched to $v^*$ and $u_{k-3}$ in $\M(\vecx^+)=\M(\vecx_{\shortminus u^*})$ respectively. Their backups are $u_3$ and $v$ in $\M(\vecx^+_{\shortminus u^*})$. By the same line of argument as the previous case, these vertices, because they have rank $<x_{u^*}^+$, remain the backups of $u_2$ and $u_{k-2}$ in $\M(\vecx^+)$. For \textsc{LARGER} alternating path profiles, we know that $i_{u_{k-2}}>i_{u_2}$. So the respective ranges of the final match profiles are
$$(i_{u_2},i_{v^*},i_{u_3})\in \{i_{u_2}\}\times \{i_{v^*}\}\times[i_{v^*},i_v]\quad\text{and}\quad(i_{u_{k-2}},i_{u_{k-3}},i_{v})\in [i_{u_2}+1,i_u]\times [i_{v^*},i_v]\times \{i_v\}.\qedhere$$
\end{proof}
Next we formally define the entry and internal flow
variables in the regular and pairing flow graphs.

\begin{definition}[Flow variables for victim analysis]
\phantomsection
\label{def:victim_internal_flow_variables}
For each source-pivot pair $(s,w)$ in
\cref{tab:victim_flow_entry_boxes}, let $\beta$ be its
corresponding support box.

For each $(s,w)$ pair in the regular graph and
eligible box $b\in BC_{n,n,n+1}(\beta)$, introduce
\[
    \eta_{s\to b}^{w} \tag{V8}
\]
representing the flow from source $(s,w)$ to box node
$b$ in the regular flow graph.

For each $(s,w)$ with the corresponding index $i_{u^*}\in [n_{\text{pairing}}]$ and each
eligible box $b\in BC_{n,n,n+1}(\beta)$ in the pairing flow graph, introduce
\[
    \eta_{s\to b}^{i_{u^*},w} \tag{V8}
\]
representing the flow from source $(s,w)$ to box node
$(i_{u^*})(b)$.

Starting from these entry variables, recursively
introduce the remaining flow variables as follows.

In the regular flow graph, whenever a non-singleton node $b$ has an incoming flow variable, introduce
\[
    \phi_{b\to b'}
    \qquad
    \text{for each eligible }b'\in\textsc{CHILD}(b) \tag{V8}
\]
representing the flow from $b$ to $b'$.

In each pairing flow graph indexed by $i_{u^*}$, whenever a non-singleton box node $(i_{u^*})(b)$ has
an incoming flow variable, introduce
\[
    \phi_{b\to b'}^{i_{u^*}}
    \qquad
    \text{for each eligible }b'\in\textsc{CHILD}(b), \tag{V8}
\]
representing the flow from $(i_{u^*})(b)$ to
$(i_{u^*})(b')$.
\end{definition}

We complete the flow networks by adding flow preservation
constraints.

\begin{constraint}[Source flow preservation for victim analysis]
\phantomsection
\label{constraint:victim_flow_sources}
For each (detailed profile, pivot) pair $(s,w)$ in the regular flow graph, impose
\[
    \sum_b \eta_{s\to b}^{w}=\Pr[s]. \tag{C13}
\]
For each (pairing detailed profile, pivot) pair $(s,w)$ in the pairing flow graph with its corresponding index $i_{u^*}$, impose
\[
    \sum_b \eta_{s\to b}^{i_{u^*},w}=\Pr[s]. \tag{C13}
\]

\end{constraint}

\begin{constraint}[Flow conservation for victim analysis]
\phantomsection
\label{constraint:victim_flow_conservation}
For each non-singleton box $b\in \mathcal{B}_{n,n,n+1}$ with at least one incoming
flow variable in the regular flow graph, impose
\[
    \sum_{(s,w)} \eta_{s\to b}^{w}
    +
    \sum_a \phi_{a\to b}
    =
    \sum_c \phi_{b\to c}. \tag{C13}
\]
For each non-singleton box $b$ such that $(i_{u^*})(b)$
has at least one incoming flow variable in the pairing
flow graph indexed by $i_{u^*}$, impose
\[
    \sum_{(s,w)} \eta_{s\to b}^{i_{u^*},w}
    +
    \sum_a \phi_{a\to b}^{i_{u^*}}
    =
    \sum_c \phi_{b\to c}^{i_{u^*}}. \tag{C13}
\]
All sums range only over flow variables defined in the
corresponding flow graph.
\end{constraint}
Note that once they have entered the flow graph, the flows forget the pivot and the $(s,w)$ pair they arise from, and only care about the final matching profile box, i.e., $b$, and which graph they are in, as indexed by $i_{u^*} \text{ and }\emptyset$.

Finally we use the flow network to bound the final match profile expressions.
\begin{constraint}[Victim-analysis bounds on final profiles]
\phantomsection
\label{constraint:victim_flow_profile_bounds}

For each final match profile $(i_u,i_{v'},i_{b'})$ and each $i_{u^*}\in [n_{\text{pairing}}]$, let $b=\{i_u\}\times \{i_{v'}\}\times \{i_{b'}\}$ and enforce
\[
    \sum_{(s,w)}\eta^w_{s\to b}+\sum_{a}\phi_{a\to b}+\sum_{(s,w)}\eta^{i_{u^*},w}_{s\to b}+\sum_{a}\phi^{i_{u^*}}_{a\to b}
    \leq \pr{(i_u,i_{v'},i_{b'})} \tag{C14}
\]
\end{constraint}
\begin{proof}
Intuitively, for each $i_{u^*}\in[n_{\mathrm{pairing}}]$, we pair the regular flow graph with the pairing flow graph indexed by $i_{u^*}$. For each pair, we show
that the sum of their flows accumulated at the sink
$\{i_u\}\times\{i_{v'}\}\times\{i_{b'}\}$ is a lower bound
for $\pr{(i_u,i_{v'},i_{b'})}$.

The intuition behind the bound is simple. Suppose a
detailed profile $s$ occurs with probability $p$, and $w$
is one of its listed pivots in \Cref{tab:victim_flow_entry_boxes}. Whenever this event occurs,
the actual final matching profile of $w$ belongs to the
corresponding support box $\beta$, which is guaranteed by \cref{lem:victim_entry_box_coverage}. We therefore distribute
$p$ units of probability among the singleton profiles in
$\beta$, according to the actual profile of $w$.

To justify summing these flows, we show that for each fixed rank vector $\vecx$ and pivot $w\in V$, it is reflected in at most one of the sources $(s,w)$, for each fixed pair of regular and pairing graphs. I.e., we are not double counting any of the pivot vertices. We first explain this for the regular graph, then for each pairing graph, and finally show that their contributions
do not overlap for each pair. The key observation to prove disjointness is the following fact: For each $(s,w)$ pair, the victim of the match of $w$ is always either $u$ or $u^*$, if it exists.

\medskip
\noindent\textbf{Regular flow graph:}
Fix $\vecx$ and a selected pivot $w$, and let $z$ be its
match in $\M(\vecx)$. The key is to identify the pair
$(z,\operatorname{Vic}(z))$, where
$\operatorname{Vic}(z)$ is the victim of $z$ in $\M(\vecx)$.
We show that this pair, together with $\vecx$, determines
at most one source $s$.

For the \textsc{short}, \textsc{equal}, and
\textsc{larger} sources (the first six rows in \cref{tab:victim_flow_entry_boxes}), every listed pivot is an
odd-indexed vertex of the alternating path
$$    \AP(\vecx,\vecx_{\shortminus u^*})
    =(u^*,v^*,u_2,\ldots,v,u).$$
The corresponding match $z$ is the preceding even-indexed vertex,
which is a blocker of $u$ by \cref{Lem:Blocker_in_alt_path_even}. Therefore, $\operatorname{Vic}(z)=u$.

The unique victim of $z$ therefore identifies $u$. Since $\vecx$
is fixed, the detailed profile $s$ of $u$ is uniquely
determined. Within the same profile $s$, the listed pivots are also
distinct: the \textsc{short} case selects $v$; the
\textsc{equal} case selects $v^*$ and $v$; and the
\textsc{larger} case selects $v^*,u_3$, and $v$.
In the \textsc{larger} case, $i_{u_2}<i_{u_{k-2}}$ guarantees
that all of the three vertices are distinct.
Hence $w$ is counted at most once in these. Furthermore, we note that all these pivots satisfy $w\neq\operatorname{OPT}(\operatorname{Vic}(z))$, i.e., $w$ is not the optimum partner of the victim of its match. This is because $\operatorname{OPT}(\operatorname{Vic}(z))=u^*$ is the initial vertex of the path.

Next, consider the source-pivot pairs
\[
    \pr{(i_u,i_v,\bot)(i_{u^*},\bot)}\text{ with pivot }u
    \qquad
    \text{and}\qquad
    \prhi{(i_u,i_v,i_b)(i_{u^*},\bot)}\text{ with pivot }u .
\]
Here $w=u$ and $z=v$. In both cases, $u^*$ is unmatched,
and we showed in the proof of \cref{lem:victim_entry_box_coverage} that $v$ is a blocker of $u^*$. Hence
\[
    \operatorname{Vic}(z)=u^*,
    \quad \text{ and }\quad
    w=\operatorname{OPT}(\operatorname{Vic}(z)).
\]
The second property distinguishes these two cases from the first $6$ cases, where $w\neq\operatorname{OPT}(\operatorname{Vic}(z))$. In addition, these two cases both count $u$ as the pivot. These two cases represent disjoint $\vecx$ sets because they have different coarse profiles with respect to $\M(\vecx_{\shortminus u^*})$: one is $(i_u,i_v,\bot)$ and the other is $(i_u,i_v,i_b)$.

Finally, consider
\[
    \prpf{(i_u,\bot,\bot)(i_{u^*})}\text{ with pivot }u,
    \qquad\text{and}
    \qquad
    \pr{(i_u,\bot,\bot)
    (i_{u^*},i_{v^*})(i_u,[i_{u^*},n])}\text{ with pivot }v^*.
\]
In both cases, we have $z=u^*$ and inserting $u^*$ causes the previously unmatched $u$ to be matched.
So the alternating path has odd length and $z$
has no victim. These pairs therefore cannot overlap
any of the preceding pairs.

These two cases do not overlap each other because in the first case, the pivot gets matched to its optimum partner $\opt(w)$, whereas in the second case, the pivot gets matched to a vertex different from its optimum partner.

\medskip
\noindent\textbf{Pairing flow graph:}
Fix a pairing index $i_{u^*}$, a final rank vector
$\vecx^+$, and a pivot $w$. Let $z$ be the match of
$w$ in $\M(\vecx^+)$. When $\vecx^+$ satisfies the pairing detailed profile description (\cref{def:pairing_probability}), there exists a pairing $\vecx$ where $u^*$ causes an alternating path that unmatches $u$. The pivot $w$ is an even-indexed vertex in the alternating path. Since $u^*$ is unmatched in $\M(\vecx^+)$, we have $\M(\vecx^+)=\M(\vecx_{\shortminus u^*})$ and hence $z$, the match of $w$, is the previous odd-indexed vertex in the alternating path. I.e. $z=v^*$ and $u_{k-3}$ respectively. By \cref{Lem:Blocker_in_alt_path_odd}, $z$ is a blocker of $u^*$ in $\M(\vecx^+)$. Thus, every pairing source selecting this fixed $w$
has the same $\operatorname{Vic}(z)$, which is $u^*$.

Now fix an earlier rank
\[
    x_{u^*}\in
    \left[\frac{i_{u^*}-1}{n},\frac{i_{u^*}}{n}\right).
\]
Together with $\vecx^+$, this determines the earlier
vector $\vecx$, its alternating path, and the detailed
profile $s$. Within the same profile $s$, the listed pivots are
distinct: the \textsc{equal} case selects $u_2$,
while the \textsc{larger} case selects $u_2$ and
$u_{k-2}$, with $i_{u_2}<i_{u_{k-2}}$. This implies that for any fixed pair $(\vecx,\vecx^+)$, the detailed pairing profile $s$ it specifies selects distinct pivots $w$.

There is one subtlety in passing from this pointwise
argument to a probability bound. The pairing probabilities
are defined by sampling $\vecx$ and resampling $u^*$
within a specified larger rank interval. The probability comes from a joint distribution $(\vecx,\vecx^+)$. What we want in our flow network is a uniform random rank vector $\vecx^+$.

To do so, sample $\vecx^+$ uniformly at random first.
For each fixed $\vecx^+$ and pivot $w$, if it is accounted for, then $\operatorname{Vic}(z)$ identifies $u^*$. We then average over the distribution $(\vecx^+,\vecx)$ where $\vecx$ is formed by uniformly sampling $x_{u^*}\in [\frac{i_{u^*}-1}{n},\frac{i_{u^*}}{n})$. The preceding argument shows that each pair $(\vecx^+,\vecx)$ selects $w$ at most once, so the resulting weight assigned to $w$ is at most $1$.

The pairing probabilities in
\cref{def:pairing_probability} are preserved by this
reversal. To see this, fix the earlier and later intervals
$i_{u^*}$ and $i_{u^*}^+$.
Sample $\vecx^+$ with independent uniform ranks on
$[0,1)$, and independently sample
\[
    x_{u^*}\sim\operatorname{Unif}
    \left[
        \frac{i_{u^*}-1}{n},\frac{i_{u^*}}{n}
    \right).
\]
Replacing the rank of $u^*$ by $x_{u^*}$ gives $\vecx$.
For $j\in\{5,6\}$, the corresponding pairing probability
equals
\[
    \Pr_{(\vecx^+,x_{u^*})}\!\left[
        \mathcal{E}(\vecx)\wedge \mathcal{E}_j(\vecx)
        \wedge x_{u^*}^+\in \left[\frac{i_{u^*}^+-1}{n},\frac{i_{u^*}^+}{n}\right)\wedge 
        u^*\text{ is unmatched in }\M(\vecx^+)
    \right].
\]
Here, $\mathcal{E}(\vecx)$ and $\mathcal{E}_j(\vecx)$ denote the events
from \cref{def:detailed_profile_u_v_bot}, evaluated
on the earlier vector $\vecx$.

Indeed, both descriptions reduce to the same experiment:
sample $\vecx_{\shortminus u^*}$ uniformly at random, then independently
sample $x_{u^*}$ and $x_{u^*}^+$ uniformly within
their prescribed intervals $i_{u^*}$ and $i_{u^*}^+$. Under this experiment, the
pairing probability is
\[
    \frac{1}{n}
    \ev_{(\vecx,\vecx^+)}\!\left[
        \mathbf{1}\left\{
            \mathcal{E}(\vecx)\wedge \mathcal{E}_j(\vecx)
            \wedge
            u^*\text{ is unmatched in }\M(\vecx^+)
        \right\}
    \right].
\]
In the original description, the factor $1/n$ is the
probability that the earlier rank lies in interval
$i_{u^*}$. In the reversed description, it is the
probability that the latter rank lies in interval
$i_{u^*}^+$. The conditional distribution of the two
vectors is identical.

This subtle point here matters because we count pivots in the
final vector $\vecx^+$, while the earlier vector $\vecx$ only
serves as a witness to show that the match of $w$ has
$u^*$ as its victim (we need this witness to invoke \cref{Lem:Blocker_in_alt_path_odd}). For each fixed $\vecx^+$ and $w$, averaging over the earlier ranks $x_{u^*}$ within one interval $[\frac{i_{u^*}-1}{n},\frac{i_{u^*}}{n})$ gives all such potential
witnesses a total weight of $1$.
The $(\vecx^+,w)$ pair may admit witnesses in several earlier
intervals $i_{u^*}^1< i_{u^*}^2<...< i_{u^*}^k$, each of which gives its own averaged result. Summing over
different $i_{u^*}$ can therefore assign total weight
greater than $1$ to the same $(\vecx^+,w)$ pair. This is why we only combine the regular graph with at most one of the pairing graphs each time.

\medskip
\noindent\textbf{Disjointness between the regular and pairing graphs:}
Fix $\vecx^+$ and a pivot $w$ that is represented by a pairing detailed profile. Let $z$ be its match in $\M(\vecx^+)$. As shown earlier, $\operatorname{Vic}(z)=u^*$.

Let $w'$ be a pivot, selected by one of the regular source profiles $s$, also with rank vector $\vecx^+$. If $z'$, the match of $w'$ in $\M(\vecx^+)$, does not have a victim, then $w'\neq w$. This shows that
\[
    \prpf{(i_u,\bot,\bot)(i_{u^*})}\text{ with pivot }u,
    \qquad\text{and}
    \qquad
    \pr{(i_u,\bot,\bot)
    (i_{u^*},i_{v^*})(i_u,[i_{u^*},n])}\text{ with pivot }v^*,
\]
do not overlap the pairing graph.

The regular sources
\[
    \pr{(i_u,i_v,\bot)(i_{u^*},\bot)}\text{ with pivot }u
    \quad\text{and}\quad
    \prhi{(i_u,i_v,i_b)(i_{u^*},\bot)}\text{ with pivot }u
\]
satisfy $\operatorname{Vic}(z')=\opt(w')$. This cannot happen for the pivot $w$ selected by the pairing profile. So these two cases are also disjoint from the pairing flow graph.

It remains to consider the regular \textsc{short},
\textsc{equal}, and \textsc{larger} sources. For a pairing pivot $w$,
the optimum partner of $\operatorname{Vic}(z)$ is
matched strictly later than $w$. Recall that in the pairing experiment $(\vecx,\vecx^+)$, $u^*$ is $\operatorname{Vic}(z)$ in $\M(\vecx^+)$. In $\M(\vecx)$, it caused an alternating path that ends at $u$, which is the optimum partner of $\operatorname{Vic}(z)$. $w$ is one even-indexed vertex before $u$ in that path. In $\M(\vecx_{\shortminus u^*})$, $w$ is matched at a time strictly earlier than $u$. Since $\M(\vecx^+)=\M(\vecx_{\shortminus u^*})$, the same comparison holds in $\M(\vecx^+)$, and hence $w$ is also matched strictly earlier than $\opt(\operatorname{Vic}(z))=u$.

For a pivot $w$ in the regular graph specified by one of the three \textsc{short},
\textsc{equal}, and \textsc{larger} sources, the same optimum partner of $\operatorname{Vic}(z)$ is now $u^*$. But note that $u^*$ itself incurred the alternating path, which goes through $w$ and eventually unmatches $u=\operatorname{Vic}(z)$. Hence in these three classes of profiles, $\opt(\operatorname{Vic}(z))$ is always matched no later than the pivot $w$. This shows that these three classes are also disjoint from the pairing probabilities.

\medskip
Finally, fix a final profile $(i_u,i_{v'},i_{b'})$.
For every $\vecx^+$, each pivot $w$ with this profile
is counted at most once in the regular graph.
Its total contribution from each fixed pairing graph is also at most $1$. The two contributions are disjoint by the argument above, so their sum is at most $1$.

Summing over vertices with this profile, dividing
by $|V|$, and averaging over $\vecx^+$ gives the constraint
\[
    \sum_{(s,w)}\eta^w_{s\to b}+\sum_{a}\phi_{a\to b}+\sum_{(s,w)}\eta^{i_{u^*},w}_{s\to b}+\sum_{a}\phi^{i_{u^*}}_{a\to b}
    \leq \pr{(i_u,i_{v'},i_{b'})}
\]
where the routing can be realized by sending the contribution of each pivot to its
actual final profile, so the left-hand side is
exactly the combined flow accumulated at the
corresponding sink.
\end{proof}

\subsection{Final Match Expression Constraints}
We have the following natural constraints for the final matching profiles $Q[(i_u,i_{v'},i_{b'})(i_{u^*})]$.
\begin{constraint}
    For each $i_u,i_{v'},i_{b'}\in[n]^2\times[n]_{\bot}$ s.t. $i_{b'}\geq i_{v'}$, enforce
    \begin{align*}
        \sum_{i_{u^*}=1}^n Q[(i_u,i_{v'},i_{b'})(i_{u^*})]=\pr{(i_u,i_{v
        '},i_{b'})}\tag{C15}
    \end{align*}
    Similarly, for each $i_u,i_{v'},i_{u^*}\in[n]^3$, enforce
    \begin{align*}
        \sum_{i_{b'}=i_{v'}}^n Q[(i_u,i_{v'},i_{b'})(i_{u^*})]+Q[(i_u,i_{v'},\bot)(i_{u^*})]=\pr{(i_u,i_{v
        '})(i_{u^*})}\tag{C15}
    \end{align*}
\end{constraint}
\begin{proof}
    Recall the definition of $\pr{(i_u,i_{v'},i_{b'})}$ and $\pr{(i_u,i_{v'})(i_{u^*})}$ from \cref{def:coarse_profile}. These two constraints are simply enforcing the law of total probability.
\end{proof}
We can also upper-bound the probability of finer $\textsc{short}$ alternating path probabilities defined in \cref{def:refined_short_probability} with $Q$.
\begin{constraint}
    For $i_u,i_v,i_{u^*},i_{b^*}$ such that the more finely partitioned $\Pr_{\textsc{short}}$ probabilities are defined in \cref{def:refined_short_probability}, we impose
    \begin{align*}
        \prshort{(i_u,i_v,\bot)(i_{u^*},i_v,i_{b^*})}\leq Q[(i_{u^*},i_{v},i_{b^*})(i_u)] \tag{C16}
    \end{align*}
\end{constraint}
\begin{proof}
    Because $u$ is chosen uniformly at random, its perfect match $u^*$ is also a uniform random vertex. For any vector $\vecx$ where $u^*$ causes an alternating path that unmatches $u$ and further has a backup $b^*$, the final match profile of $u^*$ is $(i_{u^*},i_v,i_{b^*})$ with its perfect match $u$ sitting at rank $i_{u}$. 
\end{proof}

Fix $\vecx$. We notice that either the match of $u^*$ is at least as good as $u$, or $u^*$ is matched later than $u$; in this case, $u^*$ will serve as a candidate backup of $u$. The following constraint expresses this fact.
\begin{constraint}
    For $i_u,i_{u^*}\in [n]^2$:
    \begin{align*}
\sum_{i_{v'}=1}^{i_{u^*}}\sum_{i_{b'}=i_{v'}}^{i_{u^*}}Q[(i_u,i_{v'},i_{b'})(i_{u^*})]+\sum_{i_{v^*}=1}^{i_{u}}\pr{(i_{u^*},i_{v^*})(i_u)}\geq \frac{1}{n^2}\tag{C17}
    \end{align*}
\end{constraint}
\begin{proof}
   Let $\mathcal{E}$ be the event that $u,u^*$ have ranks $i_{u},i_{u^*}$ respectively. The first term on the LHS is the probability of $\mathcal{E}\wedge u$ having a backup with rank $\leq i_{u^*}$. The second term represents the probability of $\mathcal{E}\wedge u^*$ getting matched to a vertex with rank $\leq i_{u}$. The RHS simply represents $\pr{\mathcal{E}}$. We prove that either the match of $u^*$ is at least as good as $u$, or $u$ has a backup with rank $\leq x_{u^*}$. Once we prove this, the constraint follows immediately.

   Suppose $v^*$, the match of $u^*$, is worse than $u$, or that $u^*$ is unmatched. This immediately implies $u$ is not unmatched in $\M(\vecx)$. As $u^*$ would prefer $u$ over its current match (also over being unmatched), $u^*$ cannot leave $u$ unmatched. Let $v'$ be the current match of $u$. Consider removing $\{u,v'\}$ from the graph. Since they are matched to each other, the remaining matching stays unchanged by \cref{Lem:basic_matching_property_removing}, i.e., $\M(\vecx_{\shortminus uv'})\cup\{(u,v')\}=\M(\vecx)$. So $u^*$ is also matched to $v^*$ (or unmatched respectively) in $\M(\vecx_{\shortminus uv'})$. Since we assumed that $x_{v^*}>x_{u}$ (or $u^*$ is unmatched), this implies $u^*\in \CM_{\vecx_{\shortminus uv'}}(u=x_u)$. By \cref{Lem:matching_description_by_min_rank_candidate}, the match of $u$ in $\M(\vecx_{\shortminus uv'}(u=x_u))=\M(\vecx_{\shortminus v'})$ has rank at most $x_{u^*}$. This proves that $u$ has a backup $b'$ at rank $\leq x_{u^*}$ with respect to $\M(\vecx)$.
\end{proof}

\section{Monotonicity Constraints}
\phantomsection
\label{sec:monotonicity_constraint}
In this section we present monotonicity properties describing the matching behavior when one of $u,v,u^*,v'$ is permuted while others are fixed. 
\subsection{Demoting $v$}
\begin{constraint}
    For $i_u,i_v,i_b\in [n]^3$ such that $i_v+1<i_b$, we impose the constraint:
    \begin{align*}
        \prminusus{(i_u,i_v,i_b)}\leq \prminusus{(i_u,i_v+1,i_b)}.\tag{C18}
    \end{align*}
    Further, fix $i_{u^*}\in [n]$ such that $i_{u^*}\leq i_u$. We also impose
    \begin{align*}
        &\frac{1}{n}\prminusus{(i_u,i_v,i_b)}-\pr{(i_u,i_v,i_b)(i_{u^*},[n])(i_u,i_b)}\\
        \leq &\frac{1}{n}\prminusus{(i_u,i_v+1,i_b)}-\pr{(i_u,i_v+1,i_b)(i_{u^*},[n])(i_u,i_b)}.\tag{C18}
    \end{align*}
\end{constraint}
\begin{proof}
    The first constraint simply imposes \cref{lemma:same_match_before_backup}. When $i_v+1<i_b$, we know that for any $\vecx$ such that $x_v\in [\frac{i_v-1}{n},\frac{i_v}{n})$, we have $x_v+\frac{1}{n}\in [\frac{i_v}{n},\frac{i_v+1}{n})$, and hence $x_v+\frac{1}{n}<\frac{i_b-1}{n}\leq x_b$. So we could invoke the same match property and claim $\M(\vecx_{\shortminus u^*})=\M(\vecx_{\shortminus vu^*}(v=x_v+\frac{1}{n}))$. This implies that with probability at least $\prminusus{(i_u,i_v,i_b)}$, $u$ continues to match to $v$ when $v$ is permuted from rank $i_v$ to rank $i_v+1$.

    The second constraint refines the first constraint further. It states that for any $\vecx$ such that $u$ is matched to $v$ with backup $b$ in $\M(\vecx_{\shortminus u^*})$, if $u$ is not worse off in $\M(\vecx)$, then demoting the rank of $v$ by $\frac{1}{n}$ still does not make $u$ worse off. That is, let $\vecx^+$ be the rank vector $\vecx$ with $v$ demoted to rank $x_v+\frac{1}{n}$. We claim that if $u^*$ did not make $u$ worse off in $\M(\vecx)$ compared to $\M(\vecx_{\shortminus u^*})$, then $u^*$ also does not make $u$ worse off in $\M(\vecx^+)$ compared to $\M(\vecx_{\shortminus u^*}^+)$. 
    
    By \cref{lemma:same_match_before_backup}, assuming $u^*$ is removed, demoting the rank of $v$ by $\frac{1}{n}$ does not change the matching, so $u$ is still matched to $v$, and hence $\M(\vecx^+_{\shortminus u^*})=\M(\vecx_{\shortminus u^*})$. Now we introduce $u^*$ to both rank vectors. Note that $u$ becomes worse off by introducing $u^*$ if and only if $u$ is an even-indexed vertex in their respective alternating paths $\AP(\vecx,\vecx_{\shortminus u^*})$ and $\AP(\vecx^+,\vecx^+_{\shortminus u^*})$. This happens iff $v$ is an odd-indexed vertex, which then gets matched to a vertex better than $u$. We assumed that this does not happen in $\vecx$, which means that in $\M(\vecx)$, the match of $v$ has rank $\geq x_u$. By \cref{lemma:worse_vertex_worse_match}, the match of $v$ in $\M(\vecx^+)=\M(\vecx_{\shortminus v}(x_v+\frac{1}{n}))$, can only have rank $\geq x_u$. So $v$ cannot be an odd-indexed vertex in $\AP(\vecx^+,\vecx^+_{\shortminus u^*})$. This finishes the proof.

    The indexing requirement $i_{u^*}\leq i_u$ is simply imposed so that $\pr{(i_u,i_v,i_b)(i_{u^*},[n])(i_u,i_b)}$ and $\pr{(i_u,i_v+1,i_b)(i_{u^*},[n])(i_u,i_b)}$ are defined and not zero. Otherwise the second constraint reduces to the first one.
\end{proof}
The next constraint states that whenever $u^*$ causes a $\textsc{short}$ alternating path of length $2$ unmatching $u$, then demoting $v$ below $u$ will cause $u^*$ to match $u$, unless $u^*$ has a backup better than $u$.
\begin{constraint}
    For each $i_u,i_v,i_{u^*},j\in [n]^4$ such that both $i_v,i_{u^*}\leq i_u<j$, we impose the following constraint.
    \begin{align*}
        \prshort{(i_u,i_v,\bot)(i_{u^*})}-\sum_{i_{b^*}=i_v}^{i_u}\prlo{(i_{u^*},i_v,i_{b^*})(i_u,\bot)}\leq \prpf{(i_u,j,\bot)(i_{u^*})}.\tag{C19}
    \end{align*}
\end{constraint}
\begin{proof}
    In this constraint, we briefly use the fact that $u$ is a vertex chosen uniformly at random, which implies its perfect match $u^*$ is also a uniformly chosen vertex. Hence we could swap $u$ and $u^*$ and look at the profile of $u^*$ with respect to $\M(\vecx_{\shortminus u})$. We do this for the second term.

    We start by looking at the event such that $u^*$ causes an alternating path of length $2$ that unmatches $u$. For fixed $i_u,i_v,i_{u^*}$, this happens with probability $\prshort{(i_u,i_v,\bot)(i_{u^*})}$. Since $u$ is unmatched in $\M(\vecx)$, we know that removing $u$ does not affect the matching. Hence $u^*$ is matched to $v^*=v$ in $\M(\vecx_{\shortminus u})$. Let $b^*$ be the backup of $u^*$ in $\M(\vecx_{\shortminus u})$, if it exists. We show that if we demote $v$ to a rank $x_v^+=x_v+\frac{j-i_v}{n}$, and let $\vecx^+=\vecx_{\shortminus v}(x_v^+)$ be the new rank vector, then $u^*$ will be matched to $u$ in $\M(\vecx^+)$, unless $b^*$ is better than $u$, i.e., $x_{b^*}<x_u$. 
   
     Assume $x_{b^*}>x_u$ or $b^*$ does not exist. By the min-rank candidate match lemma \cref{Lem:matching_description_by_min_rank_candidate}, we only need to show that $u$ is in $\CM_{\vecx^+_{\shortminus u^*}}(x_{u^*})$ and has the smallest rank. Since $(u,v)\in \M(\vecx^+_{\shortminus u^*})$, and we demoted $v$ to rank $j>i_u$, this implies $i_{u^*}\leq i_u<j$ and hence the new rank of $v$ is $>x_{u^*}$. This shows that $u\in \CM_{\vecx^+_{\shortminus u^*}}(x_{u^*})$. Assume towards a contradiction that there exists a vertex $w\in \CM_{\vecx^+_{\shortminus u^*}}(x_{u^*})$ such that $x_w<x_u$. Since $(u,v)\in \M(\vecx^+_{\shortminus u^*})$, removing them together does not affect the rest of the matching $\M(\vecx^+_{\shortminus u^*})$. Hence we have 
    $$\CM_{\vecx^+_{\shortminus uvu^*}}(u^*=x_{u^*})\cup\{u,v\}=\CM_{\vecx^+_{\shortminus u^*}}(u^*=x_{u^*})\ni w.$$
    Since $x_w<x_u<x_v^+$, we have that 
    $$w\in \CM_{\vecx^+_{\shortminus uvu^*}}(u^*=x_{u^*})=\CM_{\vecx_{\shortminus uvu^*}}(u^*=x_{u^*}).$$ 
    By the min-rank candidate match lemma, $u^*$ is matched to a vertex with rank $\leq x_w$ in $\M(\vecx_{\shortminus uvu^*}(u^*=x_{u^*}))=\M(\vecx_{\shortminus uv})$. Notice that this matching is exactly the matching where we removed $v$ from $\M(\vecx_{\shortminus u})$. By our assumption, $u^*$ has a backup $b^*$ at rank $x_{b^*}>x_u$ with respect to $\M(\vecx_{\shortminus u})$. By \cref{Lem:worse_match_is_always_backup}, we know that $u^*$ is matched to $b^*$ in $\M(\vecx_{\shortminus uv})$ when $b^*$ exists and becomes unmatched if $b^*$ does not exist. Either case contradicts the fact that the match of $u^*$ in $\M(\vecx_{\shortminus uv})$ has rank $\leq x_w$.

    Note that the second summation term upper bounds the probability of the event where $u^*$ is matched to $v^*=v$ and has a backup $b^*$ with rank $x_{b^*}<x_u$ while $u$ is unmatched. The RHS term includes all the $\vecx^+$ such that $u^*$ is matched to $u$. The profile of $u$ in $\M(\vecx^+_{\shortminus u^*})$ has to be $(i_u,j,\bot)$, since by \cref{lemma:same_match_before_backup}, $u$ is still matched to $v$ when we demote $v$ to any $x_v^+\in[x_v,1)$.
\end{proof}
Before describing the next constraint, we prove the following matching properties.
\begin{lemma}[Backup-Jump Matching Property]
\phantomsection
\label{lemma:backup_jump_property}
Suppose $v$ is matched to $u$ in $\vecx$ and has a backup $b$ at rank $x_b$ with respect to $\M(\vecx)$. Fix $y\in[x_v,1)$. When we demote the rank of $v$ to $y$, if $v$ no longer matches $u$ in $\M(\vecx_{\shortminus v}(y))$, then its match is at most as good as $b$ (with the possibility that $v$ becomes unmatched). If $v$ does not have a backup $b$, then it is unmatched.
\end{lemma}
\begin{proof}
    We will show the following inclusion relationship of the candidate match set (recall its definition in \cref{Lem:matching_description_by_min_rank_candidate}).
    $$\CM_{\vecx_{\shortminus v}}(y)-\{u\}\subseteq\CM_{\vecx_{\shortminus v}}(x_v)-\{u\}\subseteq\CM_{\vecx_{\shortminus vu}}(v=x_v).$$
    Note that if we have this inclusion relation, then since $b$ is the min-rank vertex in $\CM_{\vecx_{\shortminus vu}}(v=x_v)$ (as $v$ is matched to $b$ in $\M(\vecx_{\shortminus uv}(v=x_v))$), its rank bounds the min-rank vertex in $\CM_{\vecx_{\shortminus v}}(y)-\{u\}$, which is the match of $v$ in $\M(\vecx_{\shortminus v}(y))$ if $v$ is not matched to $u$. From this we can prove the lemma.

    Now we prove the inclusion property. The first inclusion simply follows from the definition of the candidate match set. Because $y\geq x_v$, the inclusion $\CM_{\vecx_{\shortminus v}}(y)\subseteq\CM_{\vecx_{\shortminus v}}(x_v)$ follows immediately, as the candidate matches of $v$ disappear as the rank of $v$ becomes larger. Deleting $\{u\}$ from both sides does not affect the inclusion relation. The main part is to prove the second inclusion. Fix $\vecx_{\shortminus v}$, and let $w\neq u$ be a neighbor of $v$ that is unmatched or matched to a vertex worse than $v$, i.e. $w\in \CM_{\vecx_{\shortminus v}}(x_v)-\{u\}$. We show that $w$ is still unmatched or matched to a vertex with rank $>x_v$ in $\M(\vecx_{\shortminus uv})$, i.e., when $u$ is removed. Assume that $w$ changes its matching status when $u$ is removed. Then $w$ is in the alternating path $\AP(\vecx_{\shortminus v},\vecx_{\shortminus vu})$. If $w$ is an odd-indexed vertex, then it only gets a worse match in $\M(\vecx_{\shortminus uv})$ by the alternating path lemma \cref{Lem:alternating_path}, property 3. If $w$ is an even-indexed vertex, it could potentially get a better vertex, but again by the monotonicity property, its new match will have rank $\geq x_{u_1}$, where $u_1$ is the first odd-indexed vertex. But notice $u_1$ is the match of $u$ in $\M(\vecx_{\shortminus v})$; since $u\in \CM_{\vecx_{\shortminus v}}(x_v)$, we have $x_{u_1}>x_v$. This implies that the better match of $w$ has rank $>x_v$, so $w$ remains in the candidate match set $\CM_{\vecx_{\shortminus vu}}(v=x_v)$.
\end{proof}
The next lemma states that when we fix a pair of matched vertices $(u,v)$ in $\M(\vecx)$, if we demote the rank of $v$ to a point where $v$ no longer matches $u$, then $u$ has a backup $b$ with respect to $\M(\vecx)$ and the new match of $u$ is exactly the backup $b$.
\begin{lemma}
\phantomsection
\label{lemma:demote_v_cause_u_to_match_b_if_u_match_v_before}
    Suppose $u$ is matched to $v$ in $\M(\vecx)$. For any $y\in [x_v,1)$, if $v$ is not matched to $u$ in $\M(\vecx_{\shortminus v}(y))$, then $u$ has a backup $b$ with respect to $\M(\vecx)$ and $(u,b)\in \M(\vecx_{\shortminus v}(y))$.
\end{lemma}
\begin{proof}
   By \cref{lemma:same_match_before_backup}, if $u$ does not have a backup with respect to $\M(\vecx)$, then $u$ continues to match $v$ for any $y\in[x_v,1)$. This proves the existence of $b$. By the definition of a backup, $u$ will match $b$ in $\M(\vecx_{\shortminus v})$. $y$ is a rank $\geq x_v$ so that $v$ is not matched to $u$. If $v$ is not matched in $\M(\vecx_{\shortminus v}(y))$, then $(u,b)\in \M(\vecx_{\shortminus v})=\M(\vecx_{\shortminus v}(y))$ proves the claim. Assume $v$ is still matched in $\M(\vecx_{\shortminus v}(y))$. Now by \cref{lemma:worse_vertex_worse_match}, the new match of $v$ in $\M(\vecx_{\shortminus v}(y))$ has rank $\geq x_u$ and, since it is not $u$, the new match of $v$ is strictly worse than $u$ (W.L.O.G. we assume no two vertices have the same rank). This implies that $u$ is already matched at time $t_{uv}$. By the alternating path lemma \cref{Lem:alternating_path}, property $3$, any vertex that is affected by introducing $v$ to $\M(\vecx_{\shortminus v})$ at rank $y$ has to be matched at a time later than $v$. This implies that $v$ does not affect the matching decision of $u$ made in $\M(\vecx_{\shortminus v})$. So $u$ is matched to $b$ in $\M(\vecx_{\shortminus v}(y))$.
\end{proof}

The next statement concerns the following probability expression which will later be formally defined.
$$Q_{\textsc{both}}{(i_{u},i_{v},\bot)(i_{u^*},i_{v^*})}.$$
This expression accounts for the probability of rank vectors $\vecx$ where $u$ has profile $(i_{u},i_v,\bot)$ with respect to $\M(\vecx_{\shortminus u^*})$, and further $u,u^*$ are both matched in $\M(\vecx)$ with $v^*$, the match of $u^*$, having rank $i_{v^*}$. 

The next constraint we aim to introduce expresses that for a certain choice of the rank of $v$, demoting it by $\frac{1}{n}$ (equivalently from $i_v$ to $i_{v}+1$) not only keeps the old probability mass, but also increases it correspondingly to other events becoming impossible. As an illustrative example, suppose $u$ is matched to $v$ and has $u^*$ unmatched in $\vecx$, but also at the same time $v$ just happens to be only slightly better than $u^*$, where $x_v> x_{u^*}-\frac{1}{n}$. In such a case, when we demote the rank of $v$ by $\frac{1}{n}$, $u$ no longer prefers $v$ over $u^*$ and chooses to match $u^*$ instead. So the probability of both $u$ and $u^*$ becoming matched increases from $i_{v}$ to $i_{v}+1$. We introduce constraints of the form
$$Q_{\textsc{both}}{(i_{u},i_{v},\bot)(i_{u^*},i_{v^*})}+\text{extra probabilities}\leq Q_{\textsc{both}}{(i_{u},i_{v}+1,\bot)(i_{u^*},i_{v^*})}.$$
We first define $Q_{\textsc{both}}{(i_{u},i_{v},\bot)(i_{u^*},i_{v^*})}$ and the extra contributing probabilities formally.
\begin{definition}
\phantomsection
\label{def:both_match_property_monotonicity_v}
    For $i_u,i_v,i_{u^*},i_{v^*}\in[n]^4$, set
    \begin{align*}
        Q_{\textsc{both}}{(i_{u},i_{v},\bot)(i_{u^*},i_{v^*})}:=& \problivious{(i_u,i_v,\bot)(i_{u^*},i_{v^*})}-\mathbf{1}_{\{i_{v^*}=i_v\}}\prshort{(i_u,i_v,\bot)(i_{u^*})}\\
        &-\sum_{i_{u_2}=i_{u^*}}^{i_u}\prequal{(i_u,i_v,\bot)(i_{u^*},i_{v^*})(i_{u_2})} \tag{C20}\\
        &-\sum_{i_{u_2}=i_{u^*}}^{i_u-1}\prlarger{(i_u,i_v,\bot)(i_{u^*},i_{v^*})(i_{u_2})}
    \end{align*}
    This quantity represents the probability of $\vecx$ satisfying the following event $\mathcal{E}_{i_v}$
    \begin{itemize}
        \item $u$ has profile $(i_u,i_v,\bot)$ with respect to $\M(\vecx_{\shortminus u^*})$.
        \item Both $u$ and $u^*$ are matched in $\M(\vecx)$.
        \item $v^*$, the match of $u^*$ in $\M(\vecx)$, has rank $i_{v^*}$. $u^*$ has rank $i_{u^*}$.
    \end{itemize}
\end{definition}
\begin{proof}
    Note that $\problivious{(i_u,i_v,\bot)(i_{u^*},i_{v^*})}$ represents the probability of $\vecx$ satisfying the first and third conditions, but is oblivious to the final matching status of $u$ in $\M(\vecx)$. So we need to exclude the cases where $u$ is unmatched. The only candidates are $\vecx$ represented by $\Pr_{\tau}$ where $\tau\in\{\textsc{short},\textsc{equal},\textsc{larger}\}$ as $u^*$ needs to unmatch $u$ when introduced. For $\Pr_{\textsc{equal}}$ and $\Pr_{\textsc{larger}}$, we simply sum over the possible indices of $i_{u_2}$ (as defined in \cref{def:detailed_profile_u_v_bot}), and get the full amount we need to exclude. For $\Pr_{\textsc{short}}$, we did not explicitly write out $i_{v^*}$. By definition, $u^*$ here causes an alternating path of length $2$; in other words, it takes $v$ from $u$, so $v=v^*$ in these rank vectors, and hence we enforce $\mathbf{1}_{\{i_{v^*}=i_{v}\}}$.
\end{proof}
    We define the following transition probability variables $\delta^v$.
\begin{definition} [ $v$ transition probabilities $\delta^v$]
    For $\tau\in \{\textsc{equal},\textsc{larger}\}$, and every set of indices $i_u,i_v,i_{u^*},i_{v^*},i_{u_2}\in[n]^5$ such that the probability variables $\Pr_{\tau}$ from \cref{def:detailed_profile_u_v_bot} are well defined for both $i_v$ and $i_{v}+1$, we define $\delta^v_{\tau}[(i_u,i_v,\bot)(i_{u^*},i_{v^*})(i_{u_2})]$ as a probability variable and enforce the following constraint (C21).
    \begin{align*}
        \delta^v_{\tau}[(i_u,i_v,\bot)(i_{u^*},i_{v^*})(i_{u_2})]\geq \Pr_{\tau}[(i_u,i_v,\bot)(i_{u^*},i_{v^*})(i_{u_2})]-\Pr_{\tau}[(i_u,i_v+1,\bot)(i_{u^*},i_{v^*})(i_{u_2})] 
    \end{align*}
     For $i_u,i_v,i_{u^*},i_{b^*}\in[n]^4$ such that $i_{u^*}\leq i_u$ and $i_v<i_{b^*}\leq i_u$, we define $\delta^v_{\textsc{short}}[(i_u,i_v,\bot)(i_{u^*},i_{v},i_{b^*})]$ as a probability variable and enforce the following constraint (C21).
     \begin{align*}
        \delta^v_{\textsc{short}}[(i_u,i_v,\bot)(i_{u^*},i_{v},i_{b^*})]\geq \prshort{(i_u,i_v,\bot)(i_{u^*},i_{v},i_{b^*})}-\prshort{(i_u,i_v+1,\bot)(i_{u^*},i_{v}+1,i_{b^*})}
    \end{align*}
    For $i_u,i_v,i_{u^*},i_{v^*}\in[n]^4$ such that $i_{v}+1=i_{u^*}$ and $i_{v^*}>i_u$, we define $\delta^v_{\textsc{oblivious}}[(i_u,i_v,\bot)(i_{u^*},i_{v^*})]$ as a probability variable and enforce the following constraint (C21).
        \begin{align*}
        \delta^v_{\textsc{oblivious}}[(i_u,i_v,\bot)(i_{u^*},i_{v^*})]\geq\problivious{(i_u,i_v,\bot)(i_{u^*},i_{v^*})}-\problivious{(i_u,i_v+1,\bot)(i_{u^*},i_{v^*})}
    \end{align*}
    For $i_u,i_v,i_{u^*}\in[n]^3$ such that $i_{v}+1=i_{u^*}$, we define $\delta^v_{\bot}[(i_u,i_v,\bot)(i_{u^*},\bot)]$ as a probability variable and enforce the following constraint (C21).
        \begin{align*}
        \delta^v_{\bot}[(i_u,i_v,\bot)(i_{u^*},\bot)]\geq\pr{(i_u,i_v,\bot)(i_{u^*},\bot)}-\pr{(i_u,i_v+1,\bot)(i_{u^*},\bot)}
    \end{align*}
    For each transition probability $\delta^v[\text{profile}]$, we interpret this value as the probability that a random rank vector $\vecx$ satisfies the matching behavior described by the profile but fails to continue satisfying the matching behavior described by the same profile with $i_{v}$ replaced by $i_{v}+1$, when $x_{v}$ gets permuted to $x_{v}+\frac{1}{n}$.
\end{definition}
With this interpretation, one could also infer that any $\vecx$ accounted for by $\delta^v$ probabilities necessarily induces a change in the final matching output by the demotion of $v$. To provide an intuition, take $\delta^v_{\bot}[(i_u,i_v,\bot)(i_{u^*},\bot)]$ as an example. $\pr{(i_u,i_v,\bot)(i_{u^*},\bot)}$ represents the probability that a random rank vector $\vecx$ has detailed profile $(i_u,i_v,\bot)(i_{u^*},\bot)$. When we demote the rank of $v$ by $\frac{1}{n}$, if the same matching persists, we would expect a matching profile of $(i_u,i_v+1,\bot)(i_{u^*},\bot)$, which is reflected by $\pr{(i_u,i_v+1,\bot)(i_{u^*},\bot)}$. So any $\vecx$ where the whole matching $\M(\vecx)$ survives the demotion is not accounted for by the $\delta^v$ variable.
 
Now we are able to introduce the key monotonicity constraint.
\begin{constraint}
    For each $i_u,i_v,i_{u^*},i_{v^*}$ such that $i_v<n\; \wedge\; (i_{v^*}\leq i_u\vee i_{u^*}>i_{v}+1)$, we enforce
    \begin{align*}
        Q_{\textsc{both}}{(i_{u},i_{v}+1,\bot)(i_{u^*},i_{v^*})}\geq Q_{\textsc{both}}{(i_{u},i_{v},\bot)(i_{u^*},i_{v^*})}+\textsc{EXTRA}, \tag{C22}
    \end{align*}
    where
    \begin{align*}
        \textsc{EXTRA}=&\sum_{i_{u_2}=i_{u^*}}^{i_u}\delta^v_{\textsc{equal}}[(i_u,i_v,\bot)(i_{u^*},i_{v^*})(i_{u_2})]+\sum_{i_{u_2}=i_{u^*}}^{i_u-1}\delta^v_{\textsc{larger}}[(i_u,i_v,\bot)(i_{u^*},i_{v^*})(i_{u_2})]\\
        &+\mathbf{1}_{\{i_{v^*}>i_v\}}\delta^v_{\textsc{short}}[(i_u,i_v,\bot)(i_{u^*},i_{v},i_{v^*})]+\mathbf{1}_{\{i_{v^*}=i_v\}}\prshort{(i_u,i_v,\bot)(i_{u^*},i_v,i_{v^*})}\\
        &+\mathbf{1}_{\{i_{v^*}=i_u\}}\bigg[ \mathbf{1}_{\{i_{u^*}=i_{v}+1\}}\bigg(\delta^v_{\bot}[(i_u,i_v,\bot)(i_{u^*},\bot)]+\sum_{j=i_{u}+1}^{n}\delta^v_{\textsc{oblivious}}[(i_u,i_v,\bot)(i_{u^*},j)]\bigg)\\
        &\qquad\qquad\quad+\mathbf{1}_{\{i_{u^*}=i_v\}}\bigg(\pr{(i_u,i_v,\bot)(i_{u^*},\bot)}+\sum_{j=i_{u}+1}^{n}\problivious{(i_u,i_v,\bot)(i_{u^*},j)}\bigg)\bigg]
    \end{align*}
\end{constraint}
\begin{proof}
    Fix $i_u,i_v,i_{u^*},i_{v^*}$ as required. We first show that if $\vecx$ satisfies $\mathcal{E}_{i_v}$ as defined in \cref{def:both_match_property_monotonicity_v} and has $i_{v^*}\leq i_u$ or $ i_{u^*}>i_{v}+1$, then demoting $x_v$ by $\frac{1}{n}$ to form a permuted rank vector $\vecx^+$ has $\vecx^+$ satisfying $\mathcal{E}_{i_{v}+1}$. This proves that 
    $$Q_{\textsc{both}}{(i_{u},i_{v}+1,\bot)(i_{u^*},i_{v^*})}\geq Q_{\textsc{both}}{(i_{u},i_{v},\bot)(i_{u^*},i_{v^*})}.$$
    Fix such a $\vecx$. Demoting $x_v$ to $x_{v}^+=x_v+\frac{1}{n}$ does not unmatch $u$. This is because by $\cref{lemma:worse_vertex_worse_match}$, the match of $v$ in $\M(\vecx^+)$ is at most as good as $u$. If $v$ no longer matches $u$ in $\M(\vecx^+)$, then $v$ gets matched at a time later than the time $u,v$ get queried. This implies that $u$ is matched at that time; otherwise $u$ would be matched to $v$, since $v$ is guaranteed to be available at the time. Now we need to show that $u^*$ is still matched to a vertex at rank $i_{v^*}$. We apply \cref{Lem:matching_description_by_min_rank_candidate}. Notice that $u$ has profile $(i_u,i_v,\bot)$ with respect to $\vecx_{\shortminus u^*}$; by \cref{lemma:same_match_before_backup}, $u$ still matches $v$ in $\M(\vecx^+_{\shortminus u^*})$. Every other matching vertex remains the same, except for the pair $(u,v)$. The following are the possible changes between $\CM_{\vecx_{\shortminus u^*}}(x_{u^*})$ and $\CM_{\vecx^+_{\shortminus u^*}}(x_{u^*})$
    \begin{itemize}
        \item If $v\in \CM_{\vecx_{\shortminus u^*}}(x_{u^*})$, then it might become a worse candidate match for $u^*$ by demoting its rank.
        \item If $x_v<x_{u^*}$ and $x_{v}^+>x_{u^*}$, then $u$ gets newly added to $\CM_{\vecx^+_{\shortminus u^*}}(x_{u^*}) $.
    \end{itemize}
    Notice that we are guaranteed $v^*\neq v$, because $u^*$ matching $v^*=v$ implies an alternating path of length $2$ that unmatches $u$ in $\M(\vecx)$, whereas we assumed both $u$ and $u^*$ are matched. Hence the first case will not have any impact on the best candidate match of $u^*$. Our only worry is the second case, where $u$ might be a better candidate match than $v^*$. Now consider the index restriction $i_{v^*}\leq i_u$ or $ i_{u^*}>i_{v}+1$. If $i_{v^*}< i_u$, then $u^*$ still chooses to match $v^*$ as $v^*$ remains the best candidate match of $u^*$. If $i_{v^*}=i_u$ then we are not worried as the match of $u^*$ still has rank $i_{v^*}$ even if $(u,u^*)$ becomes matched. On the other hand, if $i_{u^*}>i_{v}+1$, then $u$ cannot enter $\CM_{\vecx^+_{\shortminus u^*}}(x_{u^*})$, as by definition, its neighbor has rank $i_{v}^+=i_v+1<i_{u^*}$. In such a case $u^*$ still matches $v^*$.

    Next, we show that any $\vecx$ represented by the \textsc{EXTRA} term has $\vecx^+$ satisfying $\mathcal{E}_{i_v+1}$. 
    
    \noindent\textbf{(}$\boldmath{\delta^v_\textsc{equal}}$ \textbf{ and } $\boldmath{\delta^v_\textsc{larger}}$\textbf{)}. Consider any $\vecx$ in
    $$\sum_{i_{u_2}=i_{u^*}}^{i_u}\delta^v_{\textsc{equal}}[(i_u,i_v,\bot)(i_{u^*},i_{v^*})(i_{u_2})]+\sum_{i_{u_2}=i_{u^*}}^{i_u-1}\delta^v_{\textsc{larger}}[(i_u,i_v,\bot)(i_{u^*},i_{v^*})(i_{u_2})].$$
   By the same line of reasoning as we argued before, because we indexed on $i_{v^*}\leq i_u\vee i_{u^*}>i_{v}+1$, demoting $v$ will not cause $u^*$ to match a vertex other than at rank $i_{v^*}$. We only need to argue that after the demotion, $u$ is matched. In the event represented by these probabilities, $u$ was unmatched in $\vecx$. By \cref{Lem:Backup_in_alt_path}, $u$ is the backup of $v$ in $\M(\vecx)$. Now we demote the rank of $v$. Any $\vecx$ accounted for by $\delta^v$ represented here will have $\M(\vecx)\neq \M(\vecx^+)$; otherwise the same profile description with $i_{v}$ replaced by $i_{v}+1$ also applies to the permuted rank vector $\vecx^+$. For a difference to happen, $v$ must match different vertices in the two matchings. We here apply \cref{lemma:backup_jump_property}: by demoting $v$, since its matching changes, its new match has rank $\geq x_u$. What this implies is that when we look at the alternating path $\AP(\vecx^+, \vecx^+_{\shortminus u^*})$, $v$ cannot be an odd-indexed vertex; otherwise its match in $\M(\vecx^+)$ will have rank strictly $<x_u$. This shows that $u$ cannot become worse off in $\M(\vecx^+)$ compared to $\M(\vecx^+_{\shortminus u^*})$. By \cref{lemma:same_match_before_backup}, the match of $u$ in $\M(\vecx^+_{\shortminus u^*})$ is $v$. Now this implies that $u$ in $\M(\vecx^+)$ is matched.

   \noindent\textbf{(}$\boldmath{\delta^v_\textsc{short}}$\textbf{ and }$\boldmath{\Pr_{\textsc{short}}}$ \textbf{)}. Consider any $\vecx$ in 
   $$\mathbf{1}_{\{i_{v^*}>i_v\}}\delta^v_{\textsc{short}}[(i_u,i_v,\bot)(i_{u^*},i_{v},i_{v^*})]+\mathbf{1}_{\{i_{v^*}=i_v\}}\prshort{(i_u,i_v,\bot)(i_{u^*},i_v,i_{v^*})}.$$
   Note that $u^*$ creates an alternating path $\AP(\vecx,\vecx_{\shortminus u^*})=(u^*,v,u)$ before the demotion. We prove that in both of these two cases, demoting $v$ causes $u^*$ to match in $\M(\vecx^+)$ to $b^*$, which is its backup with respect to $\M(\vecx)$, and rematches $u$. Since we set $i_{v^*}=i_{b^*}$, these rank vectors $\vecx^+$ now satisfy $\mathcal{E}_{i_v+1}$. For any $\vecx$ described by $\delta^v_{\textsc{short}}$, demoting $v$ changes the match, which implies that $v$ no longer matches $u^*$ in $\M(\vecx^+)$. By \cref{lemma:demote_v_cause_u_to_match_b_if_u_match_v_before}, $u^*$ is matched to its backup in $\M(\vecx)$. Further, after demoting $v$ its match is no longer $u^*$ and by \cref{lemma:backup_jump_property}, the new match is at most as good as $u$ ($u$ is the backup of $v$ in $\M(\vecx)$). If $v$ is not matched to $u$ after the demotion, then its match is strictly worse than $u$ and hence at the time $(u,v)$ gets queried, $u$ is already matched. In either case $u$ will be matched in $\M(\vecx^+)$. Now suppose $\vecx$ is represented by $\Pr_{\textsc{short}}$. We know that $u^*$ is matched to the backup $b^*$ at rank $i_{b^*}=i_{v^*}$ in $\M(\vecx_{\shortminus v})$. Now consider reinserting $v$ into $\vecx_{\shortminus v}$ at rank $x_v^+$, which has index rank $i_v+1>i_{v^*}$ by the conditioning $\mathbf{1}_{\{i_{v^*}=i_v\}}$. This implies $x_v^+>x_{b^*}$. Hence $u^*\notin\CM_{\vecx_{\shortminus v}}(x_v^+)$. So $v$ cannot match $u^*$ in $\M(\vecx^+)$. We can now follow the exact same proof as we did for $\delta_{\textsc{short}}^v$ to show $u^*$ is matched to $b^*$ and $u$ is matched in $\M(\vecx^+)$.

 For all the remaining terms, we will show that demoting $v$ causes $u^*$ to match $u$. This is why we put the indicator function $\mathbf{1}_{\{i_u=i_{v^*}\}}$. 

    \noindent\textbf{(}$\boldmath{\delta^v_\bot}$\textbf{ and }$\boldmath{\pr{(i_u,i_v,\bot)(i_{u^*},\bot)}}$ \textbf{)}.  We look at the candidate match set of $u^*$ when we demote $v$. Fix $\vecx$ represented by these two probabilities. Because $u^*$ is unmatched in $\M(\vecx)$, by \cref{Lem:matching_description_by_min_rank_candidate}, $\CM_{\vecx_{\shortminus u^*}(x_{u^*})}=\emptyset$. When we demote $v$ to rank $x_v^+$, the matching $\M(\vecx^+_{\shortminus u^*})$ is not changed because $u$ does not have a backup with respect to $\M(\vecx_{\shortminus u^*})$. So the only possible change for the candidate match set of $u^*$ happens when $x_v<x_{u^*}<x_{v}^+$. When this happens, $u$ becomes the (unique) candidate match of $u^*$ and hence $u,u^*$ get matched to each other in $\M(\vecx^+)$. The summed probabilities exactly reflect the probability of this event happening. Note that if this event does not happen, then the candidate match set of $u^*$ remains empty and hence $u^*$ remains unmatched. So the final matching $\M(\vecx)$ cannot change. So any $\vecx$ that does not admit this change is not reflected in $\delta^v_{\bot}$. On the other hand, if $u^*$ is unmatched while $i_{u^*}=i_v$, then it must be the case that $x_v<x_{u^*}<x_v+\frac{1}{n}$. So the change will happen for any $\vecx$ represented by $\pr{(i_u,i_v,\bot)(i_{u^*},\bot)}$ with $i_v=i_{u^*}$.

    \noindent\textbf{(}$\boldmath{\delta^v_\textsc{oblivious}}$\textbf{ and }$\boldmath{\Pr_{\textsc{oblivious}}}$ \textbf{)}. The remaining two cases are almost the same as the previous two terms. Note that the fact that $u^*$ gets matched in $\M(\vecx)$ to a vertex with rank $j>i_u$ implies that by the time $(u,u^*)$ gets queried, $u$ is already matched. Since $u$ is matched to $v$ in $\M(\vecx_{\shortminus u^*})$ and inserting $u^*$ does not affect the matching decision of $u$, $(u,v)\in \M(\vecx)$. By the same line of reasoning as the previous two terms, the only possible change in the candidate match set of $u^*$ is when $x_{v}<x_{u^*}<x_v^+$, where $u$ joins the candidate match set of $u^*$ by demoting $v$. Now since the best candidate match of $u^*$ before the demotion has rank $j$, which is worse than $u$, $u^*$ will be matched to $u$ if the change happens. Now we can use the same line of reasoning as the earlier two terms to argue that any $\vecx$ represented by these summed probabilities necessarily has $x_v<x_{u^*}<x_v^+$, which then causes $u$ to match $u^*$ after the demotion.

    \noindent\textbf{Disjointness of the probabilities.} For fixed $u$, the demotion map $\vecx\to \vecx^+$ is injective: $v$ remains the match of $u$ in $R(\vecx^{+}_{-u^*})$, so $\vecx$ can be uniquely recovered by subtracting $\frac{1}{n}$ from the rank of $v$ in $\vecx^+$. Since the events before the demotion, represented by $Q_{\mathrm{both}}$ and the EXTRA terms, are disjoint events, the represented sets of rank vectors $\vecx$ and hence $\vecx^+$ are also disjoint and their probabilities can be added.
\end{proof}

\subsection{Demoting $u$}
Similarly to the above demoting $v$-constraint, we also have a demoting $u$-constraint of the following form
$$\pr{(i_u+1,\bot,\bot)(i_{u^*},i_{v^*})(i_u+1,\bot)}\geq \pr{(i_u,\bot,\bot)(i_{u^*},i_{v^*})(i_u,\bot)} +\textsc{EXTRA}.$$
Again, we first define the $\delta^u$ terms.
\begin{definition} [ $u$ transition probabilities $\delta^u$]
    For $\tau\in \{\textsc{equal},\textsc{larger}\}$, and every set of indices $i_u,i_v,i_{u^*},i_{v^*},i_{u_2}\in[n]^5$ such that the probability variables $\Pr_{\tau}$ from \cref{def:detailed_profile_u_v_bot} are well defined for both $i_u$ and $i_{u}+1$, we define $\delta^u_{\tau}[(i_u,i_v,\bot)(i_{u^*},i_{v^*})(i_{u_2})]$ as a probability variable and enforce the following constraint (C23).
    \begin{align*}
        \delta^u_{\tau}[(i_u,i_v,\bot)(i_{u^*},i_{v^*})(i_{u_2})]\geq \Pr_{\tau}[(i_u,i_v,\bot)(i_{u^*},i_{v^*})(i_{u_2})]-\Pr_{\tau}[(i_u+1,i_v,\bot)(i_{u^*},i_{v^*})(i_{u_2})]
    \end{align*}
     For $i_u,i_v,i_{u^*}\in[n]^3$ such that the following $\Pr_{\textsc{short}}$ variables are well defined for both $i_u$ and $i_{u}+1$ , we define $\delta^u_{\textsc{short}}[(i_u,i_v,\bot)(i_{u^*})]$ as a probability variable and enforce the following constraint (C23).
     \begin{align*}
        \delta^u_{\textsc{short}}[(i_u,i_v,\bot)(i_{u^*})]\geq \prshort{(i_u,i_v,\bot)(i_{u^*})}-\prshort{(i_u+1,i_v,\bot)(i_{u^*})}
    \end{align*}
    For each transition probability $\delta^u[\text{profile}]$, we interpret this value as the probability that a random rank vector $\vecx$ satisfies the matching behavior described by the profile but fails to continue satisfying the matching behavior described by the same profile with $i_{u}$ replaced by $i_{u}+1$, when $x_{u}$ gets permuted to $x_{u}+\frac{1}{n}$.
\end{definition}
Now we enforce the following set of constraints:
\begin{constraint}
\phantomsection
\label{constraint:demoting_u_complicated}
    For $i_u,i_{u^*},i_{v^*}\in [n]^3$ such that $i_{v^*},i_{u^*}\leq i_u<n$, we set
    \begin{align*}
        \pr{(i_u+1,\bot,\bot)(i_{u^*},i_{v^*})(i_u+1,\bot)}\geq& \pr{(i_u,\bot,\bot)(i_{u^*},i_{v^*})(i_u,\bot)}+\delta^u_{\textsc{short}}[(i_u,i_{v^*},\bot)(i_{u^*})]\\
        &+\sum_{i_v=i_{v^*}}^n\sum_{i_{u_2}=i_{u^*}}^{i_u}\delta^u_{\textsc{equal}}[(i_u,i_v,\bot)(i_{u^*},i_{v^*})(i_{u_2})]\tag{C24}\\
        &+\sum_{i_v=i_{v^*}}^n\sum_{i_{u_2}=i_{u^*}}^{i_u-1}\delta^u_{\textsc{larger}}[(i_u,i_v,\bot)(i_{u^*},i_{v^*})(i_{u_2})]
    \end{align*}
\end{constraint}
\begin{proof}
    Fix $i_u,i_{u^*},i_{v^*}$ as required. Let $\mathcal{E}_{i_u}$ be the following event. 
    \begin{itemize}
        \item $u$ is unmatched in both $\M(\vecx)$ and $\M(\vecx_{\shortminus u^*})$ and has rank $i_u$.
        \item $u^*$ is matched to a vertex $v^*$ in $\M(\vecx)$ with ranks $i_{u^*},i_{v^*}$ respectively.
    \end{itemize}
    It is easy to see that $\pr{\mathcal{E}_{i_u}}=\pr{(i_u,\bot,\bot)(i_{u^*},i_{v^*})(i_u,\bot)}$. Let $\vecx^+$ be the rank vector with $x_{u}$ permuted to $x_{u}+\frac{1}{n}$ and all other ranks fixed. By \cref{lemma:worse_vertex_worse_match}, it is easy to argue that if $\vecx$ satisfies $\mathcal{E}_{i_u}$ then $\vecx^+$ satisfies $\mathcal{E}_{i_u+1}$. We will show that for the remaining $\vecx$ that are represented by the extra terms, $\vecx^+$ also satisfies $\mathcal{E}_{i_{u}+1}$.

    For $\vecx$ represented by any of the extra terms $\delta^u$, $u^*$ causes an alternating path that unmatches $u$ in $\M(\vecx)$. So by \cref{lemma:worse_vertex_worse_match} again, $u$ remains unmatched in $\M(\vecx^+)$ after its rank is permuted. This implies $\M(\vecx)=\M(\vecx^+)$ and hence $u^*$ has the same match before and after the demotion of $u$. But for any rank $\vecx$, the demoted rank vector $\vecx^+$ no longer satisfies the corresponding detailed profile descriptions. We show that in the new rank vector $\vecx_{\shortminus u^*}^+$ where $u^*$ is removed, $u$ no longer matches $v$. Assume towards a contradiction that $u$ still matches $v$ in $\M(\vecx^+_{\shortminus u^*})$. Then this implies $\M(\vecx^+_{\shortminus u^*})=\M(\vecx_{\shortminus u^*})$. Provided that $\M(\vecx^+)=\M(\vecx)$, the alternating paths $\AP(\vecx,\vecx_{\shortminus u^*})$ and $\AP(\vecx^+,\vecx^+_{\shortminus u^*})$ also agree. This contradicts the fact that the new rank vector fails to identify the same alternating path description with $i_{u}+1$. So $u$ cannot be matched to $v$ after the demotion. 
    
    Now by \cref{lemma:backup_jump_property}, the fact that $u$ no longer matches $v$ after the demotion implies that $u$ becomes unmatched in $\M(\vecx^+_{\shortminus u^*})$. In such a case, the demoted rank vector satisfies $\mathcal{E}_{i_u+1}$ as we already proved that $(u^*,v^*)\in \M(\vecx^+)$ and $u$ remains unmatched in $\M(\vecx^+)$.
\end{proof}
We also complement a weaker monotonicity constraint for the omitted index in \cref{constraint:demoting_u_complicated}.
\begin{constraint}
    For $i_u,i_{u^*},i_{v^*}\in[n]^3$ such that $i_{v^*}\leq i_u<i_{u^*}$, we impose
    \begin{align*}
        \pr{(i_u+1,\bot,\bot)(i_{u^*},i_{v^*})(i_u+1,\bot)}\geq& \pr{(i_u,\bot,\bot)(i_{u^*},i_{v^*})(i_u,\bot)}. \tag{C25}
    \end{align*}
\end{constraint}
\begin{proof}
    Let $\mathcal{E}_{i_u}$ be the same event as defined in the proof of \cref{constraint:demoting_u_complicated}. The constraint simply follows from the monotonicity of $\pr{\mathcal{E}_{i_u}}$ with respect to demoting $u$. We did not add the same set of extra terms because the $\delta^u$ terms are undefined with this set of indices.
\end{proof}

\subsection{Demoting $u^*$}
\begin{constraint}
For any $i_u,i_v,i_{u^*},k\in [n]^4$ such that $i_{u^*}<n$ and not $(i_{u^*}<i_v\wedge k> i_u)$:
\begin{align*}
    \sum_{i_{v^*}=1}^{k}\problivious{(i_u,i_v,\bot)(i_{u^*},i_{v^*})}\geq \sum_{i_{v^*}=1}^{k}\problivious{(i_u,i_v,\bot)(i_{u^*}+1,i_{v^*})} \tag{C26}
\end{align*}
\end{constraint}
\begin{proof}
    This constraint imposes \cref{lemma:worse_vertex_worse_match} with respect to $\M(\vecx_{\shortminus u^*})$. Fix $\vecx$. If $u$ has profile $(i_u,i_v,\bot)$  with respect to $\M(\vecx_{\shortminus u^*})$, and if $u^*$ is either matched to a vertex with rank $>k$ or unmatched, then by \cref{lemma:worse_vertex_worse_match}, $u^*$ is still either matched to a vertex $i_{v^*}>k$ or unmatched when its rank gets demoted by $\frac{1}{n}$. The LHS and RHS represent the probabilities of the complement events.

    The index restriction is simply to exclude redundant constraints. When $i_{u^*}<i_v\wedge k> i_u$, we know that $u^*$ is going to be matched with $v^*$ of rank $\leq i_u<k$, so $LHS$ is simply $\frac{1}{n}\prminusus{(i_u,i_v,\bot)}$, which is a trivial upper bound for the RHS. 
\end{proof}
\subsection{Demoting $v'$}
The next constraint also implements \cref{lemma:same_match_before_backup}, but it is enforced with the final match $v'$ of $u$. Further, we are restricting to the subset of $\vecx$ where both $u$ and $u^*$ are matched but not to each other.
\begin{constraint}
    Fix $i_u,i_{v'},i_{b'},i_{u^*}\in [n]^2\times [n]_{\bot}\times [n]$ such that $i_{v'}< i_{b'}$. Define the following expressions
    \begin{align*}
        Q_{\{v^*=\bot\}}[(i_u,i_{v'},i_{b'})(i_{u^*})]:=&\mathbf{1}_{\{i_{b'}=i_{u^*}\}}\pr{(i_{u},i_{v'},\bot)(i_{u^*},\bot)}+\mathbf{1}_{\{i_{b'}\leq i_{u^*}\}}\prlo{(i_u,i_{v'},i_{b'})(i_{u^*},\bot)}\\
        &+\mathbf{1}_{\{i_{b'}=i_{u^*}\}}\sum_{i_b=i_{u^*}}^n\prhi{(i_u,i_{v'},i_{b})(i_{u^*},\bot)}\\
        Q_{\textsc{pf}}[(i_u,i_{v'},i_{b'})(i_{u^*})]:=& \mathbf{1}_{\{i_{v'}=i_{u^*}\}}\bigg[\mathbf{1}_{\{i_{b'}=\bot\}}\prpf{(i_{u},\bot,\bot)(i_{u^*})}+\mathbf{1}_{\{i_{b'}\neq \bot\}}\prpf{(i_{u},i_{b'},\bot)(i_{u^*})}\\
        &\qquad\qquad\;+\mathbf{1}_{\{i_{b'}\neq \bot\}}\sum_{i_b=i_{b'}}^n\prpf{(i_u,i_{b'},i_{b})(i_{u^*})}
        \bigg]
    \end{align*}
    We enforce the following constraint for the subset of indices where $i_{v'}+1<i_{b'}\leq n$ or $i_{v'}+1\leq n$ when $i_{b'}=\bot$.
    \begin{align*}
        &Q[(i_u,i_{v'},i_{b'})(i_{u^*})]-Q_{\{v^*=\bot\}}[(i_u,i_{v'},i_{b'})(i_{u^*})]-Q_{\textsc{pf}}[(i_u,i_{v'},i_{b'})(i_{u^*})]\\
        \leq &Q[(i_u,i_{v'}+1,i_{b'})(i_{u^*})]-Q_{\{v^*=\bot\}}[(i_u,i_{v'}+1,i_{b'})(i_{u^*})]-Q_{\textsc{pf}}[(i_u,i_{v'}+1,i_{b'})(i_{u^*})] \tag{C27}
    \end{align*}
\end{constraint}
\begin{proof}
   Fix $i_u,i_{v'},i_{b'},i_{u^*}$ as required to define the expression. Let $\mathcal{E}_{i_{v'}}$ be the intersection of events $A,B,C$ where 
   \begin{itemize}
       \item $A:u$ has profile $(i_{u},i_{v'},i_{b'})$ with respect to $\M(\vecx)$.
       \item $B:u^*$ has rank $i_{u^*}$.
       \item $C:$ Both $u$ and $u^*$ are matched, but not to each other.
   \end{itemize}
    We show that 
    $$\pr{\mathcal{E}_{i_{v'}}}=Q[(i_u,i_{v'},i_{b'})(i_{u^*})]-Q_{\{v^*=\bot\}}[(i_u,i_{v'},i_{b'})(i_{u^*})]-Q_{\textsc{pf}}[(i_u,i_{v'},i_{b'})(i_{u^*})].$$ 
   First note that $\pr{A\cap B}=Q[(i_u,i_{v'},i_{b'})(i_{u^*})]$ by definition \cref{def:final_matching_expression_Q}. We simply need to exclude the cases where either $u^*$ is unmatched or $u^*$ is matched to $u$ from $A\cap B$. 

   First, suppose $\vecx$ satisfies $A\cap B$ and $u^*$ is unmatched in $\M(\vecx)$. Since $u^*$ is unmatched, removing it does not affect the matching, so $u$ remains matched to $v'$ in $\M(\vecx_{\shortminus u^*})$. Let $b$ be the backup of $u$ in $\M(\vecx_{\shortminus u^*})$. We show that $b'$, the backup of $u$ with respect to $\M(\vecx)$, satisfies
   $$b'=\begin{cases}
       u^*,&b=\bot \text{ or }x_b>x_{u^*},\\
       b,&\text{otherwise.}
   \end{cases}$$
   Note that deleting $\{u,v'\}$ from $\vecx$ does not affect the final matching, as they are matched together. This immediately implies $u^*$ is also unmatched in $\M(\vecx_{\shortminus uv'})$ and hence $\CM_{\vecx_{\shortminus uv'}(u=x_u)}=\CM_{\vecx_{\shortminus uv'u^*}(u=x_u)}\cup \{u^*\}$. By \cref{Lem:matching_description_by_min_rank_candidate}, the match of $u$ in $\M(\vecx_{\shortminus v'})=\M(\vecx_{\shortminus uv'}(u=x_u))$ is the better one of $\{u^*,b\}$. This gives the following three cases:
   \begin{enumerate}
       \item If $b=\bot$, then $b'=u^*$, and the contribution is $\mathbf{1}_{\{i_{b'}=i_{u^*}\}}\pr{(i_{u},i_{v'},\bot)(i_{u^*},\bot)}$.
       \item If $x_b<x_{u^*}$, then $b=b'$ and the contribution is $\mathbf{1}_{\{i_{b'}\leq i_{u^*}\}}\prlo{(i_u,i_{v'},i_{b'})(i_{u^*},\bot)}$.
       \item If $x_b>x_{u^*}$, then $u^*=b'$ and the contribution is $\mathbf{1}_{\{i_{b'}=i_{u^*}\}}\sum_{i_b=i_{u^*}}^n\prhi{(i_u,i_{v'},i_{b})(i_{u^*},\bot)}$.
   \end{enumerate}

   Next, suppose $\vecx$ satisfies $A\cap B$ and $u^*$ is matched to $u$ in $\M(\vecx)$. Then we have $v'=u^*$. This induces the index restriction $\mathbf{1}_{\{i_{v'}=i_{u^*}\}}$ in $Q_{\textsc{pf}}[(i_u,i_{v'},i_{b'})(i_{u^*})]$. By \cref{Lem:Backup_in_alt_path}, we know that the backup $b'$ is $v$, the original match of $u$ in $\M(\vecx_{\shortminus u^*})$. Let $(i_u,i_v,i_b)$ be the profile of $u$ with respect to $\M(\vecx_{\shortminus u^*})$. There are three cases:
   \begin{enumerate}
       \item $v=\bot$. In this case $v=b'$ and this is contributed by $\mathbf{1}_{\{i_{b'}=\bot\}}\prpf{(i_{u},\bot,\bot)(i_{u^*})}$.
       \item $v\neq \bot$ but $b=\bot$. Then $v=b'$ and this is contributed by $\mathbf{1}_{\{i_{b'}\neq \bot\}}\prpf{(i_{u},i_{b'},\bot)(i_{u^*})}$.
       \item  $v\neq \bot$ and $b\neq\bot$. Then $v=b'$ and this is contributed by $\mathbf{1}_{\{i_{b'}\neq \bot\}}\sum_{i_b=i_{b'}}^n\prpf{(i_u,i_{b'},i_{b})(i_{u^*})}$.
   \end{enumerate}

   Now we have proved that 
    $$\pr{\mathcal{E}_{i_{v'}}}=Q[(i_u,i_{v'},i_{b'})(i_{u^*})]-Q_{\{v^*=\bot\}}[(i_u,i_{v'},i_{b'})(i_{u^*})]-Q_{\textsc{pf}}[(i_u,i_{v'},i_{b'})(i_{u^*})].$$ 
   Suppose further that $i_{v'}+1<i_{b'}$, or $i_{v'}+1\leq n$ when $i_{b'}=\bot$. Then for any $\vecx\in \mathcal{E}_{i_{v'}}$, demoting $x_{v'}$ by $\frac{1}{n}$ does not make $v'$ worse than $b'$, and the new rank vector remains a valid rank vector. By \cref{lemma:same_match_before_backup}, the output matching remains the same after the demotion, only with $v'$ now having rank $i_{v'}+1$. So the new rank vector satisfies $\mathcal{E}_{i_{v'}+1}$. This gives the whole constraint, which states that 
   $$\pr{\mathcal{E}_{i_{v'}}}\leq \pr{\mathcal{E}_{i_{v'}+1}}.$$
\end{proof}

\subsection{Same Interval Monotonicity Constraints}
Due to physical restrictions, we cannot run with arbitrarily large $n$ to get a more accurate approximation. With small $n$, we could potentially lose accuracy if we assume an adversarial distribution within an interval. To this extent, we introduce same interval monotonicity constraints to partially enforce the uniform random choice of ranks within each interval $[\frac{i-1}{n},\frac{i}{n})$.
\begin{constraint}
\phantomsection
\label{constraint:same_cell_constraint_u_v_bot}
    For $i_u,i_{u^*},i_v\in[n]^3 $ such that $i_v=i_{u^*}$, we enforce the following constraints.
    \begin{align*}
        \sum_{i_{v^*}=1}^{i_u}\problivious{(i_u,i_v,\bot)(i_{u^*},i_{v^*})}\geq \frac{1}{2n}\prminusus{(i_u,i_v,\bot)} \tag{C28}
    \end{align*}
\end{constraint}
\begin{proof}
    Recall from \cref{Lem:basic_matching_property_inserting} property $1$ that if $x_{u^*}<x_v$, then $u^*$ is guaranteed to be matched to a vertex with rank $x_{v^*}\leq x_u$. Let $q(t)$ be a conditional pdf of $x_v=\frac{i_v-1}{n}+t$ conditioning on the event that $u$ has profile $(i_u,i_v,\bot)$ with respect to $\vecx_{\shortminus u^*}$. For each fixed $t$, $u^*$ has $t$ probability of having rank $i_{u^*}=i_v$ while satisfying $x_{u^*}<x_v.$ So the  conditional probability of $u^*$ having rank $i_v$ and being guaranteed a match with rank $\leq i_u$ is at least
    $$\int_0^\frac{1}{n} tq(t)dt.$$
By \cref{lemma:same_match_before_backup}, $q(t)$ is nondecreasing on $[0,1/n)$. Among all nondecreasing probability densities on this interval, the integral $\int_0^{1/n} t q(t)\,dt$ is minimized by the uniform density $q(t)=n$. Hence the above conditional probability is at least
\[
\int_0^{\frac{1}{n}} t q(t)\,dt
\geq \int_0^{\frac{1}{n}} tn\,dt
= \frac{1}{2n}.
\]
    This proves that with probability at least $\frac{1}{2n}\prminusus{(i_u,i_v,\bot)}$, $u^*$ will be matched to $v^*$ with $i_{v^*}\leq i_u$ when $u$ has a match $v$ with rank $i_v=i_{u^*}$, for each fixed choice of $i_v$.
\end{proof}
We can apply a similar argument for $u$ with a coarse $\M(\vecx_{\shortminus u^*})$ profile $(i_u,i_v,i_b)$. But we have not defined the \textsc{oblivious} probability variables for these profiles. Instead, we reduce to a larger probability event.
\begin{constraint}
    For $i_u,i_{u^*}\in[n]^2 $, we enforce the following constraints.
    \begin{align*}
        \sum_{i_{v^*}=1}^{i_u}\pr{(i_{u^*},i_{v^*})(i_u)}\geq &\frac{1}{n}\prminusus{(i_u,\bot,\bot)}+\sum_{i_v=1}^n\sum_{i_{v^*}=1}^{i_u}\problivious{(i_u,i_v,\bot)(i_{u^*},i_{v^*})}\tag{C29}\\
        &+\sum_{i_v=i_{u^*}+1}^n\sum_{i_b=i_v}^n\frac{1}{n}\prminusus{(i_u,i_v,i_b)}
        +\sum_{i_b=i_{u^*}+1}^n\frac{1}{2n}\prminusus{(i_u,i_{u^*},i_b)}
    \end{align*}
\end{constraint}
\begin{proof}
    The RHS gives a probability lower bound for the event that a uniformly random vertex $u^*$ at rank $i_{u^*}$ is matched to a vertex with rank $\leq i_u$ with its perfect match vertex at rank $i_u$.

    The first term is when $u$ is unmatched when $u^*$ is removed. By \cref{Lem:basic_matching_property_inserting} property 1, $u^*$ is always guaranteed a match as good as $u$. The third term, similarly, has the property that $v$ has rank $i_v>i_{u^*}$, which implies $x_{u^*}<x_v$, and hence we can also invoke the same matching property. The second term, by its definition, already satisfies the event description. The only term that involves same interval analysis is the fourth term. By the same line of reasoning as \cref{constraint:same_cell_constraint_u_v_bot}, let $q(t)$ be the conditional pdf of $x_v=\frac{i_v-1}{n}+t$, conditioning on $u$ having a $\M(\vecx_{\shortminus u^*})$ profile $(i_u,i_v,i_b)$ for $i_u,i_v,i_b$ fixed and $i_v<i_b$. Then the conditional probability that $x_{u^*}<x_v$ and $x_{u^*}\in[\frac{i_v-1}{n},\frac{i_v}{n})$ is $\int_0^{\frac{1}{n}}tq(t)\,dt$. Since $q(t)$ is nondecreasing on $[0,\frac{1}{n})$, the same argument as in the proof of \cref{constraint:same_cell_constraint_u_v_bot} gives a lower bound of $\frac{1}{2n}$. So with $\frac{1}{2n}\prminusus{(i_u,i_v,i_b)}$ probability, $u^*$ is matched to a vertex with rank $i_{v^*}\leq i_u$.
\end{proof}

\begin{constraint}
\phantomsection
\label{constraint:same_cell_worsening}
For each $i\in[n]$, let $i_{u}=i_{u^*}=i$ and impose
\[
    \sum_{i_{v^*}=1}^{i_u}
        \pr{(i_u,[n],\bot)(i_{u^*},i_{v^*})(i_u,\bot)}
    +
    \sum_{i_v=1}^{n}\sum_{i_b=i_v}^{n}
        \pr{(i_u,i_v,i_b)(i_{u^*},[n])(i_u,i_b)}
    \leq \frac{1}{2n^2}. \tag{C30}
\]
\end{constraint}

\begin{proof}
The first sum accounts for the events where $u$ has no
backup in $\M(\vecx_{\shortminus u^*})$ and becomes
unmatched after inserting $u^*$. The second sum accounts
for the events where $u$ has a backup $b$ in
$\M(\vecx_{\shortminus u^*})$ and becomes matched to $b$
after inserting $u^*$.
In both cases, $u$ becomes worse off by introducing $u^*$.

By \cref{Lem:basic_matching_property_inserting},
property 2, inserting $u^*$ cannot make $u$ worse off
when $x_{u^*}>x_u$. Thus every event counted on the
left-hand side requires $x_{u^*}<x_u$.

The ranks of $u$ and $u^*$ are independent and uniform
on $[0,1)$. They both lie in cell $i$ with probability
$1/n^2$, and conditional on this event, $x_{u^*}<x_u$ happens with probability $\frac{1}{2}$. Therefore, for each fixed index $i=i_{u^*}=i_u\in[n]$,
\[
    \Pr\left[i=i_{u^*}=i_{u}\;\wedge\; x_{u^*}<x_u
    \right]
    =\frac{1}{2n^2},
\]
which proves the constraint.
\end{proof}

The last same interval monotonicity constraint comes from the fact that if $u^*$ causes a length $2$ alternating path that unmatches $u$, then the event persists when $u^*$ is demoted but remains better than $u$.
\begin{constraint}
        For $i_u,i,j\in[n]^3$ where $i<j=i_u$ we enforce the following constraints.
    \begin{align*}
        \sum_{i_v=1}^{i_u}\prshort{(i_u,i_{v},\bot)(j)}\geq \frac{1}{8}\sum_{i_v=1}^{i_u} \prshort{(i_u,i_{v},\bot)(i)}-\frac{1}{128n^2} \tag{C31}
    \end{align*}
\end{constraint}
\begin{proof}
    Let $p_i=\sum_{i_v=1}^{i_u}\prshort{(i_u,i_{v},\bot)(i)}$ and define $p_j$ similarly. Let \textsc{SHORT} be the event: $u^*$ causes an alternating path of length $2$ unmatching $u$. $p_i,p_j$ represent the following probabilities:
    \begin{align*}
        p_i&=\pr{\textsc{short}\; \wedge \text{ rank of $u=j$}\;\wedge\text{ rank of $u^*=i$}\;},\\
        p_j&=\pr{\textsc{short}\; \wedge \text{ rank of $u=j$}\;\wedge\text{ rank of $u^*=j$}\;}.
    \end{align*}
    This is because for \textsc{short} to happen, $u$ has to be matched to some vertex $v$ and has no backup before introducing $u^*$, so it needs to have a $\M(\vecx_{\shortminus u^*})$ profile of the form $(i_u,i_v,\bot)$. Further, $u^*$ prefers $v$ over $u$; otherwise $u^*$ would choose to match $u$ instead of $v$. Hence we need the index restriction $i_v\leq i_u$\footnote{This restriction is already imposed in \cref{def:detailed_profile_u_v_bot}.}. The summed probabilities are exactly the variables that satisfy these two properties. We want to show that
    $$p_j\geq \frac{1}{8}p_i-\frac{1}{128n^2}.$$
    Fix $t\in [0,\frac{1}{n})$. We define $q(t)$ as the conditional probability
    $$q(t)=\pr{\textsc{short}\mid x_u=\frac{j-1}{n}+t\;\wedge\text{ rank of $u^*=i$}\;}.$$
    Notice that since $x_{u^*}$ is a uniform random value in $[0,1)$, it has $\frac{1}{n}$ probability of realizing $i_{u^*}=i$. Hence
    $$p_i=\frac{1}{n}\int_0^{\frac{1}{n}}q(t)dt.$$
    Conditioning on the rank of $u^*=i\;\wedge \;x_u=\frac{j-1}{n}+t$, sample a $\vecx$ uniformly at random. Then with probability $q(t)$ we have \textsc{SHORT}. For each such $\vecx$, we resample $x_{u^*}$ in $[0,1)$. With probability $t$ it falls at a rank $x_{u^*}\in[\frac{j-1}{n},x_u)$. Hence we have
    $$p_j\geq\int_0^{\frac{1}{n}}tq(t)dt.$$
    This is because by \cref{Lem:Backup_in_alt_path}, for each $\vecx$ that causes \textsc{SHORT}, the alternating path $\AP(\vecx,\vecx_{\shortminus u^*})=(u^*,v,u)$, and hence $u$ is the backup of $v$ with respect to $\M(\vecx)$. By \cref{lemma:same_match_before_backup}, demoting the rank of $u^*$ to any value in $[\frac{j-1}{n},\frac{j-1}{n}+t)$ does not change the final match, which hence preserves the \textsc{short} event.

    Fix $c=\frac{1}{8n}$. We have
    \begin{align*}
        p_j\geq\int_0^{\frac{1}{n}}tq(t)dt&=\int_0^{\frac{1}{n}}cq(t)dt+\int_0^{\frac{1}{n}}(t-c)q(t)dt\\
        &\geq cnp_i+\int_0^c(t-c)\cdot 1\;dt+\int_c^\frac{1}{n} (t-c)\cdot0\;dt \\
        &=cnp_i-\frac{c^2}{2}\\
        &=\frac{1}{8}p_i-\frac{1}{128n^2}.
    \end{align*}
    The second line holds because $q(t)$ by definition takes values in $[0,1]$, and $\int_0^\frac{1}{n}(t-c)q(t)dt$ is minimized at $q(t)=1$ for $t<c$ and $q(t)=0$ at $t>c$.
\end{proof}

\section{Symmetrical Constraints}
\phantomsection
\label{sec:symmetrical_constraints}
Because we pick $u$ as a uniform random vertex in $V$, for any pair of vertices $(w,w^*)\in \opt$, we have the exact same probability of picking each one of them as $u$. This entails that $u^*$ is also a uniform random vertex in $V$. This gives us a symmetric view on the probability variables. If we observe some event happens with $u^*$ with some probability $p$, we know that this event also happens with probability $p$ to $u$. This section is devoted to presenting these symmetrical constraints.

The next constraint states that the probability that a uniform random vertex and its match in $\M(\vecx)$ have ranks $(i,j)$ equals the same probability at ranks $(j,i)$. 
\begin{constraint}
    For each $i,j\in[n]^2$, we impose the following constraint
    \begin{align*}
        \sum_{k=1}^n \pr{(i,j)(k)}=\sum_{k=1}^n \pr{(j,i)(k)} \tag{C32}
    \end{align*}
\end{constraint}
\begin{proof}
    Recall the definition of $\pr{(i,j)(k)}$ in \cref{def:coarse_profile}. Define the event $\mathcal{E}_{i,j}:=$ a uniform random vertex $u$ has rank $i$ and is matched to a vertex at rank $j$ in $\M(\vecx)$. This constraint expresses that $\pr{\mathcal{E}_{i,j}}=\pr{\mathcal{E}_{j,i}}$.

    Fix each rank vector $\vecx$ and define 
    $$c_{\vecx}(i,j):=\sum_{v\in V}\mathbf{1}\{v \text{ has rank $i$ and is matched to a vertex at rank $j$ in $\M(\vecx)$.}\}$$
    By symmetry, we have $c_{\vecx}(i,j)=c_{\vecx}(j,i)$. Now it is easy to see that
    $$\pr{\mathcal{E}_{i,j}}=\ev_{\vecx}\bigg[\frac{c_{\vecx}(i,j)}{|V|}\bigg].$$
    It follows that $\pr{\mathcal{E}_{i,j}}=\pr{\mathcal{E}_{j,i}}$.
\end{proof}

The next constraint states that the total probability of $u$ being unmatched in $\M(\vecx)$ with $u^*$ matched to $v^*$ is the same when we swap $u$ and $u^*$.
\begin{constraint}
    For each $i_u,i_{u^*},i_{v^*}\in [n]^3$ such that $i_{v^*}\leq i_u$:
    \begin{align*}
        &\pr{(i_u,\bot,\bot)(i_{u^*},i_{v^*})(i_u,\bot)}+\pr{(i_u,[n],\bot)(i_{u^*},i_{v^*})(i_u,\bot)}\\
        =&\sum_{j=i_{v^*}}^{i_{u}}\prlo{(i_{u^*},i_{v^*},j)(i_u,\bot)}
        +\sum_{j=i_{u}}^{n}\prhi{(i_{u^*},i_{v^*},j)(i_u,\bot)} \tag{C33}\\
        &+\pr{(i_{u^*},i_{v^*},\bot)(i_u,\bot)}
    \end{align*}
\end{constraint}
\begin{proof}
    The two sides express the same event from opposite views. We define the following events for a vertex $a\in V$ and a rank vector $\vecx$. 
    \begin{itemize}
        \item $\mathcal{E}_{\vecx}(a):=a\text{ has rank $i_u$ and is unmatched in $\M(\vecx)\;\wedge$}$ \\
        \hspace*{4em}$\opt(a)$ has rank $i_{u^*}$ and is matched to a vertex at rank $i_{v^*}$ in $\M(\vecx)$.
        \item $\xoverline{\mathcal{E}}_{\vecx}(a):= \opt(a) \text{ has rank $i_u$ and is unmatched in $\M(\vecx)\;\wedge$}$\\
        \hspace*{4em}$a$ has rank $i_{u^*}$ and is matched to a vertex at rank $i_{v^*}$ in $\M(\vecx)$.
    \end{itemize}
    Now for a uniform random vertex $a$, it is easy to see that $\Pr[\mathcal{E}_{\vecx}(a)]=\Pr[\xoverline{\mathcal{E}}_{\vecx}(a)]$ as for any vertex and its perfect match partner, we have the same probability of choosing each of them as $a$. We claim that the LHS of the constraint is $\Pr[\mathcal{E}_{\vecx}(a)]$ and the RHS of the constraint is $\Pr[\xoverline{\mathcal{E}}_{\vecx}(a)]$.
    
    The LHS has vertex $a$ unmatched eventually, and hence it cannot have a backup with respect to $\M(\vecx_{\shortminus \opt(a)})$. It is either unmatched before introducing $\opt(a)$ (which is the first term), or it is matched to some vertex but does not have a backup (which is the second term). By \cref{def:detailed_profile_u_bot_bot,def:detailed_profile_u_v_bot}, these two terms are all the probabilities with $\opt(a)$ with rank $i_{u^*}$ matched to a vertex at rank $i_{v^*}$.

    The RHS has $\opt(a)$ eventually unmatched, and hence by \cref{Lem:basic_matching_property_removing}, removing $\opt(a)$ does not affect the matching status of $a$. So $a$ has rank $i_{u^*}$ and is matched to a vertex with rank $i_{v^*}$ in $\M(\vecx_{\shortminus \opt(a)})$. It either has a backup at rank $j\in[i_{v^*},n]$ (first two terms), or it does not have a backup (the last term). Following from \cref{def:detailed_profile_u_v_bot,def:detailed_profile_u_v_b}, these probabilities account for all the cases where $\opt(a)$ is unmatched after introduction.
\end{proof}
Similarly, we use this symmetrical view to derive the following lower bound for $\pr{(i_{u^*},i_{v^*})(i_{u})}$.
\begin{constraint}
    For each $i_u,i_{v^*},i_{u^*}\in [n]^3$, we impose
    \begin{align*}
        \pr{(i_{u^*},i_{v^*})(i_u)}\geq &\pr{(i_u,\bot,\bot)(i_{u^*},i_{v^*})(i_u,\bot)}+ \pr{(i_u,\bot,\bot)(i_{u^*},i_{v^*})(i_u,[i_{u^*},n])}\\
        &+\mathbf{1}_{\{i_{v^*}=i_u\}}\prpf{(i_{u},\bot,\bot)(i_{u^*})}+\sum_{i_v=1}^n \problivious{(i_u,i_v,\bot)(i_{u^*},i_{v^*})}\tag{C34}\\
        &+\mathbf{1}_{\{i_{v^*}=i_u\}}\sum_{i_v=i_{u^*}}^n\sum_{i_b=i_v}^n\prpf{(i_{u},i_v,i_b)(i_{u^*})}
    \end{align*}
\end{constraint}
\begin{proof}
    The left-hand side expresses the probability of the event $\mathcal{E}:=$ a uniform random vertex $u^*$ at rank $i_{u^*}$ is matched to a vertex at rank $i_{v^*}$ and the perfect match of $u^*$ has rank $i_u$. Note that $u^*$ is chosen uniformly at random, and hence its perfect match $u$ is also a uniform random vertex. So we could use the probabilities defined in the detailed profile section. Following from the definitions in \cref{def:detailed_profile_u_bot_bot,def:detailed_profile_u_v_bot,def:detailed_profile_u_v_b}, the RHS consists of probabilities of disjoint events, where all of them are subsets of $\mathcal{E}$. Thus their sum serves as a valid lower bound. 
    
    We discuss the indexing in short. For the \textsc{pf} variables, we need $i_{u}=i_{v^*}$ to make sure the match of $u^*$, which is $u$ in this case, has rank $i_{v^*}$. The indexing of $i_v,i_b$ is simply iterating over the valid indices. We are not adding further restrictions to these two variables other than their support.
\end{proof}

Whenever one of $u,u^*$ gets matched in $\M(\vecx)$ at a time earlier than the other one, we can infer matching properties such as the fact that removing the latter matched vertex does not affect the earlier match. To better describe the event, we define the earlier match coarse profiles
\begin{definition}
    For each $i_u,i_{v'},i_{u^*}\in [n]^3$ we define the probability variable
    \begin{align*}
        \prearlier{(i_u,i_{v'})(i_{u^*})} \tag{V9}
    \end{align*}
    to account for the probability of the following event:
    \begin{gather*}
        \text{$u$ is matched to $v'$ in $\M(\vecx)\;\wedge$ $u^*$ is unmatched or matched at a time later than $t_{uv'}\;\wedge$} \\
        \text{$u,v',u^*$ have ranks $i_u,i_{v'},i_{u^*}$ respectively.}
    \end{gather*}
\end{definition}
We have the following bounds for $\prearlier{(i_u,i_{v'})(i_{u^*})}$.
\begin{constraint}
\phantomsection
\label{constaint:S4}
    For each $i_u,i_{u^*},i_{v^*}\in [n]^3$ such that $i_{v^*}\leq i_u$:
    \begin{align*}
        \prearlier{(i_{u^*},i_{v^*})(i_u)}\geq &\pr{(i_u,\bot,\bot)(i_{u^*},i_{v^*})(i_u,\bot)}+\pr{(i_u,\bot,\bot)(i_{u^*},i_{v^*})(i_u,[i_{u^*},n])}\tag{C35}\\
        &+\mathbf{1}_{\{i_{u^*}\leq i_u\}}\pr{(i_u,[n],\bot)(i_{u^*},i_{v^*})(i_u,\bot)}
    \end{align*}
\end{constraint}
\begin{proof}
    Again, since $u$ is a uniform random vertex, $u^*$ is also a uniform random vertex. We simply need to show that in the specified detailed profile cases, $u^*$ is matched earlier than $u$ or $u$ is unmatched in $\M(\vecx)$. For the first and third terms, by \cref{def:detailed_profile_u_bot_bot,def:detailed_profile_u_v_bot}, they account for the event where $u$ is unmatched in $\M(\vecx)$. The second term requires some more reasoning. Note that for the second detailed profile, $u$ is unmatched before $u^*$ gets introduced, and it becomes matched after the introduction of $u^*$. We have excluded the case $(u,u^*)\in \M(\vecx)$ by the \textsc{pf} probability variables, and hence in the event described by the second term, $u$ is not directly matched to $u^*$. Since $u$ changes its match status, it lies in the alternating path $\AP(\vecx,\vecx_{\shortminus u^*})$. By the alternating path lemma \cref{Lem:alternating_path}, property 3, $(u,v')\in \M(\vecx)$ is an edge that is queried at a time later than $(u^*,v^*)$, which is the first edge in the path. Hence $u$ gets matched at a time later than $u^*$.   
\end{proof}

\begin{constraint}
        For each $i_u,i_{u^*},k\in [n]^3$ such that $k\leq i_u$:
    \begin{align*}
        \sum_{i_{v^*}=1}^k\prearlier{(i_{u^*},i_{v^*})(i_u)}\geq &\sum_{i_{v^*}=1}^k\pr{(i_u,\bot,\bot)(i_{u^*},i_{v^*})(i_u,\bot)}+\sum_{i_{v^*}=1}^k\pr{(i_u,\bot,\bot)(i_{u^*},i_{v^*})(i_u,[i_{u^*},n])}\\
        &+\mathbf{1}_{\{i_{u^*}\leq i_u\}}\sum_{i_{v^*}=1}^k\pr{(i_u,[n],\bot)(i_{u^*},i_{v^*})(i_u,\bot)}\\
        &+\mathbf{1}_{\{i_{u^*}\leq i_u\}}\sum_{\substack{i_{v}\in[n]\\\min(i_u,i_v)\leq k}}\sum_{i_b=i_v}^n\pr{(i_u,i_v,i_b)(i_{u^*},[n])(i_u,i_b)}\tag{C36}\\
        &+\mathbf{1}_{\{i_u=k\}}\sum_{i_v=i_{u^*}+1}^n\pr{(i_u,i_v,\bot)(i_{u^*},[n])(i_u,[n])}\\
        &+\mathbf{1}_{\{i_u=k\}}\sum_{i_v=i_{u^*}+1}^n\sum_{i_b=i_v}^n\pr{(i_u,i_v,i_b)(i_{u^*},[n])(i_u,[1,i_v])}\\
    \end{align*}
\end{constraint}
\begin{proof}
   The left-hand side accounts for the event that $u^*$ and $u$
have ranks $i_{u^*}$ and $i_u$, respectively, and $u^*$ is
matched in $R(\vecx)$ to a vertex $v^*$ of rank at most $k$,
while $u$ is unmatched or matched later than $u^*$. Here $u^*$ is a
uniformly random vertex and $u$ is its perfect matching
partner. Since $u$ is still available when $u^*$ is matched,
we must have $t_{u^*v^*}<t_{uu^*}$; otherwise, $(u,u^*)$
would already have been matched. By Fact 3.3, this implies
$x_{v^*}<x_u$ and hence $i_{v^*}\leq i_u$. Thus, it suffices
to consider $k\leq i_u$.

    Since by definition, the RHS terms are disjoint event probabilities, we simply need to show that each of the RHS terms satisfies the required event. The first three terms are simply summing up \cref{constaint:S4} from $1$ to $k$, and hence it follows directly from the previous proof that these three terms are valid. 
    
    The fourth term accounts for those cases where the introduction of $u^*$ made $u$ worse off, provided that $u$ had a backup before the introduction. Since $u^*$ makes $u$ worse off in $\M(\vecx)$, and $u$ is matched to $b\neq u^*$, $(u,b)$ is an edge in the alternating path that appears later than $(u^*,v^*)$. By \cref{Lem:alternating_path} property $3$, $u$ is matched at a time later than $u^*$. Now we are left to show that in such a case, $v^*$ has rank $\leq k$. Since we only summed over the indices where $\min(i_u,i_v)\leq k$, it suffices to show $i_{v^*}\leq \min(i_u,i_v)$. Note that at time $t_{u^*v^*}$, $(u^*,v^*)$ gets queried with both endpoints available. Since also $u$ is still unmatched at this point, it implies that $t_{uu^*}>t_{u^*v^*}$; otherwise $(u,u^*)$ is already queried with both endpoints available but unmatched, which is a contradiction. By $t_{uu^*}>t_{u^*v^*}$, we know that $x_{v^*}<x_{u}$ and hence $i_{v^*}\leq i_u$. To show $i_{v^*}\leq i_v$, we note that $u$ is an even-indexed vertex in $\AP(\vecx,\vecx_{\shortminus u^*})$, as its match in $\M(\vecx)$ is worse than its match in $\M(\vecx_{\shortminus u^*})$. Combining this with \cref{Lem:alternating_path} properties 2 and 3, we find that the only possibility is that $u$ is an even-indexed vertex. This implies $v$ is an odd-indexed vertex along the alternating path. Since $v^*$ is the first odd-indexed vertex in the path, by monotonicity, $i_{v^*}\leq i_v$.

    The last two cases are when both $u$ and $u^*$ are matched but not to each other. Since we summed over $i_v>i_{u^*}$, we necessarily have $x_{u^*}<x_v$ and hence by \cref{Lem:basic_matching_property_inserting} property 1, $u^*$ is guaranteed to be matched with a vertex $v^*$ of rank $\leq i_u$. Since these two terms are only effective when $i_u=k$, we are hence guaranteed $i_{v^*}\leq k$. We only need to show now that $u^*$ gets matched earlier than $u$. There are two cases possible: 1. $u$ is in the alternating path $\AP(\vecx,\vecx_{\shortminus u^*})$ and 2. $u$ is not in the alternating path $\AP(\vecx,\vecx_{\shortminus u^*})$. In the earlier case, since $u^*$ is not matched to $u$, again by monotonicity of the alternating path edges, $u^*$ gets matched earlier than $u$. In the latter case, $u$ is still matched to $v$, in which case $x_{v^*}\leq x_u$ together with $x_{u^*}<x_v$ implies $t_{u^*v^*}<t_{uv}$, which shows that $u^*$ is matched earlier. 
\end{proof}
To better define the next two constraints, we introduce the following auxiliary expression; it will not appear as a variable in the final LP.
\begin{definition}
    For each $i_u,i_{u^*}\in [n]^2$, we introduce the expression
    \begin{align*}
       \text{Q}_{\textsc{pf}}[(i_u,i_{u^*})] &:=\prpf{(i_u,\bot,\bot)(i_{u^*})}+\sum_{i_v= i_{u^*}}^n \prpf{(i_u,i_v,\bot)(i_{u^*})}+\sum_{i_v=i_{u^*}}^n\sum_{i_b=i_v}^n\prpf{(i_u,i_v,i_b)(i_{u^*})}.
    \end{align*}
    The expression accounts for the probability of $u,u^*$ being matched to each other in $\M(\vecx)$ while having ranks $i_{u},i_{u^*}$ respectively.
\end{definition}

\begin{constraint}
    For $i_u,i_{v'},i_{u^*}\in [n]^3$ such that $i_{v'}\leq i_{u^*}$, we impose the constraint
    \begin{align*}
        \pr{(i_u,i_{v'})(i_{u^*})}\geq \prearlier{(i_u,i_{v'})(i_{u^*})}+\mathbf{1}_{\{i_{v'}=i_{u^*}\}}\text{Q}_{\textsc{pf}}[(i_u,i_{u^*})]\tag{C37}
    \end{align*}
\end{constraint}
\begin{proof}
    This constraint is fairly straightforward. It expresses the fact that the probability that $u$ is matched to $v'$ with $u,v',u^*$ at ranks $i_u,i_{v'},i_{u^*}$ is at least the probability that $u$ is matched to $v'$ earlier than $u^*$ or that $u$ is matched to $u^*$ with $i_{v'}=i_{u^*}$.
\end{proof}
\begin{constraint}
    For $i_u,i_{u^*}\in [n]^2$, we impose the constraint
    \begin{align*}
         \sum_{i_{v'}=1}^{i_{u^*}}\prearlier{(i_u,i_{v'})(i_{u^*})}+\sum_{i_{v^*}=1}^{i_u}\prearlier{(i_{u^*},i_{v^*})(i_{u})}+\text{Q}_{\textsc{pf}}[(i_u,i_{u^*})]=\frac{1}{n^2}\tag{C38}
    \end{align*}
\end{constraint}
\begin{proof}
    This constraint is also fairly straightforward. It expresses that either $u$ is matched earlier than $u^*$, $u^*$ is matched earlier than $u$, or that they are matched together. The RHS $\frac{1}{n^2}$ is the probability of $u,u^*$ having ranks $i_u,i_{u^*}$ respectively. The only argument we need to make concerns the index ranges of $v'$ and $v^*$. Note that for $u$ to match $v'$ at a time earlier than $u^*$, we need $t_{uv'}<t_{uu^*}$. Again, otherwise, $(u,u^*)$ will be queried earlier and cannot have both $u$ and $u^*$ available at time $t_{uv'}$. By \cref{lemma:early_match_better_match}, this implies $i_{v'}\leq i_{u^*}$. The same argument holds for $i_{v^*}\leq i_u$.
\end{proof}

\paragraph{Symmetrical Constraint By Victim Analysis}
 Fix $\vecx$ such that $u^*$ caused an alternating path of length $>2$. Then the alternating path has at least $5$ distinct vertices, among which are $u^*$ and its match $v^*$ in $\M(\vecx)$, the unmatched $u$ and its previous match $v$ in $\M(\vecx_{\shortminus u^*})$. Further, let $z$ be the match of $v$ in $\M(\vecx)$. By \cref{Lem:Blocker_in_alt_path_even}, it is a blocker of $u$. Denote the alternating path as
$$\AP(\vecx,\vecx_{\shortminus u^*})=(u^*,v^*,u_2,...,z,v,u),$$
where $u_2$ can potentially coincide with $z$. The alternating path here
guarantees that:
\begin{itemize}
    \item $z$ is matched to $v$ in $R(\vecx)$.
    \item $x_z\in[x_{u_2},x_u)$ (by \cref{Lem:alternating_path}, property 3).
    \item $z$ is a blocker of $u$ (by \cref{Lem:Blocker_in_alt_path_even}). Further,
    $u\notin\{\mathrm{OPT}(z),\mathrm{OPT}(v)\}$.
    Thus, its victim is neither its own perfect matching
    partner nor the perfect matching partner of its match.
\end{itemize}
For each fixed $\vecx$, distinct vertices $u$ give distinct
vertices $z$, because each blocker has a unique victim.
Consequently, if such alternating paths occur with probability
$p$, then a uniformly random vertex has the above properties satisfied by $z$ with probability at least $p$. The following constraint expresses this counting relationship between $u$ and $z$.
\begin{constraint}
    Fix $i_v\in [n]$ and $1\leq L\leq R\leq n$. Let $\text{LHS}(i_v,L,R)$ be the expression
    \begin{align*} \text{LHS}(i_v,L,R)=&\sum_{i_u=L}^R\sum_{i_{u^*}=1}^{i_u}\sum_{i_{v^*}=1}^{\min(i_u,i_v)}\sum_{i_{u_2}=\max(i_{u^*},L)}^{i_u}\prequal{(i_u,i_v,\bot)(i_{u^*},i_{v^*})(i_{u_2})}\\
    &+\sum_{i_u=L}^R\sum_{i_{u^*}=1}^{i_u}\sum_{i_{v^*}=1}^{\min(i_u,i_v)}\sum_{i_{u_2}=\max(i_{u^*},L-1)}^{i_u-1}\prlarger{(i_u,i_v,\bot)(i_{u^*},i_{v^*})(i_{u_2})}
    \end{align*}
    Let $\text{RHS}_{\text{total}}(i_v,L,R)$, $\text{RHS}_{\text{another victim}}(i_v,L,R)$, and   $\text{RHS}_{\text{no victim}}(i_v,L,R)$ be the following expressions, respectively.
    \begin{align*}
        \text{RHS}_{\text{total}}(i_v,L,R)=&\sum_{i_z=L}^{R}\sum_{j=1}^n\pr{(i_z,i_v)(j)}\\
        \text{RHS}_{\text{another victim}}(i_v,L,R)=&\sum_{i_z=L}^{R}\bigg[\sum_{j=\max(i_z,i_v)}^n\pr{(j,[n],\bot)(i_z,i_v)(j,\bot)}\\
        &\qquad\quad+\sum_{j=i_z}^n\pr{(i_v,i_z,\bot)(j,\bot)}+\sum_{j=i_z}^n\sum_{k=j}^n\prhi{(i_v,i_z,k)(j,\bot)}\\
        &\qquad\quad+\sum_{j=R+1}^n\prpf{(i_v,j,\bot)(i_z)}+\sum_{j=R+1}^n\sum_{k=j}^n\prpf{(i_v,j,k)(i_z)}\bigg]\\
        \text{RHS}_{\text{no victim}}(i_v,L,R)=&\sum_{i_z=L}^{R}\bigg[\sum_{j=i_v}^n \pr{(j,\bot,\bot)(i_z,i_v)(j,[i_z,n])}+\prpf{(i_v,\bot,\bot)(i_z)}\bigg]
    \end{align*}
    We impose
    \begin{align*}
        \text{LHS}(i_v,L,R)\leq\text{RHS}_{\text{total}}(i_v,L,R)-\text{RHS}_{\text{another victim}}(i_v,L,R)-\text{RHS}_{\text{no victim}}(i_v,L,R)\tag{C39}
    \end{align*}
\end{constraint}
\begin{proof}
    This constraint is fairly complicated, but when we examine it in detail, it consists mostly of simple case studies. First we fix $i_v,L,R\in[n]^3$ as required.

    Fix a rank vector $\vecx$. We define the set $A$ as 
    \[
A:=\left\{
a\in V\;\middle|\;
\begin{aligned}
&\text{$a$ is a victim of $\opt(a)$,}\wedge \AP(\vecx,\vecx_{\shortminus \opt(a)})
  \text{ has length }k>2\;\wedge i_a\leq R\\
&\wedge\text{the third-to-last vertex $u_{k-2}$ has rank in $[L,R]$ and is matched to a vertex at rank $i_v$}
\end{aligned}
\right\}.
\]
Note that we have
$$\text{LHS}(i_v,L,R)\leq \ev_{\vecx}\bigg[\frac{|A|}{|V|}\bigg]=\Pr[\text{a uniform random vertex }u\text{ is in }A].$$
This is because each $u\in A$ is a victim of its own perfect match $u^*$, so it has to have a profile of the form $(i_u,i_v,\bot)$ before introducing $u^*$. Further, the alternating path $u^*$ incurred has length $>2$, so the probability variables representing $u$ have to be $\Pr_{\textsc{equal}}$ or $\Pr_{\textsc{larger}}$. Now we only have to argue that the third-to-last vertex $u_{k-2}=z$ in the alternating path for the events represented by the LHS probabilities has rank in $[L,R]$. By the monotonicity property of \cref{Lem:alternating_path}, $z$ has rank in between $i_{u_2}$ and $i_u$ for $\Pr_{\textsc{equal}}$ events, so by summing over $L\leq i_{u_2}\leq i_u\leq R$, we enforced the rank requirement for $i_{u_2}$. For $\Pr_{\textsc{larger}}$ events, the rank of $z$ lies in $[i_{u_2}+1,i_u]$, so we can simply sum over $L-1\leq i_{u_2}<i_u\leq R$. The remaining index range restrictions on the LHS simply account for the support of $\Pr_{\textsc{larger}}$ and $\Pr_{\textsc{equal}}$; see the support of these variables in \cref{def:detailed_profile_u_v_bot}.

Fix a rank vector $\vecx$. We define the set $B$ as 
\[
B:=\left\{
b\in V\;\middle|\;
\begin{aligned}
&\text{$b$ has rank in $[L,R]$ and is matched to a vertex $v$ at rank $i_v$}
\end{aligned}
\right\}.
\]
It is fairly straightforward to see that
$$\text{RHS}_{\text{total}}(i_v,L,R)= \ev_{\vecx}\bigg[\frac{|B|}{|V|}\bigg]=\Pr[\text{a uniform random vertex }u\text{ is in }B].$$
Next we will define disjoint subsets $B_1,B_2,B_3...\subseteq B$. The expected number of vertices in $\bigcup B_i$ (normalized by $\frac{1}{|V|}$) forms the excluded probabilities $\text{RHS}_{\text{another victim}}(i_v,L,R)$ and $\text{RHS}_{\text{no victim}}(i_v,L,R)$. Note that there exists an injective mapping $f:A\to B$ by $f(a)=z=u_{k-2}$. The mapping naturally satisfies $z\in B$ by definition. The injectivity comes from \cref{Lem:unique_victim} and \cref{Lem:Blocker_in_alt_path_even}. By the second lemma, $z$ is a blocker of $a$; by the first lemma, each blocker $z$ has a unique victim $a$.

We further will show that the mapping $f$ does not map any $a$ to $\bigcup B_i$. This allows us to conclude that 
$$|A|\leq |B\setminus\bigcup B_i|,$$
which then induces the probability constraint.

First, define
\[
B_1:=
\left\{
z\in B \;\middle|\;
\begin{aligned}
z\text{ is a blocker of }\opt(z) 
\end{aligned}
\right\}.
\]
Every $z\in B_1$ is the blocker of its own perfect match $\opt(z)$. Hence it cannot be $f(a)$ for any $a\in A$. The vertices in $B_1$ are counted by the first term of
$\text{RHS}_{\text{another victim}}$. Note that 
$$\sum_{i_z=L}^{R}\sum_{j=\max(i_z,i_v)}^n\pr{(j,[n],\bot)(i_z,i_v)(j,\bot)}\leq \ev_{\vecx}\bigg[\frac{|B_1|}{|V|}\bigg].$$
For these profiles, $z$ unmatches $\opt(z)$ with $i_z\in[L,R]$ and is matched to $v$ at rank $i_v$. The index restriction for $j=i_{\opt(z)}$ again is used to specify the support. See \cref{def:detailed_profile_u_v_bot} for the support.

Second, define
\[
B_2:=
\left\{
z\in B \;\middle|\;
\begin{aligned}
z\text{ is a blocker of }\opt(v)  
\end{aligned}
\right\}.
\]
Note that for any such $z\in B_2$, it blocks the perfect match of its match in $\M(\vecx)$. For $z$ to be mapped by $f$, it has to match $u^*$ rather than $v$ to block $u$, but this cannot happen. Note that
$$\sum_{i_z=L}^R\bigg[\sum_{j=i_z}^n\pr{(i_v,i_z,\bot)(j,\bot)}+\sum_{j=i_z}^n\sum_{k=j}^n\prhi{(i_v,i_z,k)(j,\bot)}\bigg]\leq \ev\bigg[\frac{|B_2|}{|V|}\bigg]$$
For any $\vecx$ that belongs to these profiles, consider removing $z$ from $\vecx_{\shortminus \opt(v)}$. Either $v$ is unmatched (for the first class) or $v$ is matched to a backup with rank $>x_{\opt(v)}$ (for the second class, guaranteed by the $\textsc{high}$ subscript in \cref{def:detailed_profile_u_v_b}). So we know that introducing $\opt(v)$ to $\vecx_{\shortminus z,\opt(v)}$ will guarantee a match for $\opt(v)$, by \cref{Lem:basic_matching_property_inserting}, property 1. This shows that $z$ is the blocker of $\opt(v)$ for these profile probabilities. The indexing again is restricted to the support of these variables.

Finally, define
\[
B_3:=
\left\{
z\in B \;\middle|\;
\begin{aligned}
&z \text{ has no victim}
\end{aligned}
\right\}.
\]
and 
\[
B_4:=
\left\{
z\in B\setminus(B_1\cup B_2) \;\middle|\;
\begin{aligned}
z\text{ has a victim at rank $>R$}
\end{aligned}
\right\}.
\]
It follows directly from the definition that $f(a)\notin B_3$ for any $a\in A$. For any $z\in B_4$, its victim has rank $>R$, but any $f(a)$ has a victim of rank $\leq R$, so $z$ cannot be mapped by any $a\in A$.

We will show that the term
$$\text{RHS}_{\text{no victim}}(i_v,L,R)=\sum_{i_z=L}^{R}\bigg[\sum_{j=i_v}^n \pr{(j,\bot,\bot)(i_z,i_v)(j,[i_z,n])}+\prpf{(i_v,\bot,\bot)(i_z)}\bigg]$$
is accounted for by $B_3$ and the term 
$$\sum_{i_z=L}^R\bigg[\sum_{j=R+1}^n\prpf{(i_v,j,\bot)(i_z)}+\sum_{j=R+1}^n\sum_{k=j}^n\prpf{(i_v,j,k)(i_z)}\bigg]$$
is accounted for by $B_3\cup B_4$ and is disjoint from the previous term $\text{RHS}_{\text{no victim}}(i_v,L,R)$.
 For both classes of profiles in $\text{RHS}_{\text{no victim}}(i_v,L,R)$, removing $z$ actually causes a vertex (\text{\opt(z)}) to be unmatched instead of rematching a vertex. So the alternating path caused by $z$ is of odd length and hence $z\in B_3$.

 For either $\prpf{(i_v,j,\bot)(i_z)}$ or $\prpf{(i_v,j,k)(i_z)}$, note that $z$ directly matched $v$, with the third vertex $u_2$ in the alternating path at rank $j\geq R+1$. This is because by \cref{Lem:alternating_path}, the third vertex in the alternating path is the previous match of $v$ in $\M(\vecx_{\shortminus z})$, which, as described by both profiles, has rank $j$. If $z$ has a victim, then the victim is an even-indexed vertex with rank $\geq i_{u_2}=j$. But since $i_{u_2}=j>R$, the victim of $z$ will have rank $>R$. In these profiles, $v$ is actually $\opt(z)$ and is matched to $z$, so $z\notin B_1\cup B_2$, as either $\opt(z)$ or $\opt(v)$ is unmatched in those sets. If $z$ does not have a victim, we note that because $\opt(z)$ has a match before $z$ was introduced (promised by the coarse profiles $(i_v,j,\bot)$ and $(i_v,j,k)$), these profiles are disjoint from $\text{RHS}_{\text{no victim}}(i_v,L,R)$ as any profile in here must have $\opt(z)$ unmatched before $z$ gets introduced (promised by the coarse profile $(i_v,\bot,\bot)$).

 The above argument gives
 \[
\begin{aligned}
&\text{RHS}_{\text{another victim}}(i_v,L,R)
+\text{RHS}_{\text{no victim}}(i_v,L,R)\leq
\ev_{\vecx}\left[
\frac{|B_1|+|B_2|+|B_3|+|B_4|}{|V|}
\right].
\end{aligned}
\]
Since we also proved that $f:A\to B\setminus\bigcup B_i$, this shows that
\begin{align*}
    \text{LHS}(i_v,L,R)\leq &\ev_{\vecx}\bigg[\frac{|A|}{|V|}\bigg]\\
    \leq& \ev_{\vecx}\bigg[\frac{|B|}{|V|}\bigg]- \ev_{\vecx}\left[
\frac{|B_1|+|B_2|+|B_3|+|B_4|}{|V|}\right]\\
\leq &\text{RHS}_{\text{total}}(i_v,L,R)-\big(\text{RHS}_{\text{another victim}}(i_v,L,R)+\text{RHS}_{\text{no victim}}(i_v,L,R)\big)
\end{align*}
\end{proof}

\section{Graphs with Large Odd Girth}
\label{sec:odd_girth}

Suppose that the graph has odd girth at least $g$, where $g$
is an odd integer $\geq 3$. We strengthen the victim-analysis flow network (\cref{sec:victim_analysis_flow}) by
using the additional vertices that must appear on an
alternating path from $u^*$ to its optimum partner $u$. On top of this change, we add  \cref{constraint:odd_girth_no_SHORT_case,constraint:odd_girth_reduce_backup_case}.

Recall that whenever inserting $u^*$ makes $u$ unmatched,
the alternating path has the form
\[
    \AP(\vecx,\vecx_{\shortminus u^*})
    =(u_0,u_1,\ldots,u_k)
    =(u^*,v^*,u_2,\ldots,v,u),
\]
where  $k\geq 2$ is even.

\begin{lemma}
\label{lem:odd_girth_path_length}
If $G$ has odd girth at least $g$, then every such
alternating path has length $k\geq g-1$.
\end{lemma}

\begin{proof}
Adding the edge $(u,u^*)$ to the path makes $\AP(\vecx,\vecx_{\shortminus u^*})\cup\{(u,u^*)\}$ an odd cycle. The odd-girth assumption gives $k+1\geq g$.
\end{proof}
In particular, when $g\geq 5$, a \textsc{SHORT} alternating path of length two between $u$ and $u^*$
is impossible. We consequently impose the following constraints.
\begin{constraint}
\phantomsection
\label{constraint:odd_girth_no_SHORT_case}
    If $g\geq 5$, for every admissible choice of indices:
\[
    \prshort{(i_u,i_v,\bot)(i_{u^*})}=0 \tag{C40}
\]
\end{constraint}

\paragraph{Additional pivots.}
Set
\[
    a_{\textsc{equal}}:=\max\{0,\;\frac{g-1}{2}-2\},
    \qquad
    a_{\textsc{larger}}:=\max\{0,\;\frac{g-1}{2}-3\}.
\]
The original regular flow network selects the pivots
$v^*,v$ for an \textsc{equal} profile and $v^*,u_3,v$
for a \textsc{larger} profile; and the original pairing flow
network selects $u_2$ for an \textsc{equal} profile and
$u_2,u_{k-2}$ for a \textsc{larger} profile (see \Cref{tab:victim_flow_entry_boxes}).

We add the following pivot selections as follows:
\begin{itemize}
    \item For each \textsc{equal} source in the regular flow graph, select
     $a_{\textsc{equal}}$ additional pivots
     \[
        \{u_{2j+1}\mid j\in[a_{\textsc{equal}}]\}\quad\text{with support box}\quad     \beta_{\mathrm{reg},\textsc{equal}}=
    [i_{v^*},i_v]\times
    \{i_{u_2}\}\times
    \{i_{u_2}\}.
    \]

    \item For each \textsc{larger} source in the regular flow graph, select
    $a_{\textsc{larger}}$ additional pivots 
    \[
        \{u_{2j+3}\mid j\in [a_{\textsc{larger}}]\}\quad\text{with support box}\quad \beta_{\mathrm{reg},\textsc{larger}}
    =
    [i_{v^*},i_v]\times
    [i_{u_2},i_u]\times
    [i_{u_2},i_u].
    \]

    \item For each \textsc{equal} source in each of the pairing flow graphs, select
    $a_{\textsc{equal}}$ additional pivots 
    \[
        \{u_{2j+2}\mid j\in[a_{\textsc{equal}}]\}\quad\text{with support box}\quad      \beta_{\mathrm{pair},\textsc{equal}} =
    \{i_{u_2}\}\times
    [i_{v^*},i_v]\times
    [i_{v^*},i_v].
    \]

    \item For each \textsc{larger} source in each of the pairing flow graphs, select
    $a_{\textsc{larger}}$ additional pivots 
    \[
        \{u_{2j+2}\mid j\in [a_{\textsc{larger}}]\}\quad\text{with support box}\quad \beta_{\mathrm{pair},\textsc{larger}}=
    [i_{u_2},i_u]\times
    [i_{v^*},i_v]\times
    [i_{v^*},i_v].
    \]
\end{itemize}

These selections are well-defined and contain exactly the required
numbers of additional pivots. Indeed, by
\cref{lem:odd_girth_path_length}, $k\geq g-1$.
For an \textsc{equal} source, the available additional pivots are
\[
    \{u_3,u_5,\ldots,u_{k-3}\}
    \quad\text{and}\quad
    \{u_4,u_6,\ldots,u_{k-2}\}
\]
in the regular and pairing flow graphs, respectively.
Each set contains $k/2-2\geq a_{\textsc{equal}}$ vertices.
Thus, selecting the first $a_{\textsc{equal}}$ vertices from each
set gives the selections above.

Similarly, for a \textsc{larger} source, the available additional
pivots are
\[
    \{u_5,u_7,\ldots,u_{k-3}\}
    \quad\text{and}\quad
    \{u_4,u_6,\ldots,u_{k-4}\}
\]
in the regular and pairing flow graphs, respectively.
Each set contains $k/2-3\geq a_{\textsc{larger}}$ vertices,
so the required selections again exist.

\begin{lemma}
\label{lem:odd_girth_pivot_support}
Every additional pivot in the regular graph has its final matching
profile in the corresponding support $\beta$ with respect
to $\M(\vecx)$. Every additional pivot in the pairing graphs has its
final matching profile in the corresponding support
$\beta$ with respect to $\M(\vecx^+)$.
\end{lemma}

\begin{proof}
Recall that by \cref{Lem:alternating_path}, property 3, we have 
$$x_{u^*}<x_{u_2}<x_{u_4}<...<x_{u_{k-2}}<x_u \quad\text{ and }\quad x_{v^*}<x_{u_3}<x_{u_5}<...<x_{u_{k-3}}<x_{v}.$$

First consider an additional pivot
$w=u_{2j+1}$ in the regular graph. Its match in $\M(\vecx)$ is $u_{2j}$,
and its backup is $u_{2j+2}$, by \cref{Lem:Backup_in_alt_path}. The pivot's rank lies between $v^*$ and $v$, while its match and backup are internal
even-indexed vertices with rank in $[i_{u_2},i_{u_{k-2}}]$. For an \textsc{equal} profile,
$i_{u_2}=i_{u_{k-2}}$; for a \textsc{larger} profile, we have $i_{u_{k-2}}\leq i_u$, which induces the corresponding supports.

Now consider an additional pairing pivot $w=u_{2j}$ where $j\geq 2$.
In the pairing experiment, $u^*$ is unmatched in
$\M(\vecx^+)$, so $\M(\vecx^+)=\M(\vecx_{\shortminus u^*})$, and consequently, $w$ is matched to $u_{2j\shortminus 1}$ in $\M(\vecx^+)$. Its backup in $\M(\vecx_{\shortminus u^*})$ is $u_{2j+1}$. We verify that $u_{2j+1}$ remains its backup after
$u^*$ is inserted at rank $x_{u^*}^+$, which forms $\M(\vecx^+)$. This is essentially the same proof as we gave for the $\prequal{(i_u,i_v,\bot)(i_{u^*},i_{v^*})(i_{u_2})(i_{u^*}^+,\bot)}$ case for pivot $u_2$ in the proof of \cref{lem:victim_entry_box_coverage}. Since $u^*$ is unmatched in $\M(\vecx^+)$, \cref{Lem:basic_matching_property_inserting}, property 1, gives $x_v<x_{u^*}^+$. We also have $x_{u_{2j+1}}\leq x_v$. This implies $x_{u_{2j+1}}<x_{u^*}^+$. Removing the matched pair $(u_{2j\shortminus 1},u_{2j})$ from
$\M(\vecx^+)$ does not change the final matching because they are matched in it. Further removing $u^*$ hence does not change the remaining
matching because it is unmatched in $\M(\vecx^+_{\shortminus u_{2j}u_{2j\shortminus 1}})=\M(\vecx^+)-\{(u_{2j},u_{2j\shortminus 1})\}$. This implies that the min-rank candidate match of $u_{2j}$ in $\CM_{\vecx^+_{\shortminus u_{2j}u_{2j\shortminus 1}}}(u_{2j}=x_{u_{2j}})$ is either $u_{2j+1}$ or $u^*$. Since $x_{u_{2j+1}}<x_{u^*}^+$, $u_{2j}$ remains matched to $u_{2j+1}$ in $\M(\vecx^+_{\shortminus u_{2j\shortminus 1}})$.

 Both vertices $u_{2j\shortminus 1}$ and $u_{2j+1}$ have ranks in $[i_{v^*},i_v]$. The pivot $w$ itself has rank $i_{u_2}$ in the \textsc{equal} case and rank $i_{u_{2j}}\in[i_{u_2},i_u]$ in the \textsc{larger} case.
\end{proof}

\begin{constraint}
For each detailed profile $s$ of type
$\tau\in\{\textsc{equal},\textsc{larger}\}$ in the regular flow graph, introduce
an additional entry flow variable
\[
    \eta^{\text{add}}_{s\to b}\; \text{ for all eligible }b\in BC_{n,n,n+1}(\beta_{\mathrm{reg},\tau}) \tag{V8}
\]
Its entry edges lead to the eligible canonical boxes
covering $\beta_{\mathrm{reg},\tau}$. If
$\eta^{\mathrm{add}}_{s\to b}$ denotes an additional
entry flow, impose
\[
    \sum_b \eta^{\mathrm{add}}_{s\to b}=a_\tau \cdot \Pr[s]. \tag{C13}
\]

For every detailed profile $s$ of type
$\tau\in\{\textsc{equal},\textsc{larger}\}$ in the pairing graph indexed by $i_{u^*}$, introduce
an additional entry flow variable
\[
    \eta^{i_{u^*},\text{ add}}_{s\to b}\; \text{ for all eligible }b\in BC_{n,n,n+1}(\beta_{\mathrm{pair},\tau}) \tag{V8}
\]
Its entry edges lead to the eligible canonical boxes
covering $\beta_{\mathrm{pair},\tau}$. Impose
\[
    \sum_b \eta^{i_{u^*},\mathrm{ add}}_{s\to b}
    =a_\tau\cdot \Pr[s].\tag{C13}
\]
\end{constraint}

\begin{constraint}[Flow conservation with additional pivots]
For every non-singleton box $b$ with incoming flow
in the regular graph, we modify the flow conservation constraints \cref{constraint:victim_flow_conservation} as follows
\[
    \underbrace{
        \sum_s \eta^{\mathrm{add}}_{s\to b}
    }_{\text{additional entry flows}}
    +\sum_{(s,w)} \eta^w_{s\to b}
    + \sum_a \phi_{a\to b}
    =
    \sum_c \phi_{b\to c}.\tag{C13}
\]
For every pairing flow graph indexed at $i_{u^*}$ and every
non-singleton box $b$ with at least one incoming flow variable in that
graph, modify the original constraint into
\[
    \underbrace{
        \sum_s \eta^{i_{u^*},\mathrm{add}}_{s\to b}
    }_{\text{additional entry flows}}
    +\sum_{(s,w)} \eta^{i_{u^*},w}_{s\to b}
    + \sum_a \phi^{i_{u^*}}_{a\to b}
    =
    \sum_c \phi^{i_{u^*}}_{b\to c}.\tag{C13}
\]
\end{constraint}

\begin{constraint}[Final-profile bounds with additional pivots]
Fix a final matching profile $(i_u,i_{v'},i_{b'})$, and let $b=\{i_u\}\times\{i_{v'}\}\times\{i_{b'}\}.$
For each pairing index $i_{u^*}\in [n_{\text{pairing}}]$, modify \cref{constraint:victim_flow_profile_bounds} into
\begin{align*}
    \underbrace{
        \sum_s \eta^{\mathrm{add}}_{s\to b}
        +
        \sum_s \eta^{i_{u^*},\mathrm{add}}_{s\to b}
    }_{\text{additional entry flows}}+\sum_{(s,w)} \eta^w_{s\to b}
    + \sum_a \phi_{a\to b}+
    \sum_{(s,w)} \eta^{i_{u^*},w}_{s\to b}
    + \sum_a \phi^{i_{u^*}}_{a\to b}\leq     \pr{(i_u,i_{v'},i_{b'})}\tag{C14}
\end{align*}
\end{constraint}

\begin{lemma}
\label{lem:odd_girth_flow_validity}
The victim-analysis bounds on final-profile
probabilities remain valid after adding these sources.
\end{lemma}

\begin{proof}
We extend the proof of
\cref{constraint:victim_flow_profile_bounds}.
The additional pivots in the regular graph behave like the existing
pivot $v^*$ in the \textsc{equal} and \textsc{larger}
sources, while the additional pivots in the pairing graph behave
like the existing pivot $u_2$.
We verify that the properties used in that proof
continue to hold.

\medskip
\noindent\textbf{Regular flow graph:}
Fix $\vecx$ and an additional regular pivot
$w=u_{2j+1}$, and let $z=u_{2j}$ be its match in
$\M(\vecx)$.
Like the existing pivot $v^*$, $w$ is an odd-indexed
vertex of the alternating path
\[
    \AP(\vecx,\vecx_{\shortminus u^*})
    =(u^*,v^*,u_2,\ldots,v,u),
\]
and its match is the preceding even-indexed vertex.
By \cref{Lem:Blocker_in_alt_path_even}, $z$ is a
blocker of $u$. Hence
\[
    \operatorname{Vic}(z)=u,
    \qquad
    w\neq\opt(\operatorname{Vic}(z))=u^*.
\]

These are precisely the properties used for $v^*$
in the regular-flow part of the proof of
\cref{constraint:victim_flow_profile_bounds}.
The unique victim of $z$ identifies $u$, and the
fixed vector $\vecx$ then determines $u^*$, the
alternating path, and the detailed profile $s$.
Within this realization, the additional pivots
are distinct from one another and from the
originally selected pivots.
Thus the collection of original and additional alternating path profiles
together counts $w$ at most once.

The same properties also distinguish $w$ from the
remaining pivots from other profiles $s$ where the alternating path does not occur, exactly as in the
previous proof: those pivots either are matched to a vertex that has no victim or satisfy $w=\opt(\operatorname{Vic}(z))$. Therefore, adding the new pivots preserves the
disjointness of all the pivots in the regular graph.

\medskip
\noindent\textbf{Pairing flow graph:}
Fix an index $i_{u^*}\in[n_{\text{pairing}}]$, a rank vector
$\vecx^+$, and a pivot $w=u_{2j}$ that we just added.
Let $z$ be its match in $\M(\vecx^+)$.
Like the existing pivot $u_2$, $w$ is an internal
even-indexed vertex of the coupling witness alternating path, $\AP(\vecx,\vecx_{\shortminus u^*})$.
Since $u^*$ is unmatched in $\M(\vecx^+)$, we have $\M(\vecx^+)=\M(\vecx_{\shortminus u^*})$, so $z=u_{2j\shortminus 1}$ is the preceding odd-indexed vertex.
By \cref{Lem:Blocker_in_alt_path_odd}, $z$ is a
blocker of $u^*$ in $\M(\vecx^+)$. Hence $\operatorname{Vic}(z)=u^*$.

This is the same property we used for the pivot $u_2$ in the proof of
\cref{constraint:victim_flow_profile_bounds} for the pairing flow graphs. For each fixed $(\vecx,\vecx^+)$ pair, the original
and additional pivots are all distinct. Consequently, this pair selects each pivot $w$ at most once.

We now apply the same reversal and averaging
argument as in
\cref{constraint:victim_flow_profile_bounds}.
Sample $\vecx^+$ uniformly and average over the
earlier rank within the fixed cell $i_{u^*}$.
The total weight assigned to $(\vecx^+,w)$ remains
at most $1$.

\medskip
\noindent\textbf{Disjointness between the regular and pairing graphs:}
The additional regular pivots satisfy the same victim
and matching-time properties as $v^*$, while the
additional pairing pivots satisfy those of $u_2$.
Thus the argument in the proof of
\cref{constraint:victim_flow_profile_bounds} showing
disjointness between the regular and pairing
pivots applies unchanged.
\end{proof}

Let $\tau\in[0,1)$ be an arbitrary rank. We next derive an odd-girth constraint by counting the expected number of matched vertices with rank $<\tau$. If inserting
$u^*$ changes the match of $u$ from a vertex of rank 
$<\tau$ to a vertex with rank $\geq \tau$, the alternating-path
segment from $u^*$ to $u$ contains at least $(g-1)/2$
odd-indexed vertices for a graph with odd girth at least $g$. These vertices are all matched in
$\M(\vecx)$ and have rank below $\tau$. This allows
us to bound the probability of such changes by counting
the matched vertices below $\tau$. We formalize this observation with the following definition and bound.
\begin{definition}[$\tau$-boundary-crossing]
    Fix a boundary rank $\tau\in[0,1)$ and a rank vector $\vecx$. A vertex $u$ is a $\tau$-boundary-crossing vertex with respect to $\vecx$ if the following happens:
    \begin{itemize}
        \item $u$ is matched to a vertex $v$ with rank $x_v<\tau$ in $\M(\vecx_{\shortminus u^*})$.
        \item $u$ is matched to a vertex with rank $x_{v'}\geq \tau$ in $\M(\vecx)$.
    \end{itemize}
\end{definition}
Intuitively, $u$ is a $\tau$-boundary-crossing vertex with respect to $\vecx$ if its optimum partner $u^*$ is the reason that its match jumps from a better vertex with rank $< \tau$ to a worse vertex with rank $\geq\tau$. In particular, each $\tau$-boundary-crossing vertex $u$ specifies an alternating path of length at least $g-1$ induced by $u^*$. Within this alternating path (the section between $u^*$ and $u$), the odd-indexed vertices all have ranks $\leq \tau$, because the last odd-indexed vertex before $u$ is its match in $\M(\vecx_{\shortminus u^*})$ which has rank $\leq \tau.$ Next we induce a constraint depicting this.
\begin{constraint}
\phantomsection
\label{constraint:odd_girth_reduce_backup_case}
    For each $i_{\tau}\in [n]$, suppose the graph has odd girth at least $g$. We enforce
    \begin{align*}
 \frac{g-1}{2}\left[ \sum_{i_{u}\in [n]}\sum_{i_v\leq i_{\tau}}\sum_{i_b>i_{\tau}}\sum_{i_{u^*}\leq i_u}\pr{(i_u,i_v,i_b)(i_{u^*},[n])(i_u,i_b)}\right]\leq \frac{i_\tau}{n} \tag{C41}
    \end{align*}
\end{constraint}
\begin{proof}
   Fix $i_{\tau}\in [n]$. We count the expected size of the set 
    $$A:=\{v\in V\mid v \text{ is matched in }\M(\vecx)\;\wedge\; x_v<\frac{i_\tau}{n}\}$$
    from both sides. 
    
    It is easy to see that $\ev\left[|A|\right]\leq \frac{i_\tau}{n}|V|$, because an arbitrary vertex $v$ realizes rank $x_v\leq \frac{i_\tau}{n}$ with probability $\frac{i_\tau}{n}$. So the expected size of $A$ is upper-bounded by $\frac{i_\tau}{n}|V|$.

    Let $u$ be a $\frac{i_\tau}{n}$-boundary crossing vertex. Fix a piece of the alternating path $\AP(\vecx,\vecx_{\shortminus u^*})=(u^*,u_1,...,u,...u_k)$. Because $u$ is $\frac{i_\tau}{n}$-boundary crossing, it is some vertex $u_j$ in the alternating path with even index $j$. The path $(u^*,...,u_j)$ plus the edge $(u,u^*)$ forms an odd cycle, so $j\geq g-1$. In particular, the odd-vertex $u_{j-1}$ is the match of $u$ in $\M(\vecx_{\shortminus u^*})$ by $\cref{Lem:alternating_path}$ property $2$. This implies $u_{j-1}$ and all the preceding odd-indexed vertices have rank $<\frac{i_\tau}{n}$ and are also matched in $\M(\vecx)$, as $u$ is $\frac{i_\tau}{n}$-boundary crossing. So all of these vertices belong to $A$. Now we want to show that these odd-vertices induced by different $\frac{i_\tau}{n}$-boundary crossing vertices $u\neq u'$ are disjoint. 

    Suppose towards a contradiction that some $w$ is an odd-indexed vertex witnessed simultaneously by two pairs of perfect matches $(a,a^*)$ and $(b,b^*)$ where $a$ and $b$ are the $\frac{i_\tau}{n}$-boundary crossing vertices. We can explicitly construct the part after $w$ of both the alternating paths $\AP(\vecx,\vecx_{\shortminus b^*})$ and $\AP(\vecx,\vecx_{\shortminus a^*})$. Starting from $w$, the next vertex in both alternating paths by $\cref{Lem:Backup_in_alt_path}$ is the backup of $w$ with respect to $\M(\vecx)$. Denote this as $w_1$. The vertex after that in both paths, by $\cref{Lem:alternating_path}$ property $2$, is the match of $w_1$ in $\M(\vecx)$. Denote this vertex as $w_2$. Note that $w_2$ is an odd-indexed vertex in both alternating paths, and we can recover the next one by $\cref{Lem:Backup_in_alt_path}$. By repeating this process, we can show that all the vertices after $w$ in two alternating paths agree. However, there is a unique pair of consecutive odd-indexed vertices in both paths that transitions from rank $<\frac{i_\tau}{n}$ to a rank $\geq\frac{i_\tau}{n}$, due to the monotonicity property of the alternating path. The vertex between them is the unique vertex in this alternating path whose match changes from a vertex with rank $<\frac{i_\tau}{n}$ to a rank $\geq\frac{i_\tau}{n}$. This contradicts the assumption that $a$ and $b$ are distinct $\frac{i_\tau}{n}$-boundary crossing vertices.

    Now that we have disjointness of the vertices induced by $\frac{i_\tau}{n}$-boundary crossing vertices, we can lower bound the expected size of $A$ by 
    $$\frac{g-1}{2}\cdot\ev[\text{number of $\frac{i_\tau}{n}$-boundary crossing vertices}]\leq\ev[|A|],$$
    as each of them induces at least $\frac{g-1}{2}$ disjoint vertices in $A$. The left-hand side of constraint $C41$ is exactly $\frac{1}{|V|}$ times the lower bound, because an $\frac{i_\tau}{n}$-boundary crossing vertex $u$ will have profile $(i_u,i_v,i_{b})$ with $i_v$ (the rank of the better match of $u$ in $\M(\vecx_{\shortminus u^*})$) $\leq i_{\tau}$ and $i_b$ (the rank of the worse match of $u$ in $\M(\vecx)$) having rank $>i_{\tau}$. The remaining indexing $i_{u^*}\leq i_u$ is simply specifying the support of these probability variables (\cref{def:detailed_profile_u_v_b}).
\end{proof}

\section{LP Results}
\phantomsection
\label{sec:numerical_analysis}
The LP implementations were written in Python (version 3.14.4) and solved using Gurobi (version 13.0.3). The code and logs for the LP results are available on GitHub.\footnote{\href{https://github.com/yutaoyt7/STOC_2027_Submission_LP_Codes}{https://github.com/yutaoyt7/STOC\_2027\_Submission\_LP\_Codes}} The experiments were conducted on a virtual machine with 64 logical CPUs (32 cores with two threads per core), an Intel Xeon Platinum 8375C processor running at 2.90 GHz, and approximately 512 GiB of RAM, running Ubuntu 26.04.1 LTS.

\paragraph{LP results for \ranking{}.}  To lower-bound the approximation ratio for \ranking{} on an arbitrary general graph, we report the results of solving the LP with variable families $V1$--$9$ and constraints $C1$--$39$. We set the odd girth $g$ to $3$, set $n_{\text{pairing}}=\lfloor n/2\rfloor$\footnote{In preliminary experiments with small $n$, setting $n_{\text{pairing}}=\lfloor n/2\rfloor$ yielded the same objective value as setting $n_{\text{pairing}}=n$. We therefore use the smaller value to reduce the computational cost.}, and run instances with $n$ up to $21$. Running the LP at $n=21$ takes around 3 days.
\begin{table}[h]
\centering
\caption{LP results of \ranking{} with different $n$-values.}
\label{tab:ranking_discretization}
\begin{tabular}{|c|c|c|c|c|c|c|c|}
\hline
$n$ & LP Result & $n$ & LP Result & $n$ & LP Result & $n$ & LP Result \\
\hline
1 & 0.49999 & 5 & 0.61430 & 9  & 0.62679 & 21 & 0.63523 \\
\hline
2 & 0.56923 & 6 & 0.61921 & 10 & 0.62831 &    &         \\
\hline
3 & 0.59629 & 7 & 0.62253 & 15 & 0.63274 &    &         \\
\hline
4 & 0.60841 & 8 & 0.62501 & 20 & 0.63492 &    &         \\
\hline
\end{tabular}
\end{table}

\begin{graytbox}
\RankingGeneral*
\end{graytbox}
\begin{proof}
Let $LP(n)$ denote the optimal value of our LP with
discretization parameter $n$ and odd-girth parameter $g=3$ (every simple graph has odd girth $\geq 3$). Our analysis shows that constraints $C1$ through $C39$ on variables defined from $V1$ to $V9$ are valid bounds for \ranking{}. Consequently, $LP(n)$ is a
lower bound on the approximation ratio $\alpha$ of $\ranking{}$. For $n=21$, the numerical result in \Cref{tab:ranking_discretization} gives $LP(21)\geq 0.635$.
\end{proof}

\paragraph{Odd-girth analysis.} For graphs with larger odd girth, we run separate LP instances with $g$ up to $129$, fixing $n=15$ and $n_{\text{pairing}}=\lfloor n/2\rfloor$ throughout. On top of constraints $C1-39$, we add $C40$ and $C41$ for the odd-girth-sensitive LP.

\begin{table}[h]
\centering
\caption{LP results of \ranking{} with different $g$-values ($n=15$).}
\label{tab:ranking_odd_girth}
\begin{tabular}{|c|c|c|c|}
\hline
$g$ & LP Result & $g$ & LP Result \\
\hline
3 & 0.63274 & 17  & 0.66372 \\
\hline
5 & 0.63638 & 33  & 0.67421 \\
\hline
7 & 0.64141 & 65  & 0.67981 \\
\hline
9 & 0.64703 & 129 & 0.68353 \\
\hline
\end{tabular}
\end{table}

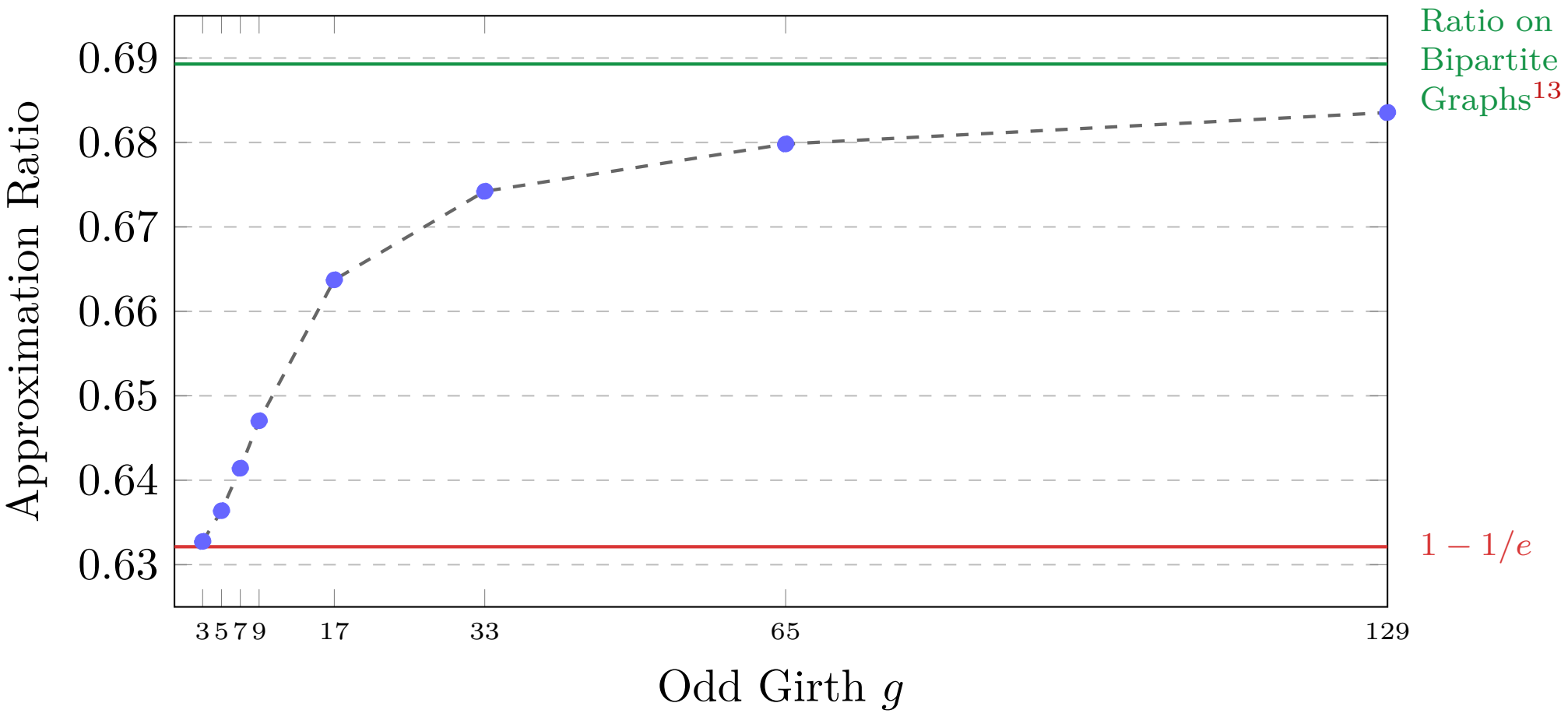
\begin{figure}[h]
\centering
\begin{tikzpicture}
\begin{axis}[
    width=0.72\textwidth,
    height=0.4\textwidth,
    xlabel={Odd Girth $g$},
    ylabel={Approximation Ratio},
    xmin=0, xmax=129,
    ymin=0.625, ymax=0.695,
    xtick={3,5,7,9,17,33,65,129},
    xticklabels={3,5,7,9,17,33,65,129},
    minor x tick num=0,
    ytick distance=0.01,
    ymajorgrids=true,
    grid style=dashed,
    clip=false,
    x tick label style={
        font=\tiny,
        rotate=0
    },
    yticklabel style={
        /pgf/number format/fixed,
        /pgf/number format/precision=2,
        /pgf/number format/zerofill
    },
]

\addplot[
    black!60,
    thick,
    dashed,
    mark=*,
    mark options={
        fill=blue!60,
        draw=blue!60,
        line width=0pt
    },
] coordinates {
    (3,   0.632748393)
    (5,   0.636385045)
    (7,   0.641417772)
    (9,   0.647036038)
    (17,  0.663726755)
    (33,  0.674215162)
    (65,  0.679818620)
    (129, 0.683539526)
};

\addplot[
    LPMonotonicity,
    thick,
    solid,
    mark=none
] coordinates {
    (0,   0.689285)
    (129, 0.689285)
};
\node[
    anchor=west,
    xshift=4pt,
    font=\scriptsize,
    text=LPMonotonicity,
    align=left
] at (axis cs:129,0.6895) {Ratio on\\Bipartite\\Graphs\protect\footnotemark};

\addplot[
    LPPartition,
    thick,
    solid,
    mark=none
] coordinates {
    (0,   0.632120558829)
    (129, 0.632120558829)
};
\node[
    anchor=west,
    xshift=4pt,
    font=\scriptsize,
    text=LPPartition
] at (axis cs:129,0.632120558829) {$1-1/e$};
\end{axis}
\end{tikzpicture}
\caption{LP results of \ranking{} with different $g$-values ($n=15$).}
\label{fig:ranking_odd_girth}
\end{figure}
\footnotetext{The ratio on bipartite graphs shows the result of \cite{0.696Ranking_Bipartite} when their LP is restricted to $n=15$. Both LPs necessarily lose accuracy when the value of $n$ is small. For a more accurate comparison, we chose their LP running at $n=15$ as well. See Table 1 in \cite{0.696Ranking_Bipartite} for the result polyLP'($15$)$=0.689285$.}

\begin{graytbox}
\RankingGeneraloddgirth*
\end{graytbox}
\begin{proof}
Let $LP(n,g)$ denote the optimal value of our LP with
discretization parameter $n$ and odd-girth parameter $g$. Our analysis shows that constraints $C1$ through $C41$ on variables defined from $V1$ to $V9$ are valid bounds for \ranking{} on an arbitrary graph $G$ with odd girth $\geq g$. Consequently, $LP(n,g)$ is a
lower bound on the approximation ratio $\alpha$ of $\ranking{}$ restricted to graphs with odd girth $\geq g$. For $n=15$, the numerical results in \Cref{tab:ranking_odd_girth} give $LP(15,129)\geq 0.683$. Other results for different odd girths are given in the same table.
\end{proof}

\paragraph{Comparison with \cite{0.696Ranking_Bipartite}.} We also tested the asymptotic behavior of our LP when the odd girth is taken close to $+\infty$ $(\text{we chose }g=999,999,999)$. As usual, we set $n_{\text{pairing}}=\lfloor n/2\rfloor$ and tested the result for $n$ from $1$ to $10$. For $n\leq 5$, the numerical value of our LP agrees to six decimal places with that of $\mathrm{polyLP}'(n)$ from the state-of-the-art bipartite analysis of \ranking{}~\cite{0.696Ranking_Bipartite}. For all remaining tested values of $n$, the gap is at most $0.00017$.
\begin{table}[h]
\centering
\caption{Comparison of LP($n,g$) at $g=999,999,999$ with
$\mathrm{polyLP}'(n)$~\cite{0.696Ranking_Bipartite}.}
\label{tab:ranking_large_girth_comparison}
\begin{tabular}{|c|c|c|c|c|c|c|c|}
\hline
$n$ & LP($n,g$) & $\mathrm{polyLP}'(n)$ & Gap
& $n$ & LP($n,g$) & $\mathrm{polyLP}'(n)$ & Gap \\
\hline
1 & 0.500000 & 0.500000 & 0.000000
& 6  & 0.673285 & 0.673323 & 0.000038 \\
\hline
2 & 0.625000 & 0.625000 & 0.000000
& 7  & 0.677223 & 0.677393 & 0.000170 \\
\hline
3 & 0.641723 & 0.641723 & 0.000000
& 8  & 0.680322 & 0.680363 & 0.000041 \\
\hline
4 & 0.657429 & 0.657429 & 0.000000
& 9  & 0.682663 & 0.682681 & 0.000018 \\
\hline
5 & 0.667052 & 0.667052 & 0.000000
& 10 & 0.684370 & 0.684413 & 0.000043 \\
\hline
\end{tabular}
\end{table}

\subsection{Numerical Methodology}
\label{sec:numerical_methodology}
Throughout, our reported LP values are the dual objectives, truncated downward to five decimal places in \Cref{tab:ranking_discretization,tab:ranking_odd_girth} and six decimal places in \Cref{tab:ranking_large_girth_comparison} and \Cref{fig:ranking_odd_girth}. We assess numerical accuracy through the dual residuals and the margins between the computed objectives and our claimed approximation bounds.

The effect of approximate dual feasibility can be quantified by a common weak-duality argument. Write the primal LP as $\min\{c^\top x:Ax\geq b,\ x\geq0\}$, and consider dual multipliers $y\geq0$ satisfying $A^\top y\leq c+\varepsilon\mathbf{1}$, with dual objective $D=b^\top y$. If an optimal primal solution $x^\star$ can be chosen with $\|x^\star\|_1\leq B$, then
\[
LP(n,g)=c^\top x^\star
\geq y^\top Ax^\star-\varepsilon\|x^\star\|_1
\geq D-B\varepsilon.
\]
Thus, the relevant correction depends on the total primal mass.

We use the common mass bound $B=200$ for all tested instances with $1\leq n\leq21$, independently of the odd girth. Each auxiliary transition variable can be reduced to the positive part of its defining probability difference without changing feasibility or the objective. An optimal solution can therefore be chosen with the family-wise mass bounds listed in \Cref{tab:primal_mass_breakdown}, whose nonflow contributions sum to $20.5$. The combined flow source supply is at most $11$: at most $1$ for the base flows and at most $10$ for the regular-victim and pairing flows together.

For $n\leq21$, each binary interval tree has depth at most five. Every source-to-sink flow path therefore contains at most $16$ edges: one source edge and at most five refinement edges in each of the three coordinates. Decomposing the acyclic flows into source-to-sink paths bounds the total flow-variable mass by $16$ times the combined source supply. Consequently, an optimal solution can be chosen with
\[
|x^\star|_1
\leq20.5+16\cdot11
=196.5<200.
\]

\begin{table}[h]
\centering
\caption{Contributions of the variable families to the primal mass bound at $n=21$.}
\label{tab:primal_mass_breakdown}
\begin{tabular}{|c|p{0.48\textwidth}|c|c|}
\hline
\textbf{Family} & \textbf{Profiles or variables included} & \textbf{Pages} & \textbf{Mass bound} \\
\hline
$V1$
& Coarse Profiles
& 19 & $3$ \\
\hline
$V2,V3,V4$
& All three cases in $V2$, cases 1--6 in $V3$, and all five cases in $V4$, combined
& 20, 21, 24 & $1$ \\
\hline
$V3$, case 7
& \textsc{oblivious} profiles
& 21 & $1$ \\
\hline
$V3$, case 8
& \textsc{worse} profiles
& 22 & $1$ \\
\hline
$V5$
& Refined \textsc{short} profiles
& 25 & $1$ \\
\hline
$V6$
& \textsc{equal} and \textsc{larger} pairing probabilities, combined
& 26 & $10$ \\
\hline
$V9$
& Earlier-matching probabilities
& 60--61 & $1/2$ \\
\hline
$C21$
& Auxiliary transition variables for demoting $v$
& 50 & $2$ \\
\hline
$C23$
& Auxiliary transition variables for demoting $u$
& 53 & $1$ \\
\hline
\multicolumn{3}{|l|}{\textbf{Nonflow subtotal}}
& $20.5$ \\
\hline
$V7$
& Source and internal flows from detailed profiles to final profiles
& 35 & $16$ \\
\hline
$V8$
& Source and internal flows from regular-victim and pairing analysis, combined
& 41, 68 & $160$ \\
\hline
\multicolumn{3}{|l|}{\textbf{Flow subtotal}}
& $176$ \\
\hline
\multicolumn{3}{|l|}{\textbf{Total}}
& $196.5$ \\
\hline
\end{tabular}
\end{table}

Across all three experiment families, the barrier dual residuals are below $4\times10^{-10}$. The dual objectives for $(n,g)=(21,3)$ and $(15,129)$ are $0.635230048$ and $0.683539526$, exceeding the claimed bounds of $0.635$ and $0.683$ by more than $2.3\times10^{-4}$ and $5.3\times10^{-4}$, respectively. With the mass bound $B=200$, even a dual feasibility error of $10^{-6}$ in the formulation above would incur a correction of only $2\times10^{-4}$, preserving both claimed bounds. The small residuals, together with these margins and the preceding sensitivity bound, provide numerical support for our results.

\bibliographystyle{alpha}
\bibliography{references}

@article{0.521Franking,
  author       = {Zhiyi Huang and
                  Ning Kang and
                  Zhihao Gavin Tang and
                  Xiaowei Wu and
                  Yuhao Zhang and
                  Xue Zhu},
  title        = {Fully Online Matching},
  journal      = {J. {ACM}},
  volume       = {67},
  number       = {3},
  pages        = {17:1--17:25},
  year         = {2020},
  url          = {https://doi.org/10.1145/3390890},
  doi          = {10.1145/3390890},
  bibsource    = {dblp computer science bibliography, https://dblp.org}
}

@inproceedings{0.560Ranking,
  author       = {Mahsa Derakhshan and
                  Tao Yu},
  editor       = {Aditya Bhaskara and
                  Artur Czumaj},
  title        = {A Unified Framework for Analysis of Randomized Greedy Matching Algorithms},
  booktitle    = {Proceedings of the 58th Annual {ACM} Symposium on Theory of Computing,
                  {STOC} 2026, Salt Lake City, UT, USA, June 22-26, 2026},
  pages        = {1960--1971},
  publisher    = {{ACM}},
  year         = {2026},
  url          = {https://doi.org/10.1145/3798129.3800901},
  doi          = {10.1145/3798129.3800901},
  bibsource    = {dblp computer science bibliography, https://dblp.org}
}

@inproceedings{0.546Ranking,
  author       = {Mahsa Derakhshan and
                  Mohammad Roghani and
                  Mohammad Saneian and
                  Tao Yu},
  editor       = {Kasper Green Larsen and
                  Barna Saha},
  title        = {Improved Approximation for Ranking on General Graphs},
  booktitle    = {Proceedings of the 2026 Annual {ACM-SIAM} Symposium on Discrete Algorithms,
                  {SODA} 2026, Vancouver, BC, Canada, January 11-14, 2026},
  pages        = {52--84},
  publisher    = {{SIAM}},
  year         = {2026},
  url          = {https://doi.org/10.1137/1.9781611978971.3},
  doi          = {10.1137/1.9781611978971.3},
  bibsource    = {dblp computer science bibliography, https://dblp.org}
}

@article{0.526Ranking,
  author       = {T.{-}H. Hubert Chan and
                  Fei Chen and
                  Xiaowei Wu},
  title        = {Analyzing Node-Weighted Oblivious Matching Problem via Continuous
                  {LP} with Jump Discontinuity},
  journal      = {{ACM} Trans. Algorithms},
  volume       = {14},
  number       = {2},
  pages        = {12:1--12:25},
  year         = {2018},
  url          = {https://doi.org/10.1145/3168008},
  doi          = {10.1145/3168008},
  bibsource    = {dblp computer science bibliography, https://dblp.org}
}

@article{0.531RDO,
  author       = {Zhihao Gavin Tang and
                  Xiaowei Wu and
                  Yuhao Zhang},
  title        = {Toward a Better Understanding of Randomized Greedy Matching},
  journal      = {J. {ACM}},
  volume       = {70},
  number       = {6},
  pages        = {39:1--39:32},
  year         = {2023},
  url          = {https://doi.org/10.1145/3614318},
  doi          = {10.1145/3614318},
  bibsource    = {dblp computer science bibliography, https://dblp.org}
}

@inproceedings{0.696Ranking_Bipartite,
  author       = {Mohammad Mahdian and
                  Qiqi Yan},
  editor       = {Lance Fortnow and
                  Salil P. Vadhan},
  title        = {Online bipartite matching with random arrivals: an approach based
                  on strongly factor-revealing {LPs}},
  booktitle    = {Proceedings of the 43rd {ACM} Symposium on Theory of Computing, {STOC}
                  2011, San Jose, CA, USA, 6-8 June 2011},
  pages        = {597--606},
  publisher    = {{ACM}},
  year         = {2011},
  url          = {https://doi.org/10.1145/1993636.1993716},
  doi          = {10.1145/1993636.1993716},
  bibsource    = {dblp computer science bibliography, https://dblp.org}
}

@inproceedings{karp90,
  author       = {Richard M. Karp and
                  Umesh V. Vazirani and
                  Vijay V. Vazirani},
  editor       = {Harriet Ortiz},
  title        = {An Optimal Algorithm for On-line Bipartite Matching},
  booktitle    = {Proceedings of the 22nd Annual {ACM} Symposium on Theory of Computing,
                  May 13-17, 1990, Baltimore, Maryland, {USA}},
  pages        = {352--358},
  publisher    = {{ACM}},
  year         = {1990},
  url          = {https://doi.org/10.1145/100216.100262},
  doi          = {10.1145/100216.100262},
  bibsource    = {dblp computer science bibliography, https://dblp.org}
}

@article{randomized_greedy_matching_1,
  author       = {Martin E. Dyer and
                  Alan M. Frieze},
  title        = {Randomized Greedy Matching},
  journal      = {Random Struct. Algorithms},
  volume       = {2},
  number       = {1},
  pages        = {29--46},
  year         = {1991},
  url          = {https://doi.org/10.1002/rsa.3240020104},
  doi          = {10.1002/RSA.3240020104},
  bibsource    = {dblp computer science bibliography, https://dblp.org}
}

@article{randomized_greedy_matching_2,
  author       = {Jonathan Aronson and
                  Martin E. Dyer and
                  Alan M. Frieze and
                  Stephen Suen},
  title        = {Randomized Greedy Matching {II}},
  journal      = {Random Struct. Algorithms},
  volume       = {6},
  number       = {1},
  pages        = {55--74},
  year         = {1995},
  url          = {https://doi.org/10.1002/rsa.3240060107},
  doi          = {10.1002/RSA.3240060107},
  bibsource    = {dblp computer science bibliography, https://dblp.org}
}

@inproceedings{Matching_with_our_eyes_closed,
  author       = {Gagan Goel and
                  Pushkar Tripathi},
  title        = {Matching with Our Eyes Closed},
  booktitle    = {53rd Annual {IEEE} Symposium on Foundations of Computer Science, {FOCS}
                  2012, New Brunswick, NJ, USA, October 20-23, 2012},
  pages        = {718--727},
  publisher    = {{IEEE} Computer Society},
  year         = {2012},
  url          = {https://doi.org/10.1109/FOCS.2012.19},
  doi          = {10.1109/FOCS.2012.19},
  bibsource    = {dblp computer science bibliography, https://dblp.org}
}

@article{0.523ranking,
  author       = {T.{-}H. Hubert Chan and
                  Fei Chen and
                  Xiaowei Wu and
                  Zhichao Zhao},
  title        = {Ranking on Arbitrary Graphs: Rematch via Continuous Linear Programming},
  journal      = {{SIAM} J. Comput.},
  volume       = {47},
  number       = {4},
  pages        = {1529--1546},
  year         = {2018},
  url          = {https://doi.org/10.1137/140984051},
  doi          = {10.1137/140984051},
  bibsource    = {dblp computer science bibliography, https://dblp.org}
}

@inproceedings{0.5+epsilon_MRG,
  author       = {Matthias Poloczek and
                  Mario Szegedy},
  title        = {Randomized Greedy Algorithms for the Maximum Matching Problem with
                  New Analysis},
  booktitle    = {53rd Annual {IEEE} Symposium on Foundations of Computer Science, {FOCS}
                  2012, New Brunswick, NJ, USA, October 20-23, 2012},
  pages        = {708--717},
  publisher    = {{IEEE} Computer Society},
  year         = {2012},
  url          = {https://doi.org/10.1109/FOCS.2012.20},
  doi          = {10.1109/FOCS.2012.20},
  bibsource    = {dblp computer science bibliography, https://dblp.org}
}

@inproceedings{0.573stochastic,
  author       = {Kevin P. Costello and
                  Prasad Tetali and
                  Pushkar Tripathi},
  editor       = {Artur Czumaj and
                  Kurt Mehlhorn and
                  Andrew M. Pitts and
                  Roger Wattenhofer},
  title        = {Stochastic Matching with Commitment},
  booktitle    = {Automata, Languages, and Programming - 39th International Colloquium,
                  {ICALP} 2012, Warwick, UK, July 9-13, 2012, Proceedings, Part {I}},
  series       = {Lecture Notes in Computer Science},
  volume       = {7391},
  pages        = {822--833},
  publisher    = {Springer},
  year         = {2012},
  url          = {https://doi.org/10.1007/978-3-642-31594-7\_69},
  doi          = {10.1007/978-3-642-31594-7\_69},
  bibsource    = {dblp computer science bibliography, https://dblp.org}
}

@inproceedings{0.659edgeweightedbipartite,
  author       = {Zhiyi Huang and
                  Enze Sun and
                  Xiaowei Wu and
                  Jiahao Zhao},
  title        = {Edge-weighted Matching in the Dark},
  booktitle    = {66th {IEEE} Annual Symposium on Foundations of Computer Science, {FOCS}
                  2025, Sydney, Australia, December 14-17, 2025},
  pages        = {797--817},
  publisher    = {{IEEE}},
  year         = {2025},
  url          = {https://doi.org/10.1109/FOCS63196.2025.00043},
  doi          = {10.1109/FOCS63196.2025.00043},
  bibsource    = {dblp computer science bibliography, https://dblp.org}
}

@inproceedings{weightedbipartite1,
  author       = {Gagan Aggarwal and
                  Gagan Goel and
                  Chinmay Karande and
                  Aranyak Mehta},
  editor       = {Dana Randall},
  title        = {Online Vertex-Weighted Bipartite Matching and Single-bid Budgeted
                  Allocations},
  booktitle    = {Proceedings of the Twenty-Second Annual {ACM-SIAM} Symposium on Discrete
                  Algorithms, {SODA} 2011, San Francisco, California, USA, January 23-25,
                  2011},
  pages        = {1253--1264},
  publisher    = {{SIAM}},
  year         = {2011},
  url          = {https://doi.org/10.1137/1.9781611973082.95},
  doi          = {10.1137/1.9781611973082.95},
  bibsource    = {dblp computer science bibliography, https://dblp.org}
}

@article{weightedbipartite2,
  author       = {Zhiyi Huang and
                  Zhihao Gavin Tang and
                  Xiaowei Wu and
                  Yuhao Zhang},
  title        = {Online Vertex-Weighted Bipartite Matching: Beating 1-1/\emph{e} with
                  Random Arrivals},
  journal      = {{ACM} Trans. Algorithms},
  volume       = {15},
  number       = {3},
  pages        = {38:1--38:15},
  year         = {2019},
  url          = {https://doi.org/10.1145/3326169},
  doi          = {10.1145/3326169},
  bibsource    = {dblp computer science bibliography, https://dblp.org}
}

@inproceedings{weightedbipartite3,
  author       = {Billy Jin and
                  David P. Williamson},
  editor       = {Michal Feldman and
                  Hu Fu and
                  Inbal Talgam{-}Cohen},
  title        = {Improved Analysis of {RANKING} for Online Vertex-Weighted Bipartite
                  Matching in the Random Order Model},
  booktitle    = {Web and Internet Economics - 17th International Conference, {WINE}
                  2021, Potsdam, Germany, December 14-17, 2021, Proceedings},
  series       = {Lecture Notes in Computer Science},
  volume       = {13112},
  pages        = {207--225},
  publisher    = {Springer},
  year         = {2021},
  url          = {https://doi.org/10.1007/978-3-030-94676-0\_12},
  doi          = {10.1007/978-3-030-94676-0\_12},
  bibsource    = {dblp computer science bibliography, https://dblp.org}
}

@inproceedings{weightedbipartite4,
  author       = {Bo Peng and
                  Zhihao Gavin Tang},
  editor       = {Itai Ashlagi and
                  Aaron Roth},
  title        = {Revisiting Ranking for Online Bipartite Matching with Random Arrivals:
                  the Primal-Dual Analysis},
  booktitle    = {Proceedings of the 26th {ACM} Conference on Economics and Computation,
                  {EC} 2025, Stanford University, Stanford, CA, USA, July 7-10, 2025},
  pages        = {820--835},
  publisher    = {{ACM}},
  year         = {2025},
  url          = {https://doi.org/10.1145/3736252.3742631},
  doi          = {10.1145/3736252.3742631},
  bibsource    = {dblp computer science bibliography, https://dblp.org}
}

@inproceedings{stochastic_bipartite1,
  author       = {Buddhima Gamlath and
                  Sagar Kale and
                  Ola Svensson},
  editor       = {Timothy M. Chan},
  title        = {Beating Greedy for Stochastic Bipartite Matching},
  booktitle    = {Proceedings of the Thirtieth Annual {ACM-SIAM} Symposium on Discrete
                  Algorithms, {SODA} 2019, San Diego, California, USA, January 6-9,
                  2019},
  pages        = {2841--2854},
  publisher    = {{SIAM}},
  year         = {2019},
  url          = {https://doi.org/10.1137/1.9781611975482.176},
  doi          = {10.1137/1.9781611975482.176},
  bibsource    = {dblp computer science bibliography, https://dblp.org}
}

@inproceedings{stochastic_bipartite2,
  author       = {Mahsa Derakhshan and
                  Alireza Farhadi},
  editor       = {Nikhil Bansal and
                  Viswanath Nagarajan},
  title        = {Beating {(1} - 1/e)-Approximation for Weighted Stochastic Matching},
  booktitle    = {Proceedings of the 2023 {ACM-SIAM} Symposium on Discrete Algorithms,
                  {SODA} 2023, Florence, Italy, January 22-25, 2023},
  pages        = {1931--1961},
  publisher    = {{SIAM}},
  year         = {2023},
  url          = {https://doi.org/10.1137/1.9781611977554.ch74},
  doi          = {10.1137/1.9781611977554.CH74},
  bibsource    = {dblp computer science bibliography, https://dblp.org}
}

@inproceedings{stochastic_bipartite4,
  author       = {Ziyun Chen and
                  Zhiyi Huang and
                  Enze Sun},
  title        = {Stochastic Online Correlated Selection},
  booktitle    = {65th {IEEE} Annual Symposium on Foundations of Computer Science, {FOCS}
                  2024, Chicago, IL, USA, October 27-30, 2024},
  pages        = {2275--2294},
  publisher    = {{IEEE}},
  year         = {2024},
  url          = {https://doi.org/10.1109/FOCS61266.2024.00133},
  doi          = {10.1109/FOCS61266.2024.00133},
  bibsource    = {dblp computer science bibliography, https://dblp.org}
}

@inproceedings{stochastic_bipartite5,
  author       = {Ziyun Chen and
                  Zhiyi Huang and
                  Dongchen Li and
                  Zhihao Gavin Tang},
  editor       = {Yossi Azar and
                  Debmalya Panigrahi},
  title        = {Prophet Secretary and Matching: the Significance of the Largest Item},
  booktitle    = {Proceedings of the 2025 Annual {ACM-SIAM} Symposium on Discrete Algorithms,
                  {SODA} 2025, New Orleans, LA, USA, January 12-15, 2025},
  pages        = {1371--1401},
  publisher    = {{SIAM}},
  year         = {2025},
  url          = {https://doi.org/10.1137/1.9781611978322.42},
  doi          = {10.1137/1.9781611978322.42},
  bibsource    = {dblp computer science bibliography, https://dblp.org}
}

@inproceedings{stochastic_general1,
  author       = {Hu Fu and
                  Zhihao Gavin Tang and
                  Hongxun Wu and
                  Jinzhao Wu and
                  Qianfan Zhang},
  editor       = {Nikhil Bansal and
                  Emanuela Merelli and
                  James Worrell},
  title        = {Random Order Vertex Arrival Contention Resolution Schemes for Matching,
                  with Applications},
  booktitle    = {48th International Colloquium on Automata, Languages, and Programming,
                  {ICALP} 2021, Glasgow, Scotland (Virtual Conference), July 12-16,
                  2021},
  series       = {LIPIcs},
  volume       = {198},
  pages        = {68:1--68:20},
  publisher    = {Schloss Dagstuhl - Leibniz-Zentrum f{\"{u}}r Informatik},
  year         = {2021},
  url          = {https://doi.org/10.4230/LIPIcs.ICALP.2021.68},
  doi          = {10.4230/LIPICS.ICALP.2021.68},
  bibsource    = {dblp computer science bibliography, https://dblp.org}
}

@article{patience1,
  author       = {Nikhil Bansal and
                  Anupam Gupta and
                  Jian Li and
                  Juli{\'{a}}n Mestre and
                  Viswanath Nagarajan and
                  Atri Rudra},
  title        = {When {LP} Is the Cure for Your Matching Woes: Improved Bounds for
                  Stochastic Matchings},
  journal      = {Algorithmica},
  volume       = {63},
  number       = {4},
  pages        = {733--762},
  year         = {2012},
  url          = {https://doi.org/10.1007/s00453-011-9511-8},
  doi          = {10.1007/S00453-011-9511-8},
  bibsource    = {dblp computer science bibliography, https://dblp.org}
}

@article{patience2,
  author       = {Tristan Pollner and
                  Mohammad Roghani and
                  Amin Saberi and
                  David Wajc},
  title        = {Improved Online Contention Resolution for Matchings and Applications
                  to the Gig Economy},
  journal      = {Math. Oper. Res.},
  volume       = {49},
  number       = {3},
  pages        = {1582--1606},
  year         = {2024},
  url          = {https://doi.org/10.1287/moor.2023.1388},
  doi          = {10.1287/MOOR.2023.1388},
  bibsource    = {dblp computer science bibliography, https://dblp.org}
}

@article{patience3,
  author       = {Mahsa Derakhshan and
                  Andisheh Ghasemi and
                  Calum MacRury},
  title        = {Approximation Algorithms for Action-Reward Query-Commit Matching},
  journal      = {CoRR},
  volume       = {abs/2603.13487},
  year         = {2026},
  url          = {https://doi.org/10.48550/arXiv.2603.13487},
  doi          = {10.48550/ARXIV.2603.13487},
  eprinttype   = {arXiv},
  eprint       = {2603.13487},
  bibsource    = {dblp computer science bibliography, https://dblp.org}
}

@article{1-1/e_1,
  author       = {Aranyak Mehta and
                  Amin Saberi and
                  Umesh V. Vazirani and
                  Vijay V. Vazirani},
  title        = {AdWords and generalized online matching},
  journal      = {J. {ACM}},
  volume       = {54},
  number       = {5},
  pages        = {22},
  year         = {2007},
  url          = {https://doi.org/10.1145/1284320.1284321},
  doi          = {10.1145/1284320.1284321},
  bibsource    = {dblp computer science bibliography, https://dblp.org}
}

@inproceedings{1-1/e_2,
  author       = {Tom{\'{a}}s Ebenlendr and
                  Jir{\'{\i}} Sgall},
  editor       = {Evripidis Bampis and
                  Martin Skutella},
  title        = {A Lower Bound for Scheduling of Unit Jobs with Immediate Decision
                  on Parallel Machines},
  booktitle    = {Approximation and Online Algorithms, 6th International Workshop, {WAOA}
                  2008, Karlsruhe, Germany, September 18-19, 2008. Revised Papers},
  series       = {Lecture Notes in Computer Science},
  volume       = {5426},
  pages        = {43--52},
  publisher    = {Springer},
  year         = {2008},
  url          = {https://doi.org/10.1007/978-3-540-93980-1\_4},
  doi          = {10.1007/978-3-540-93980-1\_4},
  bibsource    = {dblp computer science bibliography, https://dblp.org}
}

@article{1-1/e_3,
  author       = {Marcin Bienkowski},
  title        = {An Optimal Lower Bound for Buffer Management in Multi-Queue Switches},
  journal      = {Algorithmica},
  volume       = {68},
  number       = {2},
  pages        = {426--447},
  year         = {2014},
  url          = {https://doi.org/10.1007/s00453-012-9677-8},
  doi          = {10.1007/S00453-012-9677-8},
  bibsource    = {dblp computer science bibliography, https://dblp.org}
}

@inproceedings{1-1/e_4,
  author       = {Nima Anari and
                  Gagan Goel and
                  Afshin Nikzad},
  title        = {Mechanism Design for Crowdsourcing: An Optimal 1-1/e Competitive Budget-Feasible
                  Mechanism for Large Markets},
  booktitle    = {55th {IEEE} Annual Symposium on Foundations of Computer Science, {FOCS}
                  2014, Philadelphia, PA, USA, October 18-21, 2014},
  pages        = {266--275},
  publisher    = {{IEEE} Computer Society},
  year         = {2014},
  url          = {https://doi.org/10.1109/FOCS.2014.36},
  doi          = {10.1109/FOCS.2014.36},
  bibsource    = {dblp computer science bibliography, https://dblp.org}
}

@inproceedings{1-1/e_5,
  author       = {Euiwoong Lee and
                  Sahil Singla},
  editor       = {Yossi Azar and
                  Hannah Bast and
                  Grzegorz Herman},
  title        = {Optimal Online Contention Resolution Schemes via Ex-Ante Prophet Inequalities},
  booktitle    = {26th Annual European Symposium on Algorithms, {ESA} 2018, Helsinki,
                  Finland, August 20-22, 2018},
  series       = {LIPIcs},
  volume       = {112},
  pages        = {57:1--57:14},
  publisher    = {Schloss Dagstuhl - Leibniz-Zentrum f{\"{u}}r Informatik},
  year         = {2018},
  url          = {https://doi.org/10.4230/LIPIcs.ESA.2018.57},
  doi          = {10.4230/LIPICS.ESA.2018.57},
  bibsource    = {dblp computer science bibliography, https://dblp.org}
}

@article{1-1/e_6,
  author       = {Jos{\'{e}} Correa and
                  Patricio Foncea and
                  Ruben Hoeksma and
                  Tim Oosterwijk and
                  Tjark Vredeveld},
  title        = {Posted Price Mechanisms and Optimal Threshold Strategies for Random
                  Arrivals},
  journal      = {Math. Oper. Res.},
  volume       = {46},
  number       = {4},
  pages        = {1452--1478},
  year         = {2021},
  url          = {https://doi.org/10.1287/moor.2020.1105},
  doi          = {10.1287/MOOR.2020.1105},
  bibsource    = {dblp computer science bibliography, https://dblp.org}
}

@inproceedings{1-1/e_7,
  author       = {Daniel Hathcock and
                  Billy Jin and
                  Kalen Patton and
                  Sherry Sarkar and
                  Michael Zlatin},
  title        = {The Online Submodular Assignment Problem},
  booktitle    = {65th {IEEE} Annual Symposium on Foundations of Computer Science, {FOCS}
                  2024, Chicago, IL, USA, October 27-30, 2024},
  pages        = {291--313},
  publisher    = {{IEEE}},
  year         = {2024},
  url          = {https://doi.org/10.1109/FOCS61266.2024.00026},
  doi          = {10.1109/FOCS61266.2024.00026},
  bibsource    = {dblp computer science bibliography, https://dblp.org}
}

@article{1-1/e_8,
  author       = {Vineet Goyal and
                  Garud Iyengar and
                  Rajan Udwani},
  title        = {Asymptotically Optimal Competitive Ratio for Online Allocation of
                  Reusable Resources},
  journal      = {Oper. Res.},
  volume       = {73},
  number       = {4},
  pages        = {1897--1915},
  year         = {2025},
  url          = {https://doi.org/10.1287/opre.2021.0695},
  doi          = {10.1287/OPRE.2021.0695},
  bibsource    = {dblp computer science bibliography, https://dblp.org}
}

@inproceedings{0.727ranking,
  author       = {Chinmay Karande and
                  Aranyak Mehta and
                  Pushkar Tripathi},
  editor       = {Lance Fortnow and
                  Salil P. Vadhan},
  title        = {Online bipartite matching with unknown distributions},
  booktitle    = {Proceedings of the 43rd {ACM} Symposium on Theory of Computing, {STOC}
                  2011, San Jose, CA, USA, 6-8 June 2011},
  pages        = {587--596},
  publisher    = {{ACM}},
  year         = {2011},
  url          = {https://doi.org/10.1145/1993636.1993715},
  doi          = {10.1145/1993636.1993715},
  bibsource    = {dblp computer science bibliography, https://dblp.org}
}
\appendix
\section{Extension to the Stochastic Query-Commit Matching Problem}
\phantomsection
\label{sec:Stochastic_query_commit}
The Stochastic Query-Commit Matching Problem is defined as follows in \cite{0.573stochastic}:
\begin{definition}[Stochastic Query-Commit Matching Problem \cite{0.573stochastic}]
The algorithm is given a stochastic graph $G$ with vertex set $V$ and edge realization probability vector $\{p_e\mid e\in V\times V\}$. Each edge $e$ exists independently with probability $p_e$. The algorithm can query each pair of vertices $(u,v)$ to know if there is an edge between them. If a queried edge exists, then the algorithm needs to match them and remove them from the graph.
\end{definition}
 We can apply \ranking{} to the graph, oblivious to the underlying edge set $E$. Conditioned on each realization $\mathcal{G}$ of the stochastic graph, \ranking{} achieves a $0.635$ approximation ratio and hence is $0.635$-competitive in expectation. Because \ranking{} guarantees a $0.635$-approximation to each realization of the graph, the approximation ratio holds even if we assume arbitrary correlation between the edges.

If the supporting edge set is given in adjacency matrix representation, then \ranking{} takes $O(n^2)$ time to implement. The $O(n^2)$ running time is unavoidable for any randomized matching algorithm under the adjacency matrix representation. The algorithm needs at least $\Omega(n^2)$ time to discern (with constant probability) an empty graph, where all edges exists with probability $0$, from a fixed graph with one edge, where one edge exists with probability $1$, and all other edges exist with probability $0$.
\begin{corollary}
    Assuming an adjacency matrix representation of the underlying stochastic graph $G$, \ranking{} can be implemented in $O(n^2)$ time in the Stochastic Query-Commit Matching model and achieve a $0.635$ approximation ratio, assuming arbitrary edge correlation.
\end{corollary}
\begin{proof}
     \ranking{} (\Cref{alg:ranking}) can be implemented in $O(n^2)$ time by fixing a random rank vector $\vecx$ and querying pairs of vertices $(u,v)\in V\times V$ according to the lexicographic ordering of $(x_u,x_v)$.

     Condition on each graph $\mathcal{G}$ realized from $G$. Let $\M_{\mathcal{G}}(\vecx)$ be the output of \ranking{} with rank vector $\vecx$ and underlying graph $\mathcal{G}$. By \cref{thm:ranking0.635}, we have a pointwise approximation guarantee with respect to each $\mathcal{G}$.
     $$\ev_{\vecx}[\; |\M_{\mathcal{G}}(\vecx)|\;]\geq 0.635 \cdot|\opt(\mathcal{G})|.$$
     Taking the expectation over the distribution of $\mathcal{G}$, we have
     $$\ev_{\mathcal{G}}[\;\ev_{\vecx}[\; |\M_{\mathcal{G}(\vecx)}|\;]\;]\geq 0.635 \cdot\ev_{\mathcal{G}}[\;|\opt(\mathcal{G})|\;].$$
     This guarantee holds independently of the distribution of $\mathcal{G}$; hence, the guarantee holds for arbitrarily correlated edges.
\end{proof}
If we assume an adjacency list representation of the support graph $G=(V,E)$, where $E$ is the set of edges with non-zero realization probability, then \ranking{} can be implemented in $O(n+m)$ time.
\begin{graytbox}
\StocasticCorollary*
\end{graytbox}
\begin{proof}
    We implement \ranking{} (\Cref{alg:ranking}) in linear time in the following way.
    \begin{enumerate}
        \item Sample a uniform random permutation $\pi$ on $V$. Initialize an empty query list $L[v]$ for each vertex $v\in V$.
        \item For $u\in V$ in increasing order of $\pi$:\\
        \hspace*{1.5em} For each $v$ adjacent to $u$:\\
        \hspace*{3em} Add $u$ to $L[v]$.
        \item Go over vertices $u\in V$ in increasing order of $\pi$ and query each pair $(u,v)$ for vertices $v$ in $L[u]$.
    \end{enumerate}
    Note that in the second step, each list $L[u]$ is automatically ordered in increasing $x_v$ order. Hence, in step $3$, we are querying the edges $(u,v)\in E$ in increasing lexicographic order of $(\pi(u),\pi(v))$. Step $1$ takes $O(n)$ time, and both steps $2$ and $3$ take $O(n+m)$ time.

    By similar reasoning to that in the previous corollary, \ranking{} provides a $0.635$-approximate matching for each realized graph $\mathcal{G}$ and hence is overall $0.635$-competitive regardless of the distribution $\mathcal{G}\sim G$.
\end{proof}

\section{Deferred Proofs}
\phantomsection
\label{Appendix:deferred_proof}
\begin{proof}[Proof of \cref{Lem:perfect_matching_assumption}]
Let $\opt$ be a maximum matching in $G$. Fix $\vecx$ to be a rank vector. Let $v$ be an arbitrary vertex that is not matched in $\opt$. By \cref{Lem:alternating_path}, removing $v$ incurs an alternating path that is the symmetric difference of $\M(\vecx)$ and $\M(\vecx_{\shortminus v})$. If the alternating path has even length, then the matching size stays the same. If the alternating path has odd length, then the matching size decreases by one when $v$ is removed. So removing $v$ can only decrease the matching size in expectation. We can recursively remove all vertices that are not matched in $\opt$. In expectation, this is not going to increase the size of the matching output by \ranking{}. This implies that the approximation ratio of \ranking{} cannot increase as we remove the vertices not in $\opt$, which proves the claim.

Further, for graphs with odd girth $g$, removing vertices cannot decrease the odd girth of a graph, since removing vertices eliminates cycles, so the odd-girth-sensitive bound we prove also holds.
\end{proof}

\begin{proof}[Proof of \cref{Lem:backup_has_large_rank}]
   When we look at $\AP(\vecx,\vecx_{\shortminus v})$, the first three vertices are $v,\; u$ and $b$. By the third property of the alternating path lemma \cref{Lem:alternating_path}, we have $x_v<x_b$.
\end{proof}

\begin{proof}[Proof of \cref{Lem:unique_victim}]
    This follows from \cref{Lem:alternating_path}. Only the last vertex of an alternating path (apart from $v$) can change its matching status between matchings. $w$ changes from unmatched to matched upon the removal of $v$ exactly when the path has positive even length.
\end{proof}

\begin{proof}[Proof of \cref{Lem:matching_description_by_min_rank_candidate}]
    Each candidate match $v\in \CM_{\vecx_{\shortminus w}(y)}$ is, by definition, unmatched or has a match with rank $>y$. By \cref{Lem:basic_matching_property_inserting}, property $1$, this shows that the match of $w$ in $\M(\vecx_{\shortminus w}(y))$ has rank at most $x_v$. Applying this fact to all $v\in \CM_{\vecx_{\shortminus w}}(y)$, we see that the match of $w$ in $\M(\vecx_{\shortminus w}(y))$ has rank less than or equal to
    $$\min\{x_v\mid v\in \CM_{\vecx_{\shortminus w}}(y)\}.$$
    Suppose $w$ is matched in $\M(\vecx_{\shortminus w}(y))$. If the alternating path has length $1$, then $w$ is matched to a vertex $v\in N(w)$ that was unmatched in $\M(\vecx_{\shortminus w})$, by \cref{Lem:alternating_path}, property 2. In such a case, $v\in \CM_{\vecx_{\shortminus w}}(y)$. If the alternating path has length $\geq 2$, then $v$, being the match of $w$, was matched to the third vertex $u_2$ in the alternating path before introducing $w$. By the monotonicity property of the alternating path, the rank of $w$ is strictly smaller than the rank of $u_2$. This again implies that $v\in \CM_{\vecx_{\shortminus w}}(y)$. 

    Since we showed that the match of $w$ in $\M(\vecx_{\shortminus w}(y))$ is in the candidate match set, and we showed that this match has rank smaller than or equal to the ranks of all vertices in the candidate match set, we can conclude that the match of $w$ is the min-rank candidate match in $\M(\vecx_{\shortminus w}(y))$.
\end{proof}

\begin{proof}[Proof of \cref{Lem:basic_matching_property_removing}]
If $w$ is not matched, then the alternating path $\AP(\vecx,\vecx_{\shortminus w})$ is a degenerate path with a single vertex $w$. Indeed, any path of positive length would start with an edge joining $w$ to its match in $\M(\vecx)$, but $w$ is unmatched.

Suppose $w$ is matched to $v$. Compare $\M(\vecx)$ and $\M(\vecx_{\shortminus wv})$. We simulate $\M(\vecx_{\shortminus wv})$ by running \ranking{} with the rank vector $\vecx$ but with both $w$ and $v$ marked unavailable in the beginning. Note that before $w,v$ get matched in $\M(\vecx)$, no vertex picks $w$ or $v$ as its best candidate match, so no choice made earlier than $t_{wv}$ is affected by making $w,v$ unavailable. This means that the partial matchings satisfy $\M^{t_{wv}}(\vecx)=\M^{t_{wv}}(\vecx_{\shortminus wv})$. Now after $t_{wv}$, when $w$ gets matched to $v$ in $\M(\vecx)$, the two partial matchings differ by $(w,v)$. Since $w,v$ are made unavailable in $\vecx_{\shortminus wv}$ in the beginning, the two \ranking{} processes now have the same set of available vertices and query the remaining vertices in the exact same order with the exact same preference orders, so the remaining matching decisions are also the same. This shows $\M(\vecx)=\M(\vecx_{\shortminus wv})\cup\{(w,v)\}$.

Fix an arbitrary vertex $u\in V$. If it becomes better off by removing $w$, then by \cref{Lem:alternating_path} properties 2 and 3, it is an even-indexed vertex in $\AP(\vecx,\vecx_{\shortminus w})=(w,v,...,u_k)$. It follows from monotonicity that $x_u>x_w$. The match of $u$ in $\M(\vecx_{\shortminus w})$ is some odd-indexed vertex, which, by monotonicity, has rank $\geq x_v$, as $v$ is the first odd-indexed vertex in the path.

Fix an arbitrary vertex $u\in V$. If it becomes worse off by removing $w$, then by \cref{Lem:alternating_path} properties 2 and 3, it is an odd-indexed vertex in $\AP(\vecx,\vecx_{\shortminus w})=(w,v,...,u_k)$. It follows from monotonicity that $x_u\geq x_v$. If $u$ remains matched in $\M(\vecx_{\shortminus w})$, then this match is some even-indexed vertex, which, by monotonicity, has rank $>x_w$.
\end{proof}

\begin{proof}[Proof of \cref{lemma:same_match_before_backup}]
    One can find proofs of this fact in previous works (see \cite{0.560Ranking}, Lemma 5.16). We here present a different proof, using the new min-rank match candidate lemma (\cref{Lem:matching_description_by_min_rank_candidate}), which simplifies the proof.

    Let $\CM_{\vecx_{\shortminus v}}(x_v)$ be the candidate match set of $v$ at rank $x_v$. By \cref{Lem:matching_description_by_min_rank_candidate}, $u\in \CM_{\vecx_{\shortminus v}}(x_v)$ and $u$ has the smallest rank among the vertices in $\CM_{\vecx_{\shortminus v}}(x_v)$. Note that by the definition of the candidate match set, for any $y\geq x_v$, we have $\CM_{\vecx_{\shortminus v}}(y)\subseteq\CM_{\vecx_{\shortminus v}}(x_v)$. In the case where $u$ has a backup $b$, by \cref{Lem:worse_match_is_always_backup}, $u$ is matched to $b$ in $\M(\vecx_{\shortminus v})$ and hence $u\in \CM_{\vecx_{\shortminus v}}(y)$ for any $y\in [0,x_b)$. When $u$ has no backup, it is unmatched in $\M(\vecx_{\shortminus v})$, and hence it is in $\CM_{\vecx_{\shortminus v}}(y)$ for any $y\in[0,1)$. This implies that for any $y\in [x_v,x_b)$ ($[x_v,1)$, respectively), $u$ remains the min-rank vertex in $\CM_{\vecx_{\shortminus v}}(y)$. Hence $u$ is matched to $v$ in $\M(\vecx_{\shortminus v}(y))$ for these $y$. Now it follows from \cref{Lem:basic_matching_property_removing} that
    $$\M(\vecx_{\shortminus v}(y))=\M(\vecx_{\shortminus uv})\cup\{(u,v)\}=\M(\vecx).$$
\end{proof}

\section{AI Disclosure}
We used ChatGPT 5.6 Sol and 6.0 Astra to assist with constraint development and paper writing. The model formulation is developed independently from AI assistance. AI discovered the flow network construction, part of the monotonicity constraints and part of the symmetrical constraints. The tool materially affected Sections $7-11$. The authors verified the correctness and originality of all content, including references.
\end{document}